\RequirePackage{array}[=2024-11-01]
\documentclass[aps,prd,twocolumn,superscriptaddress,longbibliography,nofootinbib]{revtex4-2}

\usepackage[utf8]{inputenc}
\usepackage[T1]{fontenc}

\usepackage{amsmath, amssymb, amsfonts, amsthm}
\allowdisplaybreaks[1]
\usepackage{mathtools}
\usepackage{esint}
\usepackage{mathrsfs}
\usepackage{bm}
\usepackage{physics}
\usepackage{siunitx}
\usepackage[scr=boondox]{mathalpha}

\usepackage{gensymb}
\usepackage{wasysym}
\usepackage{upgreek}

\usepackage{graphicx}
\usepackage{wrapfig}
\usepackage{caption}
\usepackage{subcaption}

\usepackage{tikz}
\usetikzlibrary{decorations.pathreplacing}

\usepackage{eso-pic}
\usepackage{tcolorbox}
\usepackage{paralist}
\usepackage{enumitem}
\usepackage{lipsum}
\usepackage{chngcntr}
\usepackage{etoolbox}
\usepackage[bottom]{footmisc}

\usepackage[
    colorlinks=true,
    linkcolor=black,
    citecolor=black,
    urlcolor=blue,
    linktoc=all
]{hyperref}

\usepackage[nameinlink,noabbrev]{cleveref}

\usepackage[toc,page]{appendix}

\newtheorem*{thm*}{Theorem}

\newtheorem*{col*}{Corollary}

\usepackage{orcidlink}

\numberwithin{equation}{section}

\newcommand{\rmd}{{\mathrm d}}

\hypersetup{
    pdftitle={BDNK in BAM},
    pdfpagemode=FullScreen
}

\usepackage{booktabs}
\usepackage{tabularx}

\usepackage[normalem]{ulem}

\usepackage{placeins}

\begin{document}
\renewcommand{\thesection}{\arabic{section}}
\renewcommand{\theequation}{\thesection.\arabic{equation}}

\title{Strong Hyperbolicity of a First-Order Reduction of BDNK Hydrodynamics}

    \author{Mads Sørensen\orcidlink{0009-0008-0151-1407}}
    \affiliation{Theoretical Physics Institute, Friedrich-Schiller-Universität Jena, 07743 Jena, Germany}

    \author{Daniela Cors\orcidlink{0000-0002-0520-2600}}
    \affiliation{Department of Applied Mathematics and Theoretical
    Physics, Centre for Mathematical Sciences, University of Cambridge,
    Wilberforce Road, Cambridge CB3 0WA, United Kingdom}

    \author{David~Hilditch\orcidlink{0000-0001-9960-5293}} \affiliation{
    Centro de Astrof\'{\i}sica e Gravita\c c\~ao -- CENTRA, Departamento
    de F\'{\i}sica, Instituto Superior T\'ecnico -- IST, Universidade de
    Lisboa -- UL, Av.\ Rovisco Pais 1, 1049-001 Lisboa, Portugal}

    \author{Bernd Brügmann\orcidlink{0000-0003-4623-0525}}
    \affiliation{Theoretical Physics Institute, Friedrich-Schiller-Universität Jena, 07743 Jena, Germany}

\date{\today}

\begin{abstract}

We investigate strong hyperbolicity, causality and linear-mode stability of a first-order reduction of relativistic dissipative hydrodynamics within the Bemfica-Disconzi-Noronha-Kovtun (BDNK) framework, including a conserved baryon current. We retain the freedom in choosing the hydrodynamic frame subject to the equilibrium consistency conditions. By exploiting the structure of the principal symbol in the fluid frame, we explicitly construct the characteristic variables and determine the conditions for strong hyperbolicity, including the cases of repeated longitudinal eigenspeeds. We further establish the characteristic structure in an arbitrary Eulerian frame and show that strong hyperbolicity is preserved under the causality conditions. Using the Routh-Hurwitz criterion, we obtain sufficient conditions for linear mode stability and combine these with the conditions for causality and strong hyperbolicity to determine admissible hydrodynamic frames. In particular, we determine the additional conditions required for admissible hydrodynamic frames when double or triple longitudinal roots occur and demonstrate explicitly that these conditions can be satisfied for triple roots. Our results provide a basis for investigating admissible hydrodynamic frames for different equations of state and determining which choices are advantageous for numerical simulations in general relativity.
\end{abstract}

\maketitle

\section{Introduction}\label{sect::Introduction}
Relativistic hydrodynamics is one of the most successful effective theories in modern physics. It has long served as the leading framework for describing the
macroscopic behavior of many-body systems near local thermal equilibrium.  It is 
governed by the conservation of the energy-momentum tensor
$T^{\mu\nu}$ and the four-current $J^{\mu}$, with the conservation of the
four-current omitted if the fluid is uncharged (see, e.g., Refs.~\cite{Luci,Kovtun_2019}).. Because of its central role in modern astrophysics, high-energy physics, and numerical-relativity simulations, relativistic hydrodynamics remains an active research field across a wide range of physical settings. In many astrophysical applications and numerical simulations, it is
assumed that matter remains close enough to local thermal equilibrium for ideal
hydrodynamics to provide an adequate description. While ideal hydrodynamics
provides a highly successful description of macroscopic fluid motion, it
neglects potentially relevant dissipative effects arising from microscopic
interactions (see, e.g., Refs.~\cite{Kovtun_2012,Luci}).

Following the detection of gravitational and electromagnetic signals from the
binary-neutron-star merger GW170817~\cite{GW170817,Abbott_2017}, investigating
the behavior of matter in neutron-star mergers has become increasingly
important. Although numerical simulations of neutron-star mergers have relied on
ideal hydrodynamics~\cite{Alford_2018}, there has been growing interest in the
role of dissipative effects. For instance, bulk viscosity, which describes
dissipative effects associated with the compression and expansion of the fluid,
has received considerable attention in the context of neutron-star dynamics
\cite{PhysRevD.107.103031,PhysRevD.107.103032}. In particular, bulk
viscosity can influence the dynamics of the merger remnant by damping density
oscillations and modifying the postmerger gravitational-wave signal
\cite{PhysRevLett.134.071402}. Another dissipative effect, shear
viscosity, which describes dissipation associated with shear deformation of the
fluid, may also play an important role, particularly as turbulent motion
develops during the postmerger phase~\cite{Alford_2018}. Heat conduction,
the transfer of thermal energy through the fluid, is another dissipative effect~\cite{Luci, Alford_2018,landau1987fluid}. It can become important during the postmerger phase in regions where neutrinos are trapped and temperature gradients develop over small length scales~\cite{Alford_2018}.

The introduction of dissipative effects affects both the structure of the
partial differential equations (PDEs) of motion of the fluid as well as the
physical interpretation of the hydrodynamic fields outside of thermal
equilibrium. Here, local thermal equilibrium means that the local macroscopic
state at each spacetime point $x^{\mu}(p)$ can be fully described by the
fluid's four-velocity and a few thermodynamic fields, together referred to as the
hydrodynamic fields, which may vary in space and time (see
\cite{Banerjee_2012,Jensen_2012} for a clarification in curved space).  This is
no longer the case outside of thermal equilibrium, where the underlying density
operator is non-stationary and microscopic information becomes non-negligible.
For example, one can no longer assume that there is a common preferred four-velocity with which energy and charge flow. Hence, more parameters are required to fully determine the macroscopic state out of local equilibrium.

The approach of dissipative hydrodynamics we consider captures these out-of-equilibrium effects by expanding
the equations of relativistic hydrodynamics about thermal equilibrium through
derivatives of the hydrodynamic fields. It can therefore be viewed as an
effective field theory, written as a derivative expansion in which ideal
hydrodynamics is recovered at zeroth order, or when the system is in local
thermal equilibrium. Here, the standard terminology is that in first-order
hydrodynamics, corrections up to first order in derivatives are retained, and
the resulting equations of motion generally contain second derivatives of the
hydrodynamic fields~\cite{Luci,Kovtun_2012}.

The fact that an out-of-equilibrium system is no longer unambiguously defined by
the hydrodynamic fields alone is what is interpreted as a freedom in the choice
and definition of the hydrodynamic fields themselves outside of equilibrium.
Consider, for example, evolving the energy density $\varepsilon$, the baryon
number density $n$, and the fluid velocity $u^{\mu}$. In ideal hydrodynamics,
these fields are identified locally through their equilibrium definitions. With
the introduction of dissipative corrections, these definitions need to be
specified outside of equilibrium, and there is no unique preferred way to do so.
In this sense, the hydrodynamic fields can be viewed as auxiliary fields, while
the microscopic definitions of the energy-momentum tensor and baryon number
current are always uniquely defined
\cite{Kovtun_2012,Kovtun_2019,Hoult_Kovtun_2020,PhysRevX.12.021044,Hoult_2022}.
The choice of how the hydrodynamic fields are defined outside of equilibrium is
known as choosing a \textit{hydrodynamic frame}
\cite{Kovtun_2019,Hoult_Kovtun_2020,PhysRevX.12.021044}.

Dissipative relativistic hydrodynamics was first formulated by C. Eckart in
\cite{PhysRev.58.919} and later by L. Landau and E. Lifshitz in
\cite{landau1987fluid}. Eckart assumed that the fluid's four-velocity is parallel
to the baryon current, implying the absence of baryon diffusion, while allowing
for nonvanishing heat flow. Landau and Lifshitz instead proposed a formulation
in which the fluid four-velocity is defined such that there is no energy flux
measured by an observer comoving with the fluid, even outside of equilibrium,
although baryon diffusion is permitted. These two choices of hydrodynamic frame
are commonly referred to as the Eckart and Landau frames, respectively
\cite{Luci,Kovtun_2019}. 

From a physical point of view, there is no privileged hydrodynamic frame
in the sense that, to the order at which the theory
is truncated, the physical predictions should be independent of the hydrodynamic
frame chosen. However, the mathematical properties of the resulting equations
of motion will depend on the choice of hydrodynamic frame
\cite{Kovtun_2019,Hoult_Kovtun_2020,PhysRevX.12.021044}.

In general, one distinguishes between two types of modes arising from
linear perturbations around a homogeneous equilibrium: \textit{hydrodynamic} and
\textit{nonhydrodynamic} modes. Hydrodynamic modes arise from
the conservation laws governing the hydrodynamic evolution and are characterized
by the vanishing of their frequencies in the
long-wavelength limit. These modes are already present in ideal hydrodynamics
and are modified by the dissipative corrections introduced into the system.
Additionally, the inclusion of dissipative effects can also
introduce higher time derivatives or additional dynamical fields, which can give
rise to nonhydrodynamic modes, whose frequencies remain nonvanishing in the
long-wavelength limit. While the dispersion relations of the hydrodynamic modes
should be independent of the hydrodynamic frame to the order retained in the
derivative expansion, those of the nonhydrodynamic modes are generally frame
dependent~\cite{Kovtun_2019,Hoult_Kovtun_2020}.

These subtle differences arising with different
hydrodynamic frames highlight the importance of determining the desirable
properties a frame should have, in order to be chosen instead of another
physically-equivalent one. Since different frames will result in a different PDE structure,
which itself will have an impact on the stability of the numerical simulations, 
a PDE analysis can yield the requirements that a desirable frame should have from a time-evolution point of view.
Here we follow the approach that an~\textit{admissible} frame is one whose equations of 
motion are stable, causal and at least admit a well-posed initial-value problem.

By stability, we refer to linear-mode stability, which means
that, for linear perturbations around a homogeneous equilibrium, neither the
hydrodynamic nor the nonhydrodynamic modes have exponential growth at any
wavelength. By causality, we mean that information cannot propagate faster than the speed of
light~\cite{Kovtun_2019,Hoult_Kovtun_2020,PhysRevX.12.021044}. Since analytical solutions to the PDEs of
hydrodynamics are not always possible, one often has to solve these equations
numerically. A requirement for the evolution system is that the initial-value
problem is well-posed, meaning that solutions exist, are unique, and depend
continuously on the initial data. For a given PDE system, well-posedness can be
established through strong hyperbolicity. A strongly hyperbolic system is weakly
hyperbolic, meaning that the principal symbol has real eigenvalues for every
spatial direction, and additionally admits a complete set of eigenvectors, with
the corresponding eigenvector matrix and its inverse being uniformly bounded
over all spatial directions~\cite{PhysRevD.97.123009}. 

The standard first-order formulations in the Eckart and Landau hydrodynamic
frames do not provide a valid description of
hydrodynamics, since the requirements of stability and causality are not
satisfied even in the linear
regime~\cite{Luci,Kovtun_2019,PhysRevX.12.021044}. These issues motivated the
works of Israel and Stewart~\cite{Israel:1976tn,Israel:1976efz,Israel:1979wp},
which drew inspiration from the earlier work of Müller~\cite{Muller1967}. These
formulations are commonly referred to as Müller--Israel--Stewart (MIS) theory,
or more generally as MIS-like theories. In MIS theory, dissipative quantities
are promoted to dynamical fields with their own evolution equations, allowing
for the modeling of nonhydrodynamic modes~\cite{Israel:1979wp,Gavassino_2024}. These dynamical fields are
treated on equal footing with the remaining hydrodynamic
fields~\cite{PhysRevX.12.021044}. These additions then allow one to
retain the Eckart or Landau frames while obtaining stable and causal
formulations under suitable conditions~\cite{Olson:1990rzl}. 

MIS-like theories have been studied extensively and have been
successfully applied in many physical settings, particularly in the description
of the quark-gluon plasma produced in heavy-ion collisions
\cite{romatschke2019relativisticfluiddynamicsequilibrium}.
Formulations for the
numerical implementation of bulk viscosity in neutron star simulations have also
been proposed and investigated in
\cite{PhysRevD.107.103031,PhysRevD.107.103032}. More recently, the first
numerical simulations of binary neutron star mergers incorporating bulk
viscosity within the MIS framework were presented in
\cite{PhysRevLett.134.071402}. However, the introduction of these additional
fields and their evolution equations introduces further choices into the
formulation, which can complicate the numerical implementation, particularly
when more dissipative effects are included. Likewise the requirements of
stability and causality are not automatically satisfied for arbitrary fluid
states, and difficulties can arise in the description of strong shock waves
\cite{PhysRevX.12.021044,schianchi2026stronglyhyperbolicviscousrelativistic}. 

From a numerical point of view, it is therefore interesting to investigate
whether dissipative relativistic
hydrodynamics can be formulated in a stable and causal way without the
addition of new dynamical fields~\cite{Pandya_2022_2}.

In this work, we focus on the newer formulation of first-order
hydrodynamics named after its developers, Bemfica--Disconzi--Noronha--Kovtun
(BDNK)~\cite{Bemfica_2018,Kovtun_2019,Bemfica:2019knx,Hoult_Kovtun_2020,PhysRevX.12.021044}.
The BDNK theory has received increasing attention in numerical relativity
(see, e.g., Refs.~\cite{Pandya_2022_2,Shum_2026}). Numerical
investigations of the BDNK formulation include the development of a conservative
finite-volume scheme~\cite{Pandya_2022_2} and numerical evolutions of
nonconformal fluids with ideal gas microphysics~\cite{Pandya_2022}. Other numerical
investigations have also included the evolution of conformal fluids on the
two-sphere~\cite{Keeble_2025} and, more recently, the evolution of spherically
symmetric neutron stars, where the BDNK equations are written in a
flux-conservative form analogous to the Valencia formulation~\cite{Shum_2026}.

Unlike MIS-like theories, BDNK does not introduce additional dynamical
fields with their own evolution equations. The BDNK hydrodynamic formulation
retains a first-order derivative expansion, similar to a Chapman-Enskog
expansion~\cite{Chap}. The relations expressing the energy-momentum tensor and
four-current in terms of the hydrodynamic fields and their derivatives are known
as the constitutive relations. In the first-order derivative expansion,
each independent derivative term appearing in the constitutive relations is
multiplied by a corresponding coefficient, which we refer to as transport
coefficients.
A hydrodynamic frame within BDNK is determined by the choice of transport
coefficients such that the most general hydrodynamic frame, is the one retaining
all allowed first-order derivative terms in the constitutive relations.

In BDNK, stability and causality are affected by the transport
coefficients. Families of hydrodynamic frames satisfying these requirements have been identified for uncharged fluids
\cite{Kovtun_2019} and for fluids with a conserved baryon number without baryon
diffusion~\cite{PhysRevX.12.021044}. Stability and causality have also been
investigated starting from the most general hydrodynamic frame for charged
fluids~\cite{Hoult_Kovtun_2020}. Strong hyperbolicity has been established for a family of hydrodynamic
frames in BDNK without baryon diffusion in~\cite{PhysRevX.12.021044}, and more recently
for a family of hydrodynamic frames in which first-order corrections to the
baryon current, including baryon diffusion, are retained
\cite{schianchi2026stronglyhyperbolicviscousrelativistic}.Strong hyperbolicity has not yet been established for more general hydrodynamic frames within BDNK. 

Some hydrodynamic frames within BDNK allow to truly exploit its potential,
successfully capturing dissipative effects. For instance, analytical and numerical investigations of shock waves have been carried out within the
BDNK theory, suggesting that, for suitable choices of the hydrodynamic frame,
arbitrarily strong shocks may admit smooth profiles~\cite{Freist_hler_2021,Pandya_2021}.
More recently, a flux-conservative formulation of the BDNK equations was presented in
\cite{clarisse2025fluxconservativebdnkhydrodynamicsshock}, where it was
demonstrated numerically that certain initial data leading to shock formation in
ideal hydrodynamics retain smooth profiles in the BDNK formulation. Furthermore, causal first-order
hydrodynamics has also been derived from relativistic kinetic theory and through
the fluid/gravity correspondence, demonstrating that the BDNK formulation can be
obtained from different underlying microscopic descriptions~\cite{Hoult_2022}.
These investigations motivate further studies of whether
certain hydrodynamic frames are more suitable than others for numerical evolution for a
given equation of state (EoS) and initial data.

On the other hand, some hydrodynamic frame choices can also introduce obstacles. Since BDNK does not provide an independent way of
modeling the nonhydrodynamic modes, the properties of
the nonhydrodynamic modes depend on the choice of hydrodynamic frame. It is
hence possible that the choice of hydrodynamic frame will affect
numerical simulations through the nonhydrodynamic modes. What is not yet well
understood is the relation between the nonhydrodynamic modes and the
hydrodynamic fields, as emphasized in~\cite{Gavassino_2024}, where it was shown
that the nonhydrodynamic modes can induce long-range correlations between
thermal fluctuations of the hydrodynamic fields. Therefore, it is not yet
generally clear whether the choice of hydrodynamic frame affects the physical
predictions during nonlinear evolutions. This question has been investigated
numerically for conformal fluids in
\cite{bea2023fieldredefinitionsevolutionsrelativistic}. Their results are
encouraging, providing numerical evidence that the physical predictions remain
independent of the choice of hydrodynamic frame to first order in the derivative
expansion, although this has not yet been established for more general cases.

In this work, we adopt the perspective that, while no hydrodynamic
frame should be privileged from a physical point of view to the order retained
in the derivative expansion, certain hydrodynamic frames may be better suited
for numerical evolution than others for a given EoS and physically equivalent
initial data. It is therefore desirable to retain as much freedom as possible in
the choice of hydrodynamic frame. We start from the most general hydrodynamic
frame and initially restrict the frame choice only by imposing requirements on
the equilibrium configurations, similar to those discussed in
\cite{Kovtun_2019}. The main purpose of this work is to investigate strong
hyperbolicity and determine the constraints on the remaining transport
coefficients that ensure a complete eigenvector basis together with causal
eigenspeeds. In particular, we investigate the additional semisimplicity
conditions required when double or triple longitudinal roots appear. Semisimplicity conditions ensure
that the geometric multiplicity of each corresponding eigenvalue equals its
algebraic multiplicity. By combining these conditions with those arising from
the stability analysis, we identify, to the best of our knowledge, the largest
class of hydrodynamic frames for which stability, causality and strong
hyperbolicity are simultaneously established, without first choosing a
particular subframe. The dependence of these conditions on the thermodynamic
fields also emphasizes the importance of investigating whether they remain
satisfied during the evolution for a given EoS.

We first introduce the constitutive relations and the hydrodynamic
frame freedom, together with the equilibrium consistency conditions. We then
write the equations as a first-order PDE system by introducing auxiliary
variables. We are interested in establishing strong hyperbolicity in an arbitrary geometric frame. By geometric frame, we refer to a decomposition of spacetime with respect to a chosen future-directed timelike vector. The Eulerian geometric frame allows for an arbitrary relative velocity between the fluid and the timelike observer, while an observer in the fluid (or comoving) geometric frame follows the fluid's four-velocity. Following the method in~\cite{PhysRevD.97.123009,Hilditch:2018jvf} based on~\cite{Hilditch:2015qea,Hilditch:2016xzh}, we investigate
causality and strong hyperbolicity in the fluid frame, and use these results to analyze the corresponding characteristic problem in the Eulerian frame. We present the right and left eigenvectors
and the characteristic variables, which will be useful for numerical evolution.
Finally, we investigate linear stability around homogeneous equilibrium and
discuss how these conditions can be combined with the causality and strong
hyperbolicity conditions to identify admissible hydrodynamic frames.
Investigations of particular equations of state and comparisons of the numerical
behavior of these hydrodynamic frames are left for future work.

This work is accompanied by three supplementary Mathematica notebooks
containing the analytical calculations supporting our results
\cite{BDNK_SH_Notebook,BDNK_Stability_Notebook,BDNK_Admissible_Notebook}. We use
the Einstein summation convention throughout this work, meaning that summation
is implied over repeated indices. We assume a Lorentzian signature $(-,+,+,+)$
for the metric tensor $g_{\mu\nu}$, and denote the Minkowski metric by
$\eta_{\mu\nu}$. Greek indices run over both time and spatial coordinates, while
Latin indices run only over spatial coordinates. Lastly, we assume units such
that $c=1$.

\section{BDNK formulation}\label{sect::BDNK_formulation}

In this section, we briefly introduce the BDNK formulation, presenting the constitutive relations of the most general first order hydrodynamic frame, the constraints ensuring nonnegative entropy production, and the thermodynamic consistency conditions associated with an equilibrium. For a more detailed description, we recommend~\cite{PhysRevX.12.021044,Kovtun_2019,Hoult_2022}.
If there are no external forces acting on the system, relativistic hydrodynamics is governed by the conservation of the energy-momentum tensor $T^{\mu\nu}$ and, when baryon number is conserved, the four current $J^{\mu}$,
\begin{align}
    \nabla_{\sigma}T^{\sigma\mu} &= 0 ,& \nabla_{\sigma}J^{\sigma} &= 0, \label{eqs::Hydrodynamics_Equations}
\end{align}
and an EoS to close the system. Now, given the four velocity $u^{\mu}$ that is normalized \\$u^{\sigma}u_{\sigma} = -1$ and a projection tensor ${\Delta^{\mu}}_{\nu}$, given by 
\begin{align}
    {\Delta^{\mu}}_{\nu} &= {\delta^{\mu}}_{\nu} + u^{\mu}u_{\nu} , & g^{\mu\sigma}g_{\nu\sigma} = {\delta^{\mu}}_{\nu},
\end{align}
where $g_{\mu\nu}$ is the metric tensor, one may construct a general irreducible decomposition of a symmetric rank-2 tensor and a vector as
\begin{subequations}\label{eqs::EMTandFC}
\begin{align}
    T^{\mu\nu}
    &= \mathcal{E} u^{\mu}u^{\nu}
       + \mathcal{P}\Delta^{\mu\nu}
       + 2\mathcal{Q}^{(\mu}u^{\nu)}
       + \mathcal{T}^{\mu\nu},
       \label{eqs::EMTandFC_one}
    \\
    J^{\mu}
    &= \mathcal{N} u^{\mu} + \mathcal{J}^{\mu},
       \label{eqs::EMTandFC_two}
\end{align}
\end{subequations}
where
\begin{subequations}
\begin{align}
    \mathcal{E} &= u_{\sigma}u_{\rho}T^{\sigma\rho} ,
    & \mathcal{P} &= \frac{1}{3}\Delta_{\sigma\rho}T^{\sigma\rho} ,
    & \mathcal{N} &= -u_{\sigma}J^{\sigma} ,
    \\
    \mathcal{Q}^{\mu} &= -{\Delta^{\mu}}_{\sigma}u_{\rho}T^{\sigma\rho} ,
    & 
    \mathcal{J}^{\mu} &= {\Delta^{\mu}}_{\sigma}J^{\sigma} ,
\end{align}
and
\begin{align}
        \mathcal{T}^{\mu\nu} &= \frac{1}{2}\bigg( {\Delta^{\mu}}_{\sigma}{\Delta^{\nu}}_{\rho} + {\Delta^{\nu}}_{\sigma}{\Delta^{\mu}}_{\rho} - \frac{2}{3}\Delta^{\mu\nu}\Delta_{\sigma\rho}\bigg)T^{\sigma\rho}.
\end{align}
\end{subequations}
Here, $\mathcal{E}$, $\mathcal{P}$ and $\mathcal{N}$ are the constitutive scalars, where the terms containing $\mathcal{E}$ and $\mathcal{N}$ are longitudinal to the fluid velocity, while the pressure term is transverse to $u^{\mu}$. The constitutive vectors $\mathcal{Q}^{\mu}$ and $\mathcal{J}^{\mu}$ are transverse to $u^{\mu}$. Lastly, $\mathcal{T}^{\mu\nu}$ is the transverse and traceless constitutive tensor. The constitutive relations specify, by definition, these components of $T^{\mu\nu}$ and $J^{\mu}$ in terms of the hydrodynamic fields and their derivatives. As already mentioned, one can view hydrodynamics as an effective field theory, which allows us to write a gradient expansion of the constitutive relations in terms of the four-velocity and two scalar fields related to thermodynamic quantities, for example, the temperature $T$ and chemical potential $\mu$. The choice of hydrodynamic variables can be understood from the equilibrium state itself. In equilibrium, the density operator is determined by the conserved momentum and charge operators, and is parametrized by the inverse temperature vector $\beta^{\mu}_{\mathrm{th}}$ and the scalar $\alpha_{\mathrm{th}}$ related to the chemical potential~\cite{Kovtun_2012}
\begin{align}
    \beta^{\mu}_{\mathrm{th}} &=  \frac{u^{\mu}}{T} , & \alpha_{\mathrm{th}} &=  \frac{\mu}{T} .\label{eqs::natural_equilibrium_variables}
\end{align}
Choosing the hydrodynamic fields to be $u^{\mu}, T$ and $\mu$ may equivalently be viewed as a reparametrization of the equilibrium variables $\beta^{\mu}_{\mathrm{th}}$ and $\alpha_{\mathrm{th}}$.

Close to local thermal equilibrium, we assume that these fields vary sufficiently slowly in spacetime, such that we can write the constitutive relations as an expansion in derivatives of the fields $(u^\mu,T,\mu)$, weighted by transport coefficients. To ensure that ideal hydrodynamics is recovered at zeroth order, only the constitutive scalars $\mathcal{E}, \mathcal{P}$ and $\mathcal{N}$ contain zeroth-order terms together with first order corrections, while the constitutive vectors $\mathcal{Q}^{\mu}$ and $\mathcal{J}^{\mu}$ and the constitutive tensor $\mathcal{T}^{\mu\nu}$ contain only first order derivative terms.

At first glance, one may expect the expansion to be written directly in terms of derivatives of these fields. However, since the natural equilibrium variables are instead given by $\beta^{\mu}_{\mathrm{th}}$ and $\alpha_{\mathrm{th}}$, it is more natural to construct the expansion using derivatives of $\mu/T$ rather than $\mu$ itself. In this work, we assume that the underlying microscopic theory is invariant under parity transformations and therefore retain only parity-even contributions to the constitutive relations~\cite{Kovtun_2012}. Writing the expansion in terms of the derivatives of the hydrodynamic fields gives the three independent scalars $u^{\sigma}\nabla_{\sigma}T, \nabla_{\sigma}u^{\sigma}$ and $u^{\sigma}\nabla_{\sigma}(\mu/T)$. Likewise, for the constitutive vectors, we have the three independent transverse vectors $\Delta^{\mu\sigma}\nabla_{\sigma}T, u^{\sigma}\nabla_{\sigma}u^{\mu}$ and $\Delta^{\mu\sigma}\nabla_{\sigma}(\mu/T)$. Lastly, the only independent symmetric traceless transverse first order tensor structure arises from $\nabla_{\mu}u_{\nu}$, namely the shear tensor $\sigma^{\mu\nu}$. 
Under these assumptions, the most general first order constitutive relations may therefore be written as
\begin{align}
    \begin{split} \label{eqs::constitutive_relations}
        \mathcal{E} &=\varepsilon +  \frac{\epsilon_{1}}{T}u^{\sigma}\nabla_{\sigma}T + \epsilon_{2}\nabla_{\sigma}u^{\sigma} + \epsilon_{3}u^{\sigma}\nabla_{\sigma}\bigg{(}\frac{\mu}{T}\bigg{)} , \\
        \mathcal{P} &=p+ \frac{\pi_{1}}{T} u^{\sigma}\nabla_{\sigma}T + \pi_{2}\nabla_{\sigma}u^{\sigma} + \pi_{3} u^{\sigma}\nabla_{\sigma}\bigg{(}\frac{\mu}{T}\bigg{)} ,\\
        \mathcal{N} &=n + \frac{\tau_{1}}{T} u^{\sigma}\nabla_{\sigma}T + \tau_{2}\nabla_{\sigma}u^{\sigma} + \tau_{3} u^{\sigma}\nabla_{\sigma}\bigg{(}\frac{\mu}{T}\bigg{)} ,\\
        \mathcal{Q}^{\mu} &= \frac{q_{1}}{T} \Delta^{\mu\sigma}\nabla_{\sigma}T + q_{2}u^{\sigma}\nabla_{\sigma}u^{\mu} + q_{3}\Delta^{\mu\sigma}\nabla_{\sigma}\bigg{(}\frac{\mu}{T}\bigg{)}, \\
        \mathcal{J}^{\mu} &= \frac{\gamma_{1}}{T} \Delta^{\mu\sigma}\nabla_{\sigma}T+ \gamma_{2}u^{\sigma}\nabla_{\sigma}u^{\mu} + \gamma_{3}\Delta^{\mu\sigma}\nabla_{\sigma}\bigg{(}\frac{\mu}{T}\bigg{)} , \\
        \mathcal{T}^{\mu\nu} &= - \eta \sigma^{\mu\nu}.
    \end{split}
\end{align}
Here, $\varepsilon, n$ and $p$ are the energy density, baryon number density and isotropic pressure in equilibrium, respectively. For $i = 1,2,3$, $\epsilon_{i},\pi_{i},\tau_{i},q_{i},\gamma_{i}$ and $\eta$ are our sixteen first order transport coefficients, which in general can depend on our hydrodynamic scalar fields $(T,\mu)$. Writing the expansion with factors of $1/T$ and derivatives of $\mu/T$ is merely a choice of basis for the derivative expansion. 

Similarly, the sign choice in the symmetric traceless constitutive relation is also conventional, and is chosen such that nonnegative entropy production requires a nonnegative $\eta$, which corresponds to the shear viscosity. The canonical entropy current $S^{\mu}$ is defined through the covariant form of the thermodynamic relation $Ts = \varepsilon + p - \mu n$, where $s$ is the equilibrium entropy density, as~\cite{Kovtun_2012}
\begin{align}
    S^{\mu} &= \frac{1}{T}\left(pu^{\mu} - u_{\sigma}T^{\sigma\mu} - \mu J^{\mu}\right).
\end{align}
For ideal hydrodynamics, this reduces to $S^{\mu} = s u^{\mu}$. We require dissipative hydrodynamics to have nonnegative entropy production, expressed through the entropy current $S^{\mu}$ as
\begin{align}
    \nabla_{\sigma}S^{\sigma} \geq 0.
\end{align}
For our first order theory, this condition must be imposed consistently within the derivative expansion~\cite{Kovtun_2019,PhysRevX.12.021044}. Because of the first order corrections, the ideal equations of motion are no longer satisfied exactly, and instead hold up to terms of second order derivatives, for example:
\begin{align}
    \nabla_{\sigma}T^{\sigma\mu} &= 0 \implies \nabla_{\sigma}T^{\sigma\mu}_{(0)} &= - \nabla_{\sigma}T^{\sigma\mu}_{(1)} \sim \mathcal{O}(\nabla^{2}).
\end{align}
These relations must be taken into account when evaluating the divergence of the entropy current, whose leading dissipative contribution is second order. Therefore, we require nonnegative entropy production through second order, while terms of third order and higher remain beyond the accuracy of this theory. We therefore need only evaluate 
\begin{align}~\label{eq:secondlaw}
    \nabla_{\sigma}S^{\sigma} &= - T^{\sigma\rho}_{(1)}\nabla_{\sigma}\bigg{(}\frac{u_{\rho}}{T}\bigg{)} - J^{\sigma}_{(1)}\nabla_{\sigma}\bigg{(}\frac{\mu}{T}\bigg{)} \geq 0.
\end{align}
This condition is imposed on shell, meaning on solutions of the hydrodynamic Eqs. \eqref{eqs::Hydrodynamics_Equations}. However, to the order considered in the derivative expansion, it is sufficient to impose the zeroth-order hydrodynamic equations when evaluating the entropy production. 
After inserting the constitutive relations into Eq.~\eqref{eq:secondlaw} and decomposing it in terms of the gradients of $u_{\mu}/T$ and $\mu/T$, one can identify the terms representing dissipative effects, such as the bulk viscosity $\zeta$, shear viscosity $\eta$ and conductivity $\sigma$. These are in general dependent on our first-order transport coefficients and the EoS. In terms of these, Eq.~\eqref{eq:secondlaw} yields the conditions~\cite{Kovtun_2019,Hoult_Kovtun_2020}
\begin{align}\label{eqs::dissipation_inequalities}
    \zeta &\geq 0 , & \eta & \geq 0  ,& \sigma &\geq 0. 
\end{align}

\section{Hydrodynamic frame and Thermodynamics coordinates} \label{sect::Thermodynamics_coordinates_and_Hydrodynamic_frame}
In this section we motivate the choice of hydrodynamic frame considered for the analysis.

The density operator outside of equilibrium is no longer stationary. Away from equilibrium, the hydrodynamic fields $(u^{\mu},T,\mu)$ can still be defined locally, but are no longer uniquely defined microscopically, and may therefore be treated as auxiliary fields~\cite{Kovtun_2019,Hoult_Kovtun_2020}. Thus, outside of equilibrium, one has to choose how the hydrodynamic fields are defined, while ensuring that when the system returns to equilibrium, the hydrodynamic fields agree with their equilibrium definition. As mentioned before, this is what is known as choosing a hydrodynamic frame, namely, how the hydrodynamic fields are defined outside of equilibrium. In the BDNK formulation, choosing a hydrodynamic frame corresponds to fixing the transport coefficients appearing in Eqs.\eqref{eqs::constitutive_relations}. Consider, for example, the out of equilibrium redefinition of our hydrodynamic fields
\begin{align}
    \hat{u}^{\mu} &= u^{\mu} + \delta u^{\mu} & \hat{T} &= T + \delta T & \hat{\mu} &= \mu + \delta \mu, \label{eq::Field_transformation_one}
\end{align}
where $\delta u^{\mu}, \delta T$ and $\delta \mu$ are of first order in the derivative expansion, such that when the system returns to equilibrium, $(\hat{u}^{\mu},\hat{T}, \hat{\mu})$ agrees with $(u^{\mu},T,\mu)$. For example, for the first order redefinition of the fields, we must still require that $\hat{u}_{\sigma}\hat{u}^{\sigma} = -1$, which implies that up to first order, one must demand that the first order correction to the fluid velocity is transverse to $u^{\mu}$, namely
\begin{align}
    \hat{u}^{\sigma}\hat{u}_{\sigma} &= -1 &\implies u_{\sigma}\delta u^{\sigma} &= 0.
\end{align}
Under such a field redefinition, we require that the energy-momentum tensor and four-current remain unchanged up to first order in the derivative expansion. This implies that the constitutive components transform according to
\begin{align}
    \begin{aligned} \label{eqs::constitutive_transformation}
        \hat{\mathcal{E}}&= \mathcal{E}, &
        \hat{\mathcal{N}} &= \mathcal{N} ,
        \\
        \hat{\mathcal{P}} &= \mathcal{P}, &
        \hat{\mathcal{Q}}^{\mu} &= \mathcal{Q}^{\mu} - (\varepsilon + p)\delta u^{\mu} ,
        \\
        \hat{\mathcal{J}}^{\mu} &= \mathcal{J}^{\mu} - n \delta u^{\mu}, &
        \hat{\mathcal{T}}^{\mu\nu} &= \mathcal{T}^{\mu\nu}.
    \end{aligned}
\end{align}
For an effective field theory, we can construct the most general first-order field redefinition using the same independent scalar and transverse vector structures as for the constitutive relations, namely~\cite{Kovtun_2019}
\begin{align}
            \delta T &= \frac{a_{1}}{T}u^{\sigma}\nabla_{\sigma}T + a_{2}\nabla_{\sigma}u^{\sigma} + a_{3}u^{\sigma}\nabla_{\sigma}\bigg{(}\frac{\mu}{T}\bigg{)} , \notag \\
        \delta\mu &= \frac{c_{1}}{T}u^{\sigma}\nabla_{\sigma}T + c_{2}\nabla_{\sigma}u^{\sigma} + c_{3}u^{\sigma}\nabla_{\sigma}\bigg{(}\frac{\mu}{T} \bigg{)}, \\
        \delta u^{\mu} &= b_{2}u^{\sigma}\nabla_{\sigma}u^{\mu} + \frac{b_{1}}{T}\Delta^{\mu\sigma}\nabla_{\sigma}T + b_{3}\Delta^{\mu\sigma}\nabla_{\sigma}\bigg{(}\frac{\mu}{T}\bigg{)},\notag
\end{align}
where $a_{i},b_{i}$ and $c_{i}$ with $i=1,2,3$ are the field redefinition coefficients that depend on how we define our hydrodynamic fields outside of equilibrium. Then, according to Eq.~\eqref{eqs::constitutive_transformation}, this general field redefinition corresponds to transforming the transport coefficients in the following way~\cite{Kovtun_2019}
\begin{align}
    \begin{aligned}
        \hat{\epsilon}_{i} &\rightarrow \epsilon_{i} - \varepsilon_{,T}a_{i} - \varepsilon_{,\mu}c_{i}, &
        \hat{\pi}_{i} &\rightarrow \pi_{i} - p_{,T}a_{i} - p_{,\mu}c_{i} ,
        \\
        \hat{\tau}_{i} &\rightarrow \tau_{i} - n_{,T}a_{i} - n_{,\mu}c_{i}, &     \hat{q}_{i} &\rightarrow q_{i} - (\varepsilon + p)b_{i} ,
        \\
        \hat{\gamma}_{i} &\rightarrow \gamma_{i} - nb_{i}, &
        \hat{\eta} &\rightarrow \eta,
    \end{aligned}
    \label{eq::TC_transformation}
\end{align}
where, for any thermodynamic scalar $f(T,\mu)$, we use the notation
\begin{align}
    f_{,T} &= \left(\frac{\partial f}{\partial T}\right)_{\mu},
    &
    f_{,\mu} &= \left(\frac{\partial f}{\partial \mu}\right)_{T}.
\end{align}
From Eq. \eqref{eq::TC_transformation}, we can see that not all transport coefficients are invariant under such redefinitions of the hydrodynamic fields. The energy-momentum tensor and the four current maintain their microscopic definition, both inside and outside equilibrium. Therefore, under such transformations, the energy-momentum tensor and four-current must remain invariant up to the order considered in the derivative expansion. Apart from the shear viscosity $\eta$, the hydrodynamic frame invariant combinations of the transport coefficients are given by~\cite{Kovtun_2019}
\begin{align}
    f_{i} &= \pi_{i} - p_{,\varepsilon}\epsilon_{i} - p_{,n}\tau_{i},
    &
    \ell_{i} &= \gamma_{i} - \frac{n}{\varepsilon+p}q_{i},
    \label{eq::Genuine_TC}
\end{align}
where $i=1,2,3$. The freedom associated with the field redefinitions allows us to change individual transport coefficients while keeping these combinations invariant. By making use of the zeroth-order hydrodynamic equations and imposing the thermodynamic consistency conditions, one is left with three genuine transport coefficients, namely the shear viscosity $\eta$, bulk viscosity $\zeta$ and conductivity $\sigma$.

Within the regime of validity of hydrodynamics, as mentioned before, different hydrodynamic frames should describe the same physics to the order retained in the derivative expansion. This has been investigated numerically for conformal fluids in~\cite{bea2023fieldredefinitionsevolutionsrelativistic}. However, even when the genuine transport coefficients $\zeta$, $\eta$ and $\sigma$ are fixed, different hydrodynamic frames can lead to different evolution equations. In particular, the remaining transport coefficients affect the nonhydrodynamic modes, as well as the causality, stability, and hyperbolicity properties of the system~\cite{Kovtun_2019,Hoult_Kovtun_2020,schianchi2026stronglyhyperbolicviscousrelativistic}. Consequently, the truncated equations can still differ in their transient behavior~\cite{Gavassino_2024}.

However, we do impose one restriction on the most general constitutive relations in Eq.~\eqref{eqs::constitutive_relations}: the thermodynamic consistency conditions associated with equilibrium. Within this restricted class, we leave the remaining hydrodynamic frame freedom unspecified. We consider thermodynamic equilibrium to be characterized by a stationary density operator. In such an equilibrium, the inverse temperature vector in Eq.~\eqref{eqs::natural_equilibrium_variables} is a timelike Killing vector, while the scalar $\alpha_{\mathrm{th}}$ remains constant~\cite{Kovtun_2019}, giving the two conditions
\begin{align*}
    \nabla_{(\mu}\beta^{\mathrm{th}}_{\nu)} &= 0, &
    \nabla_{\mu}\alpha_{\mathrm{th}} &= 0.
\end{align*}
Such a global equilibrium is not guaranteed to exist in an arbitrary curved spacetime, since the spacetime must admit a timelike Killing vector~\cite{Kovtun_2019,Hoult_Kovtun_2020}. We impose these conditions to ensure that the constitutive relations are consistent with equilibrium whenever such a state exists, without imposing any additional restrictions on the spacetime geometry. Performing the irreducible decomposition with respect to $u^{\mu}$ implies that each independent projected component must vanish separately. In particular, the timelike scalar part, the transverse vector part, the transverse traceless tensor part, and the transverse trace part all vanish independently. Therefore, requiring that the first-order corrections to the constitutive relations vanish in equilibrium yields the thermodynamic consistency conditions~\cite{Kovtun_2019}
\begin{align} \label{eqs::equilibrium_extensitivity}
    q_{1} &= q_{2}, & \gamma_{1} &= \gamma_{2}.
\end{align} 
For this reason, in this study we keep the hydrodynamic frame as general as possible within the class satisfying the equilibrium consistency conditions. We wish to determine constraints on the remaining transport coefficients that ensure stability, causality and strong hyperbolicity, without first choosing a particular hydrodynamic frame. This allows us to identify admissible families of hydrodynamic frames, which can then be investigated for a given EoS and initial data while keeping the genuine transport coefficients fixed. In particular, one can study whether certain admissible hydrodynamic frames handle the transient behavior and numerical evolution better than others.

This frame choice, as emphasized in~\cite{Kovtun_2019}, corresponds to choosing a frame so that the first order constitutive relations are consistent with the equilibrium identification of the thermodynamic fields. Meaning that the fields $\varepsilon+p$ are not independent, but must at equilibrium satisfy 
\begin{align}
    \varepsilon + p &= T s + \mu n \label{eq:: Gibbs_Duhem_equation},
\end{align}
For this reason, we can also map to a different set of thermodynamic coordinates. This is particularly useful, since most numerical simulations are set up using $(\varepsilon,n)$ as the thermodynamic variables that are varied. Specifically, we can always find a relation between the thermodynamic coordinates, for example, as long as the maps are invertible, it is always possible to change $(\varepsilon, n) \rightarrow (T, \mu)$. Local invertibility is guaranteed as long as 
\begin{align}
    T &\neq 0 & \Delta_{\text{th}} \equiv \frac{\partial n}{\partial \mu} \frac{\partial s}{\partial T} - \bigg{(}\frac{\partial s}{\partial \mu}\bigg{)}^{2} &\neq 0 ,
\end{align}
We further restrict ourselves to the physical domain $T>0$ and assume thermodynamic stability, which requires the thermodynamic susceptibility matrix~\cite{fluctuations,gouteraux2024lineardynamicalstabilitylaws}
\begin{align}
    \chi_{\mathrm{th}} =
    \left(
    \begin{alignedat}{2}
        &s_{,T} &\quad&s_{,\mu}\\
        &n_{,T} &\quad&n_{,\mu}
    \end{alignedat}
    \right)
\end{align}
to be positive definite, implying
\begin{align}
    \frac{\partial n}{\partial\mu} &> 0, &
    \frac{\partial s}{\partial T} &> 0, &
    \Delta_{\mathrm{th}} &> 0.
\end{align}
Thus, for a thermodynamically stable equation of state and $T>0$, we can locally use either $(T,\mu)$ or $(\varepsilon,n)$ as thermodynamic coordinates. This is simply an invertible re-parametrization of the thermodynamic state space, and should not be confused with a hydrodynamic frame transformation, which instead changes how our hydrodynamic fields are defined outside of equilibrium by derivative corrections.

Henceforth, we assume thermodynamic stability and that the mapping between the thermodynamic coordinates is invertible. In order to distinguish between the zeroth and first order contributions to the constitutive scalars, we define
\begin{align}
    \mathcal{E} &= \varepsilon + \delta \varepsilon , & \mathcal{P} &= p + \delta p , & \mathcal{N} &= n + \delta n,
\end{align}

\begin{table}[!t]
\centering

\small
\hrule
\medskip

\begin{minipage}[t]{0.43\linewidth}
    \textbf{Coefficients}
\end{minipage}\hfill
\begin{minipage}[t]{0.53\linewidth}
    \textbf{Description}
\end{minipage}

\medskip
\hrule
\medskip

\begin{minipage}[t]{0.43\linewidth}
    \raggedright
    $\epsilon_i,\pi_i,\tau_i,q_i,\gamma_i$
\end{minipage}\hfill
\begin{minipage}[t]{0.53\linewidth}
    \raggedright
    First order transport coefficients
\end{minipage}

\medskip

\begin{minipage}[t]{0.43\linewidth}
    \raggedright
    $\mathcal{E}_{\varepsilon},\mathcal{E}_{n},
     \mathcal{N}_{\varepsilon},\mathcal{N}_{n}$\\
    $\mathcal{P}_{\varepsilon},\mathcal{P}_{n},
     \mathcal{Q}_{\varepsilon},\mathcal{Q}_{n}$\\
    $\mathcal{J}_{\varepsilon},\mathcal{J}_{n}$
\end{minipage}\hfill
\begin{minipage}[t]{0.53\linewidth}
    \raggedright
    Reparametrized transport coefficients
\end{minipage}

\medskip

\begin{minipage}[t]{0.43\linewidth}
    \raggedright
    $f_i,\ell_i,f_{\varepsilon},f_n,\ell_{\varepsilon},\ell_n$
\end{minipage}\hfill
\begin{minipage}[t]{0.53\linewidth}
    \raggedright
    Hydrodynamic frame invariant coefficients
\end{minipage}

\medskip

\begin{minipage}[t]{0.43\linewidth}
    \raggedright
    $\zeta,\eta,\sigma$
\end{minipage}\hfill
\begin{minipage}[t]{0.53\linewidth}
    \raggedright
    Genuine transport coefficients
\end{minipage}

\medskip

\begin{minipage}[t]{0.43\linewidth}
    \raggedright
    $a_i,b_i,c_i$
\end{minipage}\hfill
\begin{minipage}[t]{0.53\linewidth}
    \raggedright
    Field redefinition coefficients
\end{minipage}

\medskip
\hrule
\caption{Overview of the different coefficients introduced, where $i=1,2,3$.}
\label{tab:transport_coefficients}
\end{table}

where the $\delta\varepsilon, \delta p$ and $\delta n$ are the first order constitutive relations of the scalars. Thus, we can write the first-order constitutive relations in Eqs. \eqref{eqs::constitutive_relations} as 
\begin{align} \label{eqs::constitutive_relations_two}
    \begin{split}
        \delta\varepsilon  &= \mathcal{E}_{\varepsilon} u^{\sigma}\nabla_{\sigma}\varepsilon + \epsilon_{2}\nabla_{\sigma}u^{\sigma} + \mathcal{E}_{n} u^{\sigma}\nabla_{\sigma}n
        \\
        \delta p &= \mathcal{P}_{\varepsilon} u^{\sigma}\nabla_{\sigma}\varepsilon + \pi_{2}\nabla_{\sigma}u^{\sigma} + \mathcal{P}_{n} u^{\sigma}\nabla_{\sigma}n
        \\
        \delta n &= \mathcal{N}_{\varepsilon} u^{\sigma}\nabla_{\sigma}\varepsilon + \tau_{2}\nabla_{\sigma}u^{\sigma} + \mathcal{N}_{n} u^{\sigma}\nabla_{\sigma}n
        \\
        \mathcal{Q}^{\mu} &= \mathcal{Q}_{\varepsilon} \Delta^{\mu\sigma}\nabla_{\sigma}\varepsilon + q_{1} u^{\sigma}\nabla_{\sigma}u^{\mu} + \mathcal{Q}_{n} \Delta^{\mu\sigma}\nabla_{\sigma}n
        \\
        \mathcal{J}^{\mu} &= \mathcal{J}_{\varepsilon} \Delta^{\mu\sigma}\nabla_{\sigma}\varepsilon + \gamma_{1} u^{\sigma}\nabla_{\sigma}u^{\mu} + \mathcal{J}_{n} \Delta^{\mu\sigma}\nabla_{\sigma}n \\
        \mathcal{T}^{\mu\nu} &= - \eta \sigma^{\mu\nu}
    \end{split}
\end{align}
where 
\begin{align}
    \begin{aligned}
        \mathcal{X}_{\varepsilon} &= (\ln T)_{,\varepsilon}x_{1} + \bigg{(}\frac{\mu}{T}\bigg{)}_{,\varepsilon}x_{3},\\
    \mathcal{X}_{n} &= (\ln T)_{,n}x_{1} + \bigg{(}\frac{\mu}{T}\bigg{)}_{,n}x_{3},
    \end{aligned}
\end{align}
where $\mathcal{X}\in\{\mathcal{E},\mathcal{P},\mathcal{N},\mathcal{Q},\mathcal{J}\}$ and $x_{i}$ denotes the corresponding transport coefficient $\epsilon_{i},\pi_{i},\tau_{i},q_{i}$ or $\gamma_{i}$, respectively.
The hydrodynamic equations of motion are then given by Eqs.\eqref{eqs::Hydrodynamics_Equations} while contracting the first with $u_{\mu}$ and the projection tensor ${\Delta^{\mu}}_{\nu}$. 
Similarly, we can express the hydrodynamic frame invariant combinations of the transport coefficients in terms of the reparametrized transport coefficients as
\begin{subequations}
\begin{align}
    f_{\varepsilon} &= \mathcal{P}_{\varepsilon} - p_{,\varepsilon}\mathcal{E}_{\varepsilon} - p_{,n}\mathcal{N}_{\varepsilon},\\
    f_{n} &= \mathcal{P}_{n} - p_{,\varepsilon}\mathcal{E}_{n} - p_{,n}\mathcal{N}_{n},\\
    \ell_{\varepsilon} &= \mathcal{J}_{\varepsilon} - \frac{n}{\varepsilon+p}\mathcal{Q}_{\varepsilon},\\
    \ell_{n} &= \mathcal{J}_{n} - \frac{n}{\varepsilon+p}\mathcal{Q}_{n}.
\end{align}
\end{subequations}
Making use of the zeroth-order hydrodynamic equations and the thermodynamic consistency conditions, we can express the bulk viscosity and conductivity in terms of these invariant coefficients as~\cite{Hoult_Kovtun_2020}
\begin{align}
    \zeta &= (\varepsilon+p)f_{\varepsilon}+nf_{n}-f_{2},\\
    \sigma &= \frac{n}{\varepsilon+p}\ell_{2}
    - \varepsilon_{,\mu}\ell_{\varepsilon}
    - n_{,\mu}\ell_{n}.
\end{align}
We end this section with a small table to give an overview of the different transport coefficients. See Table \ref{tab:transport_coefficients}.

\section{First-order reduction}\label{sect::First_order_reduction}

To follow the method presented in~\cite{PhysRevD.97.123009}, we first reduce the BDNK hydrodynamic Eqs. \eqref{eqs::Hydrodynamics_Equations} to a first order PDE system. This allows us to investigate strong hyperbolicity in the comoving fluid frame and subsequently determine the characteristic structure in the Eulerian frame. We define the following first order reduction variables
\begin{subequations}
    \begin{align}
    \begin{aligned}
        E &= u^{\sigma}\nabla_{\sigma}\varepsilon , &
    N &= u^{\sigma}\nabla_{\sigma}n , \\
    \Theta &= {\Theta^{\sigma}}_{\sigma} =  \nabla_{\sigma}u^{\sigma} ,
    &
    E^{\mu} &= \Delta^{\mu\sigma}\nabla_{\sigma}\varepsilon  ,
    \\
    N^{\mu} &= \Delta^{\mu\sigma}\nabla_{\sigma} n , & a^{\mu} &= u^{\sigma}\nabla_{\sigma}u^{\mu} ,
    \end{aligned}
\end{align}
\begin{align}
    \Theta^{\mu\nu} &= \Delta^{\mu\sigma}\Delta^{\nu\rho}\nabla_{\sigma}u_{\rho} = \Delta^{\mu\sigma}\nabla_{\sigma}u^{\nu}.
\end{align}
\end{subequations}
These variables satisfy the following relations
\begin{align} \label{eq::Constraints_two}
    \begin{split}
        \begin{aligned}
            u_{\sigma}E^{\sigma} &= 0 , & u_{\sigma}N^{\sigma} &= 0  ,& u_{\sigma}a^{\sigma} &= 0 ,
            \\
            u_{\sigma}\Theta^{\sigma\mu} &= 0 ,& u_{\sigma}\Theta^{\mu\sigma} &= 0.
        \end{aligned}
    \end{split}
\end{align}
This allows us to write the first order constitutive relations in Eqs. \eqref{eqs::constitutive_relations_two} as 
\begin{align}
    \begin{aligned}
        \delta\varepsilon 
    &= \mathcal{E}_{\varepsilon} E + \epsilon_{2} \Theta + \mathcal{E}_{n} N ,
    \\
    \delta p 
    &= \mathcal{P}_{\varepsilon} E + \pi_{2} \Theta + \mathcal{P}_{n} N ,
    \\
    \delta n 
    &= \mathcal{N}_{\varepsilon} E + \tau_{2} \Theta + \mathcal{N}_{n} N ,
    \\
    \mathcal{Q}^{\mu} 
    &= \mathcal{Q}_{\varepsilon}E^{\mu} + q_{1} a^{\mu} + \mathcal{Q}_{n} N^{\mu} ,
    \\
    \mathcal{J}^{\mu} 
    &= \mathcal{J}_{\varepsilon} E^{\mu} + \gamma_{1} a^{\mu} + \mathcal{J}_{n}N^{\mu}.
    \end{aligned}
\end{align}
The shear tensor in terms of these first order reduction variables reads
\begin{equation}
    \sigma^{\mu\nu} = \Theta^{\mu\nu} + \Theta^{\nu\mu} - \frac{2}{3}\Delta^{\mu\nu}\Theta.
\end{equation} 
In order to obtain a first order system, we make use of the following relations:
\begin{subequations}
    \begin{align}
    \nabla_{\mu}\varepsilon &= E_{\mu} - u_{\mu}E, 
    \\
    \nabla_{\mu}n &= N_{\mu} - u_{\mu}N ,
    \\
    \nabla_{\mu}u^{\nu} &= {\Theta_{\mu}}^{\nu} - u_{\mu}a^{\nu} ,
    \\
    \sigma^{\sigma\rho}\sigma_{\sigma\rho} &= 2 \Theta^{\sigma\rho}\Theta_{\sigma\rho} + 2\Theta^{\sigma\rho}\Theta_{\rho\sigma} - \frac{4}{3}\Theta^{2}.
\end{align}
\end{subequations}
We define the following state vector:
\begin{align}
    U = \{\varepsilon,n,u^{\mu},E,N,E^{\mu},N^{\mu},a^{\mu},\Theta^{\mu\nu}\}.\label{eq::state_vector}
\end{align}
The first order PDE system then reads
\begin{widetext}
\begin{subequations}\label{eqs::First_order_system}
\begin{align}
& u^{\sigma}\nabla_{\sigma}\varepsilon = E,
\\
& u^{\sigma}\nabla_{\sigma}n = N,
\\
& u^{\sigma}\nabla_{\sigma}u^{\mu} = a^{\mu},
\\
& {\Delta^{\mu}}_{\rho}u^{\sigma}\nabla_{\sigma}E^{\rho}
  - \Delta^{\mu\alpha}\nabla_{\alpha}E
  = a^{\mu}E - \Theta^{\mu\sigma}E_{\sigma},
\\
& {\Delta^{\mu}}_{\rho}u^{\sigma}\nabla_{\sigma}N^{\rho}
  - \Delta^{\mu\alpha}\nabla_{\alpha}N
  = a^{\mu}N - \Theta^{\mu\sigma}N_{\sigma},
\\[4pt]
& \begin{aligned}
  & {\Delta^{\mu}}_{\lambda}{\Delta^{\nu}}_{\kappa}
    u^{\sigma}\nabla_{\sigma}\Theta^{\lambda\kappa}
    - \Delta^{\mu\rho}\Delta^{\nu\alpha}
      \nabla_{\rho}a_{\alpha} =
    a^{\mu}a^{\nu}
    - \Theta^{\mu\sigma}{\Theta_{\sigma}}^{\nu}
    + u^{\sigma}u^{\beta}
      \Delta^{\mu\rho}\Delta^{\nu\alpha}
      R_{\alpha\beta\sigma\rho},
  \end{aligned}
\\[4pt]
& \begin{aligned}
  & \mathcal{N}_{\varepsilon}u^{\sigma}\nabla_{\sigma}E
    + \tau_{2}u^{\sigma}\nabla_{\sigma}\Theta
    + \mathcal{N}_{n}u^{\sigma}\nabla_{\sigma}N
    + \mathcal{J}_{\varepsilon}\nabla_{\sigma}E^{\sigma}
    + \gamma_{1}\nabla_{\sigma}a^{\sigma}
    + \mathcal{J}_{n}\nabla_{\sigma}N^{\sigma}
  \\
  & \quad =
    -N
    - E u^{\sigma}\nabla_{\sigma}\mathcal{N}_{\varepsilon}
    - \Theta u^{\sigma}\nabla_{\sigma}\tau_{2}
    - N u^{\sigma}\nabla_{\sigma}\mathcal{N}_{n}
    - \big{[}n + \mathcal{N}_{\varepsilon}E
      + \tau_{2}\Theta + \mathcal{N}_{n}N\big{]}\Theta
  \\
  & \qquad
    - E^{\sigma}\nabla_{\sigma}\mathcal{J}_{\varepsilon}
    - a^{\sigma}\nabla_{\sigma}\gamma_{1}
    - N^{\sigma}\nabla_{\sigma}\mathcal{J}_{n}.
  \end{aligned}
  \\[4pt]
& \begin{aligned}
  & \mathcal{P}_{\varepsilon}\Delta^{\mu\sigma}\nabla_{\sigma}E
    + \pi_{2}\Delta^{\mu\sigma}\nabla_{\sigma}\Theta
    + \mathcal{P}_{n}\Delta^{\mu\sigma}\nabla_{\sigma}N    + \mathcal{Q}_{\varepsilon}{\Delta^{\mu}}_{\rho}
      u^{\sigma}\nabla_{\sigma}E^{\rho}
    + q_{1}{\Delta^{\mu}}_{\rho}
      u^{\sigma}\nabla_{\sigma}a^{\rho}
    + \mathcal{Q}_{n}{\Delta^{\mu}}_{\rho}
      u^{\sigma}\nabla_{\sigma}N^{\rho}
  \\
  & \quad
    - \eta{\Delta^{\mu}}_{\rho}
      \bigg{[}
        \nabla_{\sigma}\Theta^{\sigma\rho}
        + \nabla_{\sigma}\Theta^{\rho\sigma}
        - \frac{2}{3}\Delta^{\sigma\rho}\nabla_{\sigma}\Theta
      \bigg{]}
  \\
  & \quad =
    - \big{[}
        \varepsilon + p + (\mathcal{E}_{\varepsilon}
             + \mathcal{P}_{\varepsilon})E
        + (\epsilon_{2} + \pi_{2})\Theta
        + (\mathcal{E}_{n} + \mathcal{P}_{n})N
      \big{]}a^{\mu}
    - p_{,\varepsilon}E^{\mu}
    - p_{,n}N^{\mu}
    - E\Delta^{\mu\sigma}\nabla_{\sigma}\mathcal{P}_{\varepsilon}
  \\
  & \qquad
    - \Theta\Delta^{\mu\sigma}\nabla_{\sigma}\pi_{2}
    - N\Delta^{\mu\sigma}\nabla_{\sigma}\mathcal{P}_{n} - \big{(}
        \mathcal{Q}_{\varepsilon}E^{\sigma}
        + q_{1}a^{\sigma}
        + \mathcal{Q}_{n}N^{\sigma}
      \big{)}{\Theta_{\sigma}}^{\mu}
    - u^{\sigma}\big{[}
        E^{\mu}\nabla_{\sigma}\mathcal{Q}_{\varepsilon}
        + a^{\mu}\nabla_{\sigma}q_{1}
        + N^{\mu}\nabla_{\sigma}\mathcal{Q}_{n}
      \big{]}
  \\
  & \qquad
    - \big{(}
        \mathcal{Q}_{\varepsilon}E^{\mu}
        + q_{1}a^{\mu}
        + \mathcal{Q}_{n}N^{\mu}
      \big{)}\Theta
    + \bigg{[}
        \Theta^{\sigma\rho}
        + \Theta^{\rho\sigma}
        - \frac{2}{3}\Delta^{\sigma\rho}\Theta
      \bigg{]}{\Delta^{\mu}}_{\rho}\nabla_{\sigma}\eta
    - \frac{2}{3}\eta\Theta a^{\mu},
  \end{aligned}
\\[4pt]
& \begin{aligned}
  & \mathcal{E}_{\varepsilon}u^{\sigma}\nabla_{\sigma}E
    + \epsilon_{2}u^{\sigma}\nabla_{\sigma}\Theta
    + \mathcal{E}_{n}u^{\sigma}\nabla_{\sigma}N
    + \mathcal{Q}_{\varepsilon}\nabla_{\sigma}E^{\sigma}
    + q_{1}\nabla_{\sigma}a^{\sigma}
    + \mathcal{Q}_{n}\nabla_{\sigma}N^{\sigma}
  \\
  & \quad =
    - \big{(}
        1 + u^{\sigma}\nabla_{\sigma}\mathcal{E}_{\varepsilon}
      \big{)}E
    - \Theta u^{\sigma}\nabla_{\sigma}\epsilon_{2}
    - N u^{\sigma}\nabla_{\sigma}\mathcal{E}_{n}
  \\
  & \qquad
    - \big{[}
        \varepsilon + p + (\mathcal{E}_{\varepsilon}
             + \mathcal{P}_{\varepsilon})E
        + (\epsilon_{2} + \pi_{2})\Theta
        + (\mathcal{E}_{n} + \mathcal{P}_{n})N
      \big{]}\Theta
      - E^{\sigma}\nabla_{\sigma}\mathcal{Q}_{\varepsilon}
    - a^{\sigma}\nabla_{\sigma}q_{1}
    - N^{\sigma}\nabla_{\sigma}\mathcal{Q}_{n}
  \\
  & \qquad
    - \big{(}
        \mathcal{Q}_{\varepsilon}E^{\sigma}
        + q_{1}a^{\sigma}
        + \mathcal{Q}_{n}N^{\sigma}
      \big{)}a_{\sigma} + \eta\bigg{[}
        \Theta^{\sigma\rho}\Theta_{\sigma\rho}
        + \Theta^{\sigma\rho}\Theta_{\rho\sigma}
        - \frac{2}{3}\Theta^{2}
      \bigg{]}.
  \end{aligned}
\end{align}
\end{subequations}
\end{widetext}
We have also made use of the following identity
\begin{align}
    u_{\sigma}\nabla_{\rho}\sigma^{\sigma\rho} &= - \frac{1}{2}\sigma^{\rho\sigma}\sigma_{\rho\sigma}.
\end{align}
The first three equations follow directly from the definitions given at the start of the section, while the evolution equations for $E^{\mu}, N^{\mu}$ and $\Theta^{\mu\nu}$ follow from taking the derivatives of their definitions along $u^{\mu}$. The remaining equations follow directly from baryon number conservation and the conservation of the energy-momentum tensor projected along and transverse to $u^{\mu}$.

For any given coefficient $X = X(\varepsilon,n)$, its derivatives can be written in terms of the first order reduction variables as
\begin{align}
    \nabla_{\mu}X = X_{,\varepsilon}\big{(}E_{\mu}-u_{\mu}E\big{)}
     + X_{,n}\big{(}N_{\mu}-u_{\mu}N\big{)},
\end{align}
and consequently, these terms contribute only as source terms. Thus, the system can be written in the quasilinear form
\begin{align} \label{eq::PDE_one}
    \mathbf{A}^{\sigma}(U)\nabla_{\sigma}U = \mathbf{S}(U),
\end{align}
where $\mathbf{A}^{\sigma}$ are the principal matrices and $\mathbf{S}(U)$ contains the source terms. The background geometry is left general, and its explicit dependence is suppressed in the notation.
The algebraic constraints are given by $u^{\sigma}u_{\sigma} = -1$, together with Eqs. \eqref{eq::Constraints_two}. Furthermore, the definitions of the first order reduction variables give the differential relations
\begin{align}
    \begin{aligned}
        E - u^{\sigma}\nabla_{\sigma}\varepsilon &= 0,
        &
        N - u^{\sigma}\nabla_{\sigma}n &= 0,
        \\
        E^{\mu} - \Delta^{\mu\sigma}\nabla_{\sigma}\varepsilon &= 0,
        &
        N^{\mu} - \Delta^{\mu\sigma}\nabla_{\sigma}n &= 0,
        \\
        a^{\mu} - u^{\sigma}\nabla_{\sigma}u^{\mu} &= 0,
        &
        \Theta^{\mu\nu} - \Delta^{\mu\sigma}\Delta^{\nu\rho}\nabla_{\sigma}u_{\rho} &= 0.
    \end{aligned}
\end{align}

\section{Strong hyperbolicity and Causality}\label{sect::Strong_Hyperbolicity}

We wish to prove strong hyperbolicity for the first order reduced system. 
We do that by following the method developed in~\cite{PhysRevD.97.123009}. As we progress in the analysis, we simultaneously derive the conditions under which the system is causal.
For recent developments in the characteristic decomposition of  relativistic hydrodynamics and magnetohydrodynamics, see also~\cite{Teukolsky2026Hydrodynamics,Teukolsky2026Magnetohydrodynamics}. We first investigate strong hyperbolicity in the fluid frame, associated with the fluid velocity $N^{\mu}=u^{\mu}$, and subsequently investigate under which conditions strong hyperbolicity is preserved in the Eulerian frame, associated with the future-directed timelike unit normal $n^{\mu}$ to the spatial hypersurfaces. As discussed in the introduction, we refer to these two frames as geometric frames, which should not be confused with the hydrodynamic frame.

We decompose the principal matrices along the fluid velocity and transverse to it, such that
\begin{align}\label{eq::PDE_two}
    \mathbf{A}^{(u)}u^{\sigma}\nabla_{\sigma}U + {\mathbf{A}^{\perp}}^{\sigma}\nabla_{\sigma}U = \mathbf{S}(U),
\end{align}
where
\begin{align}
    \mathbf{A}^{(u)} &= -u_{\sigma}\mathbf{A}^{\sigma}, &
    {\mathbf{A}^{\perp}}^{\mu} &= {\Delta^{\mu}}_{\sigma}\mathbf{A}^{\sigma}.
\end{align}
The first requirement for our hyperbolicity analysis is that the temporal principal matrix $\mathbf{A}^{(u)}$ is invertible. This is strictly required so that the derivative along the fluid velocity can be isolated. Assuming that the temporal principal matrix is invertible, we can next determine the principal symbol. Consider an arbitrary spatial unit covector $S_{\mu}$, satisfying
\begin{align}
    u^{\sigma}S_{\sigma} &= 0, & \Delta^{\sigma\rho}S_{\sigma}S_{\rho} &= 1,
\end{align}
which specifies the propagation direction in the fluid frame. The principal symbol in this direction is given by
\begin{align}\label{eq::Principal_symbol}
    \mathbf{P}(S) &= (\mathbf{A}^{(u)})^{-1}\mathbf{A}^{(S)}, & \mathbf{A}^{(S)} &= {\mathbf{A}^{\perp}}^{\sigma} S_{\sigma}.
\end{align}
We first establish the definition of strong hyperbolicity used in the following analysis. Given the principal symbol, we distinguish between the following notions:
\begin{enumerate}
    \item The system is weakly hyperbolic if its principal symbol has real eigenvalues for every normalized spatial direction.

    \item The system is strongly hyperbolic if, in addition, the principal symbol admits a complete set of eigenvectors, with a diagonalizer and its inverse bounded uniformly over all such directions.
\end{enumerate}
We will follow the same notation as in~\cite{PhysRevD.97.123009} regarding the geometric frames, which describe the same system relative to two different timelike unit vectors.
The fluid frame is associated with the timelike unit vector $N^{\mu}=u^{\mu}$, together with three linearly independent vector fields that are transverse to $N^{\mu}$, defined within the subspace spanned by the projector ${\Delta^{\mu}}_{\nu}$. In the notation of~\cite{PhysRevD.97.123009}, the projector $\Delta_{\mu\nu}$ corresponds to ${}^{(N)}\gamma_{\mu\nu}$.

The Eulerian frame is associated with the future-directed timelike unit normal $n^{\mu}$ to an arbitrary spatial hypersurface, with the related projector given by
\begin{align}
    {\gamma^{\mu}}_{\nu} &= {\delta^{\mu}}_{\nu} + n^{\mu}n_{\nu}.
\end{align}
The two timelike vectors are related by a Lorentz boost, which can be written in either direction as
\begin{align}
    N^{\mu} &= W(n^{\mu} + v^{\mu}), & n^{\mu} &= W(N^{\mu} + V^{\mu}),
\end{align}
where $v^{\mu}$ is spatial in the Eulerian frame, and $V^{\mu}$ is spatial in the fluid frame. The two timelike vectors in either frame satisfy
\begin{align}
    \begin{aligned}
        N^{\sigma}\Delta_{\sigma\mu} &= 0, & N^{\sigma}V_{\sigma} &= 0, \\
        n^{\sigma}\gamma_{\sigma\mu} &= 0, & n^{\sigma}v_{\sigma} &= 0.
    \end{aligned}
\end{align}
The common Lorentz factor $W$ can be computed from the spatial vectors:
\begin{align}
    W &= \frac{1}{\sqrt{1-V^{\sigma}V_{\sigma}}} = \frac{1}{\sqrt{1-v^{\sigma}v_{\sigma}}},
\end{align}
or the timelike vectors by
\begin{align}
    W &= -N^{\sigma}n_{\sigma}.
\end{align}
Observe that $n^{\mu}$ is normal to the chosen spatial hypersurfaces, while the fluid four-velocity $u^{\mu}$ need not be, and in general is not, hypersurface orthogonal.

Projecting the spatial metric of one frame onto the spatial subspace of the other gives us the boost metrics for the fluid and Eulerian frames, respectively
\begin{align}
    \begin{aligned}
        {}^{(N)}\mathbf{g}_{\mu\nu} 
    &= {\Delta^{\rho}}_{\mu}{\Delta^{\sigma}}_{\nu}\gamma_{\rho\sigma} = \Delta_{\mu\nu} +\hat{V}_{\mu}\hat{V}_{\nu}
    \\
    \mathbf{g}_{\mu\nu}
    &= {\gamma^{\rho}}_{\mu}{\gamma^{\sigma}}_{\nu}\Delta_{\rho\sigma} = \gamma_{\mu\nu} +\hat{v}_{\mu}\hat{v}_{\nu}.
    \end{aligned}
\end{align}
Where, for the sake of compactness, we have defined
\begin{align}
    \hat{V}^{\mu} &= W V^{\mu} & \hat{v}^{\mu} &= W v^{\mu}.
\end{align}
We summarize the relations between these quantities in Table \ref{tab::Frame_relations}.

\begin{table}[!t]
\centering

\small
\hrule
\medskip

\begin{minipage}[t]{0.24\linewidth}
    \raggedright
    \textbf{Quantity}
\end{minipage}\hfill
\begin{minipage}[t]{0.36\linewidth}
    \raggedright
    \textbf{Uppercase}\\
    Fluid frame
\end{minipage}\hfill
\begin{minipage}[t]{0.36\linewidth}
    \raggedright
    \textbf{Lowercase}\\
    Eulerian frame
\end{minipage}

\medskip
\hrule
\medskip

\begin{minipage}[t]{0.24\linewidth}
    \raggedright
    Timelike unit vector
\end{minipage}\hfill
\begin{minipage}[t]{0.35\linewidth}
    \raggedright
    $N^{\mu}=W\big{(}n^{\mu}+v^{\mu}\big{)}$
\end{minipage}\hfill
\begin{minipage}[t]{0.35\linewidth}
    \raggedright
    $n^{\mu}=W\big{(}u^{\mu}+V^{\mu}\big{)}$
\end{minipage}

\medskip

\begin{minipage}[t]{0.24\linewidth}
    \raggedright
    Spatial boost vector
\end{minipage}\hfill
\begin{minipage}[t]{0.35\linewidth}
    \raggedright
    $V^{\mu} = \hat{V}^{\mu}/W$
\end{minipage}\hfill
\begin{minipage}[t]{0.35\linewidth}
    \raggedright
    $v^{\mu} = \hat{v}^{\mu}/W$
\end{minipage}

\medskip

\begin{minipage}[t]{0.24\linewidth}
    \raggedright
    Lorentz factor
\end{minipage}\hfill
\begin{minipage}[t]{0.35\linewidth}
    \raggedright
    $W=\big{(}1-V_{\sigma}V^{\sigma}\big{)}^{-1/2}$
\end{minipage}\hfill
\begin{minipage}[t]{0.35\linewidth}
    \raggedright
    $W=\big{(}1-v_{\sigma}v^{\sigma}\big{)}^{-1/2}$
\end{minipage}

\medskip

\begin{minipage}[t]{0.24\linewidth}
    \raggedright
    Projector
\end{minipage}\hfill
\begin{minipage}[t]{0.36\linewidth}
    \raggedright
    ${\Delta^{\mu}}_{\nu}={\delta^{\mu}}_{\nu}+N^{\mu}N_{\nu}$
\end{minipage}\hfill
\begin{minipage}[t]{0.36\linewidth}
    \raggedright
    ${\gamma^{\mu}}_{\nu}={\delta^{\mu}}_{\nu}+n^{\mu}n_{\nu}$
\end{minipage}

\medskip

\begin{minipage}[t]{0.23\linewidth}
    \raggedright
    Boost metric
\end{minipage}\hfill
\begin{minipage}[t]{0.36\linewidth}
    \raggedright
    ${}^{(N)}\mathbf{g}_{\mu\nu} = \Delta_{\mu\nu} + \hat{V}_{\mu}\hat{V}_{\nu}$
\end{minipage}\hfill
\begin{minipage}[t]{0.36\linewidth}
    \raggedright
    $\mathbf{g}_{\mu\nu} = \gamma_{\mu\nu} + \hat{v}_{\mu}\hat{v}_{\nu}$
\end{minipage}

\medskip
\hrule

\caption{Relations between the fluid frame and
the Eulerian frame, following
\cite{PhysRevD.97.123009}, with $N^{\mu}=u^{\mu}$.}

\label{tab::Frame_relations}
\end{table}

We first investigate these conditions in the fluid frame. To do so, we perform a $2+1$ decomposition of the three-dimensional spatial subspace of the fluid frame into a chosen propagation direction and the two-dimensional plane transverse to it. This allows us to separate the analysis into longitudinal and transverse components and identify the corresponding characteristic sectors. The resulting block structure of the principal symbol allows us to investigate smaller matrices separately. We then determine the characteristic speeds and eigenvectors and establish conditions for strong hyperbolicity according to the definition given above. When strong hyperbolicity has been established in the fluid frame, we use the relations between the two frames to investigate under which conditions strong hyperbolicity is preserved in the Eulerian frame and determine the corresponding characteristic structure. The analytical calculations are provided in the supplementary Mathematica notebook~\cite{BDNK_SH_Notebook}.

For the reparametrized transport coefficients $\mathcal{E}_{\varepsilon},\mathcal{E}_{n},\mathcal{N}_{\varepsilon},\mathcal{N}_{n},\mathcal{P}_{\varepsilon},\mathcal{P}_{n},\mathcal{Q}_{\varepsilon},\mathcal{Q}_{n},\mathcal{J}_{\varepsilon}$ and $\mathcal{J}_{n}$, it is useful to define the following shorthand notation:
\begin{align}\label{eq::Bracket_notation}
    [\mathcal{X},\mathcal{Y}] &= \mathcal{X}_{\varepsilon}\mathcal{Y}_{n} - \mathcal{X}_{n}\mathcal{Y}_{\varepsilon},
\end{align}
which gives a neat relation to the first order derivative transport coefficient:
\begin{align}
    [\mathcal{X},\mathcal{Y}] &= \frac{x_{1}y_{3}-x_{3}y_{1}}{T^{3}\Delta_{\text{th}}}.
\end{align}
Here, $\mathcal{X},\mathcal{Y}$ correspond to the reparametrized transport coefficients, while $x_{1},x_{3},y_{1}$ and $y_{3}$ correspond to the first order transport coefficients.

\subsection{The fluid frame : weak hyperbolicity}

Recall that the family of hydrodynamic frames considered here contains both frames for which the system is strongly hyperbolic and frames for which it is not. Our goal is to determine the constraints, which need not be linear in the first order transport coefficients given in Table I, that ensure strong hyperbolicity.

We first wish to show that the PDE system in the fluid frame is weakly hyperbolic, which requires us to determine the principal symbol in the direction specified by the spatial unit covector $S_{\mu}$. Therefore, we must require that the temporal principal matrix is invertible. The temporal principal matrix is a $25 \times 25$ matrix. Working in a local orthonormal spatial basis of the fluid frame, we let the columns of this matrix follow the ordering of the state vector $U$, with block sizes
\begin{align}
    \underbrace{(\varepsilon,n,u^{i})}_{5},
    \quad
    \underbrace{(E,N)}_{2},
    \quad
    \underbrace{E^{i}}_{3},
    \quad
    \underbrace{N^{i}}_{3},
    \quad
    \underbrace{a^{i}}_{3},
    \quad
    \underbrace{\Theta^{ij}}_{9}.
\end{align}
The components of $\Theta^{ij}$ are ordered row-wise. The rows follow the ordering of the equations in Eqs. \eqref{eqs::First_order_system}, with block sizes $(5,3,3,9,1,3,1)$. The temporal principal matrix reads
\begin{equation}
    \mathbf{A}^{(u)} =
    \left( 
    \begin{alignedat}{6}
        &\quad \mathbb{I}_{5} &\quad 0 & \quad\quad 0 &\quad 0 &\quad\quad 0 &\quad 0
        \\
        &\quad 0 &\quad 0 &\quad\quad \mathbb{I}_{3} &\quad 0 &\quad\quad 0 &\quad 0
        \\
        &\quad 0 &\quad 0 &\quad\quad 0 &\quad \mathbb{I}_{3} &\quad\quad 0 &\quad 0
        \\
        &\quad 0 &\quad 0 &\quad\quad 0 &\quad 0 &\quad\quad 0 &\quad \mathbb{I}_{9}
        \\
        &\quad 0 &\quad \mathbb{M}_{N} &\quad\quad 0 &\quad 0 &\quad\quad 0 &\quad \tau_{2} \mathbb{T}
        \\
        &\quad 0 &\quad 0 &\quad\quad \mathcal{Q}_{\varepsilon} \mathbb{I}_{3} &\quad \mathcal{Q}_{n} \mathbb{I}_{3} &\quad\quad q_{1} \mathbb{I}_{3} &\quad 0
        \\
        &\quad 0 &\quad \mathbb{M}_{E} &\quad\quad 0 &\quad 0 &\quad\quad 0 &\quad \epsilon_{2} \mathbb{T}
    \end{alignedat}
    \right) \label{eq::Upperframe_temporal_matrix}
\end{equation}
where $\mathbb{I}_{n}$ denotes the $n \times n$ identity matrix, while
\begin{equation}
    \begin{aligned}
        \mathbb{M}_{N} &= \left( \mathcal{N}  _{\varepsilon} \quad \mathcal{N}_{n} \right)
     &
     \mathbb{M}_{E} &= \left( \mathcal{E}  _{\varepsilon} \quad \mathcal{E}_{n} \right)
     \end{aligned}
\end{equation}
and
\begin{equation}
        \mathbb{T} = \left( 1 \quad 0 \quad 0 \quad 0 \quad 1 \quad 0 \quad 0 \quad 0 \quad 1  \right).
\end{equation}
For the sake of compactness, we define 
\begin{align}
    \alpha_{3} &= q_{1}[\mathcal{E},\mathcal{N}],
\end{align}
The determinant of $\mathbf{A}^{(u)}$ is given by
\begin{align}
    \det \mathbf{A}^{(u)} &= - q_{1}^{2} \alpha_{3},
\end{align}
where the sign is due to the equation ordering and the block structure in Eq. \eqref{eq::Upperframe_temporal_matrix}.
Therefore, the first requirement for a hydrodynamic frame to admit a weakly hyperbolic system in the fluid frame is that
\begin{align}\label{eqs::Temporal_invertability}
    q_{1} &\neq 0,
    &
    \alpha_{3} &\neq 0.
\end{align}
We next wish to determine the principal symbol in Eq. \eqref{eq::Principal_symbol}. We perform a $2+1$ decomposition of the spatial subspace of the fluid frame into the direction along $S^{\mu}$ and the two-dimensional plane transverse to it. For the explicit calculation, we choose a local orthonormal spatial basis such that
\begin{align}\label{eq::Spatial_direction}
    S^{i} &= (1,0,0).
\end{align}
Any other spatial unit direction can be obtained by rotating this basis.

The system in the fluid frame naturally splits into four different sectors relative to the chosen unit vector. The zero sector $U_{0}$ contains the variables whose evolution equations contain no principal derivatives along $S^{\mu}$. The longitudinal sector $U_{L}$ contains the coupled scalar and longitudinal components, while the two transverse sectors $U_{T_{1}}$ and $U_{T_{2}}$ correspond to the two independent directions transverse to $S^{\mu}$. The four sectors are given by
\begin{subequations}
    \begin{align}
    U_{0} 
    &= 
    \big{(}\varepsilon,n,u^{1},u^{2},u^{3},
        E^{2},E^{3},N^{2},N^{3},
        \Theta^{23},\Theta^{32}\big{)}, \notag\\
    U_{L} 
    &= 
    \big{(}E,N,E^{1},N^{1},a^{1},
        \Theta^{11},\Theta^{22},\Theta^{33}\big{)}, \notag\\
    U_{T_{1}} 
    &= 
    \big{(}a^{2},\Theta^{12},\Theta^{21}\big{)},\\
    U_{T_{2}} 
    &= 
    \big{(}a^{3},\Theta^{13},\Theta^{31}\big{)}. \notag
\end{align}
\end{subequations}
The decomposition of the spatial components along and transverse to $S^{\mu}$ naturally motivates a reordering of the components of the state vector $U$ according to these four sectors, defining
\begin{align}
    \widehat{U}
    &= \big{(}U_{0},U_{L},U_{T_{1}},U_{T_{2}}\big{)}.
\end{align}
Under this reordering, the principal symbol undergoes a similarity transformation and takes the block form
\begin{align}
    \widehat{\mathbf{P}}(S)
    &=
    \left(
    \begin{alignedat}{4}
        &\mathbf{P}_{0} &\quad&0
        &\quad&0 &\quad&0\\
        &0 &\quad&\mathbf{P}_{L}
        &\quad&0 &\quad&0\\
        &0 &\quad&0
        &\quad&\mathbf{P}_{T} &\quad&0\\
        &0 &\quad&0
        &\quad&0 &\quad&\mathbf{P}_{T}
    \end{alignedat}
    \right),
    &
    \mathbf{P}_{0} &= 0_{11\times11}.
\end{align}
\begin{widetext}

For the sake of compactness, we define
\begin{align}
    \Pi_{\mathcal{S}} &= \frac{4}{3}\eta - \pi_{2}.
\end{align}
Here, $\mathbf{P}_{L}$ is the $8\times8$ longitudinal principal block, given by
\begin{align}
    \mathbf{P}_{L}
    &=
    \left(
    \begin{alignedat}{8}
        &0 &\quad&0
        &\quad&\mathbb{K}_{11} &\quad&\mathbb{K}_{12}
        &\quad&\mathbb{K}_{13} &\quad&0 &\quad&0 &\quad&0
        \\
        &0 &\quad&0
        &\quad&\mathbb{K}_{21} &\quad&\mathbb{K}_{22}
        &\quad&\mathbb{K}_{23} &\quad&0 &\quad&0 &\quad&0
        \\
        &-1 &\quad&0
        &\quad&0 &\quad&0 &\quad&0
        &\quad&0 &\quad&0 &\quad&0
        \\
        &0 &\quad&-1
        &\quad&0 &\quad&0 &\quad&0
        &\quad&0 &\quad&0 &\quad&0
        \\[4pt]
        &\frac{\mathcal{P}_{\varepsilon}
                    + \mathcal{Q}_{\varepsilon}}{q_{1}}
        &\quad&\frac{\mathcal{P}_{n}+\mathcal{Q}_{n}}{q_{1}}
        &\quad&0 &\quad&0 &\quad&0
        &\quad&-\frac{\Pi_{\mathcal{S}}}{q_{1}}
        &\quad&\frac{2\eta-\Pi_{\mathcal{S}}}{q_{1}}
        &\quad&\frac{2\eta-\Pi_{\mathcal{S}}}{q_{1}}
        \\[4pt]
        &0 &\quad&0
        &\quad&0 &\quad&0 &\quad&-1
        &\quad&0 &\quad&0 &\quad&0
        \\
        &0 &\quad&0
        &\quad&0 &\quad&0 &\quad&0
        &\quad&0 &\quad&0 &\quad&0
        \\
        &0 &\quad&0
        &\quad&0 &\quad&0 &\quad&0
        &\quad&0 &\quad&0 &\quad&0
    \end{alignedat}
    \right),
\end{align}
where
\begin{align}
    \mathbb{K}
    &=
    \mathbb{M}^{-1}
    \left(
    \begin{alignedat}{3}
        &\mathcal{Q}_{\varepsilon}
        &\quad&\mathcal{Q}_{n}
        &\quad&q_{1}+\epsilon_{2}
        \\
        &\mathcal{J}_{\varepsilon}
        &\quad&\mathcal{J}_{n}
        &\quad&\gamma_{1}+\tau_{2}
    \end{alignedat}
    \right),
    &
    \mathbb{M}
    &=
    \left(
    \begin{aligned}
        &\mathbb{M}_{E}\\
        &\mathbb{M}_{N}
    \end{aligned}
    \right).
\end{align}
\end{widetext}
The transverse principal block $\mathbf{P}_{T}$ is a $3\times3$ matrix identical for the two transverse sectors and is given by
\begin{align}
    \mathbf{P}_{T}
    &=
    \left(
    \begin{alignedat}{3}
        & 0 &\quad& - \frac{\eta}{q_{1}}
        &\quad& - \frac{\eta}{q_{1}}
        \\
        &-1 &\quad& 0        &\quad&0 
        \\
        &0 &\quad&0
        &\quad&0
    \end{alignedat}
    \right).
\end{align}
To determine the eigenspeeds $\lambda$ of the system, we solve the characteristic equation $F(\lambda)=0$, where the characteristic polynomial is defined by
\begin{align}
    F(\lambda) &= \det\left[\lambda\mathbb{I}_{25}-\widehat{\mathbf{P}}(S)\right].
\end{align}
Since the temporal principal matrix $\mathbf{A}^{(u)}$ is invertible, the eigenspeeds can equivalently be determined from the characteristic matrix $\mathbf{A}^{(S)}-\lambda\mathbf{A}^{(u)}$, whose determinant satisfies
\begin{align}
    \det\left[\mathbf{A}^{(S)}-\lambda\mathbf{A}^{(u)}\right]
    &= q_{1}^{2}\alpha_{3}F(\lambda).
\end{align}
Using the block structure of the principal symbol defined above, the characteristic polynomial can be written as
\begin{align}
    F(\lambda)
    &= \lambda^{11}\det[\lambda\mathbb{I}_{8}-\mathbf{P}_{L}]
    \left(\det[\lambda\mathbb{I}_{3}-\mathbf{P}_{T}]\right)^{2}.
\end{align}
Evaluating the determinants of the longitudinal and transverse blocks gives
\begin{align}
    F(\lambda) &= \lambda^{15}F_{L}(\lambda^{2})(F_{T}(\lambda^{2}))^{2}, \label{eq::Characteristics_polynomial}
\end{align}
For the sake of compactness, we define
\begin{align}
    \begin{aligned}
    \alpha_{2} &= q_{1}([\mathcal{E},\mathcal{J}]-[\mathcal{P},\mathcal{N}]) + \epsilon_{2}([\mathcal{N},\mathcal{Q}]-[\mathcal{P},\mathcal{N}]) 
    \\
    & \ \ \ - (\gamma_{1} + \tau_{2})([\mathcal{E},\mathcal{P}] + [\mathcal{E},\mathcal{Q}]) - \Pi_{\mathcal{S}}[\mathcal{E},\mathcal{N}]
    \\
    \alpha_{1} &= (\gamma_{1} + \tau_{2})[\mathcal{P},\mathcal{Q}] - (q_{1} + \epsilon_{2})[\mathcal{P},\mathcal{J}] - \epsilon_{2}[\mathcal{Q},\mathcal{J}]
    \\
    & \ \ \ - \Pi_{\mathcal{S}}([\mathcal{E},\mathcal{J}]-[\mathcal{N},\mathcal{Q}])
    \\
    \alpha_{0} &= - \Pi_{\mathcal{S}}[\mathcal{Q},\mathcal{J}].
    \end{aligned}
\end{align}
The transverse and longitudinal factors of the characteristic polynomial are then given by
\begin{subequations}
    \begin{align}
    F_{T}(\lambda^{2}) &= \lambda^{2} - \frac{\eta}{q_{1}}  \label{eq::Transverse_Char_poly}
    \\
    F_{L}(\lambda^{2}) &= \lambda^{6} + \frac{\alpha_{2}}{\alpha_{3}}\lambda^{4} + \frac{\alpha_{1}}{\alpha_{3}} \lambda^{2} + \frac{\alpha_{0}}{\alpha_{3}}.  \label{eq::Longitudinal_Char_poly}
\end{align}
\end{subequations}
From Eq. \eqref{eq::Characteristics_polynomial}, we see that there are at least fifteen zero eigenspeeds, counted with algebraic multiplicity: eleven from the zero block, one from each transverse sector, and two from the longitudinal sector, giving a total of $11+2+2=15$. For strong hyperbolicity, the zero eigenspeeds are not inherently an issue. They only become problematic if the zero eigenvalue is defective, that is, associated with a nontrivial Jordan block, or if the eigenvectors fail to form a uniformly well-conditioned basis. To determine under which conditions the algebraic multiplicity of the zero eigenspeed is exactly fifteen, we evaluate
\begin{align}
    \frac{F(\lambda)}{\lambda^{15}}
    \bigg{\vert}_{\lambda=0}
    &= \frac{\eta^{2}}{q_{1}^{2}}
       \frac{\alpha_{0}}{\alpha_{3}}.
\end{align}
In the case where $\alpha_{0}\neq 0$ and $\eta \neq 0$, no additional zero speeds appear, and the algebraic multiplicity of the zero
eigenspeed is fifteen. Under these conditions, the block matrices give
\begin{align}
    m_{\text{geom}}(0)
    &= \dim\ker\widehat{\mathbf{P}}(S)
     = 15
      = m_{\text{alg}}(0).
\end{align}
For repeated eigenvalues, we must verify that the algebraic and geometric multiplicities coincide. Such eigenvalues are said to be semisimple, meaning that no nontrivial Jordan blocks are associated with them. Thus, the zero eigenvalue is semisimple under these conditions. We next determine the transverse eigenspeeds by solving
\begin{align}
    \big{[}F_{T}(\lambda^{2})\big{]}^{2} &= 0.
\end{align}
The two transverse sectors give
\begin{align}
    \lambda_{T_{1}}^{\pm} &= \pm \sqrt{ \frac{\eta}{q_{1}}} & \lambda_{T_{2}}^{\pm} &= \pm \sqrt{ \frac{\eta}{q_{1}}}.
\end{align}
For the transverse sectors to be at least \textit{weakly hyperbolic}, and given that $\eta\neq0$, we require that either both $q_{1}$ and $\eta$ are positive, or both are negative, to ensure that the eigenspeeds are real.
We also wish to ensure causality, meaning that each eigenspeed satisfies $\vert\lambda\vert\leq1$. Therefore, we demand that
\begin{align}
    q_{1} &\geq \eta > 0
    & \text{or} &&
    q_{1} &\leq \eta < 0.
\end{align}
For $\eta=0$, additional zero roots appear, and the zero eigenvalue of each transverse principal block has algebraic multiplicity three but geometric multiplicity two, thereby violating the requirement of semisimplicity. Since nonnegative entropy production requires $\eta\geq0$, and $\eta=0$ has already been excluded, we can exclude the second branch and work under the following condition
\begin{align}\label{eq::Transverse_causality}
    q_{1} &\geq \eta > 0.
\end{align}
The longitudinal sector is a bit more involved. However, we can already determine constraints on the transport coefficients without solving for the longitudinal eigenspeeds. First, note that Eq. \eqref{eq::Longitudinal_Char_poly} can be
written in cubic form. With $x=\lambda^{2}$, we have
\begin{align}
    F_{L}(x)
    &= x^{3}
       + \frac{\alpha_{2}}{\alpha_{3}}x^{2}
       + \frac{\alpha_{1}}{\alpha_{3}}x
       + \frac{\alpha_{0}}{\alpha_{3}}
     = \prod_{I=1}^{3}(x-x_{I}),  \label{eq::Longitudinal_roots}
\end{align}
such that each longitudinal eigenspeed is given by
\begin{align}
    \lambda_{L,I}^{\pm}
    &= \pm\sqrt{x_{I}},
    & I &= 1,2,3.
\end{align}
The discriminant of the longitudinal polynomial is
\begin{align}
   D_{L}
    &= \frac{1}{\alpha_{3}^{4}}\Delta_{L},
\end{align}
where $\Delta_{L}$ is the discriminant of the unnormalized
polynomial $\alpha_{3}F_{L}(x)$, given by
\begin{align} \label{eq::Longitudinal_discriminant}
  \begin{aligned}
      \Delta_{L} &=   \alpha_{1}^{2}\alpha_{2}^{2}
        - 4\alpha_{0}\alpha_{2}^{3}
        - 4\alpha_{1}^{3}\alpha_{3}
    \\
    &\qquad
        + 18\alpha_{0}\alpha_{1}\alpha_{2}\alpha_{3}
        - 27\alpha_{0}^{2}\alpha_{3}^{2}.
  \end{aligned}
\end{align}
We are only interested in branches where $\Delta_{L}\geq0$, as this ensures that each root $x_{I}$ of the longitudinal polynomial is real. Furthermore, demanding $\Delta_{L}>0$ ensures that these roots are distinct. These give two different cases that we will discuss later. For now, we retain the assumption $\Delta_{L}\geq0$.\\
From eq. \eqref{eq::Longitudinal_Char_poly}, we can determine constraints on the polynomial coefficients $\alpha_{2}$, $\alpha_{1}$ and $\alpha_{0}$. Since $\alpha_{3}\neq0$, the
coefficients and roots $x_{1},x_{2},x_{3}$ satisfy the Viète relations:
\begin{align}
   \begin{split} \label{eq::First_viete_realtions}
        x_{1} + x_{2} + x_{3} &= - \frac{\alpha_{2}}{\alpha_{3}}
    \\
        x_{1}x_{2}+x_{1}x_{3}+x_{2}x_{3} &= \frac{\alpha_{1}}{\alpha_{3}}
    \\
        x_{1}x_{2}x_{3}&= - \frac{\alpha_{0}}{\alpha_{3}}.
   \end{split}
\end{align}
Under $\Delta_{L}\geq0$, each root $x_{I}$ is real. In the preceding analysis of the zero eigenspeeds, we restricted our analysis to $\alpha_{0}\neq0$. From the third Viète relation, this is equivalent to requiring that none of the roots $x_{I}$ vanishes. Therefore, to ensure that the remaining longitudinal eigenspeeds are real, we require $x_{I}>0$ for each $I=1,2,3$. \\

For three real roots, this is equivalent to the following sign conditions obtained
from eq. \eqref{eq::First_viete_realtions}:
\begin{align} \label{eqs::Positive_real_x}
    \alpha_{0}\alpha_{3} &<0,
    &
    \alpha_{1}\alpha_{3} &>0,
    &
    \alpha_{2}\alpha_{3} &<0.
\end{align}
Together with $\Delta_{L}\geq0$, these conditions ensure
that all longitudinal eigenspeeds are real and nonzero.
Similarly, without solving for the roots, we can determine
causality criteria on the longitudinal polynomial
coefficients by defining $z_{I}=1-x_{I}$. The causality
requirement $x_{I}\leq1$ is then equivalent to $z_{I}\geq0$
for all $I=1,2,3$. \\

The corresponding cubic polynomial reads
\begin{align}
    Q(z)
    &= -F_{L}(1-z)
     = \prod_{I=1}^{3}(z-z_{I}).
\end{align}
The Viète relations then give
\begin{align}
    \begin{split}\label{eq::Second_viete_relations}
        z_{1}+z_{2}+z_{3}
        &= \frac{1}{2}F_{L}''(1),
        \\
        z_{1}z_{2}+z_{1}z_{3}+z_{2}z_{3}
        &= F_{L}'(1),
        \\
        z_{1}z_{2}z_{3}
        &= F_{L}(1).
    \end{split}
\end{align}
Here, the primes denote derivatives with respect to $x=\lambda^{2}$, evaluated at $x=1$. Since the roots $z_{I}$ are real, they are all nonnegative if and only if
\begin{align}\label{eqs::Causality_of_x}
    F_{L}(1) &\geq0,
    &
    F_{L}'(1) &\geq0,
    &
    F_{L}''(1) &\geq0.
\end{align}
In terms of the polynomial coefficients, these expressions are given by
\begin{subequations}
    \begin{align}
    F_{L}(1)
    &= 1+\frac{\alpha_{2}+\alpha_{1}+\alpha_{0}}{\alpha_{3}},
    \\
    F_{L}'(1)
    &= 3+\frac{2\alpha_{2}+\alpha_{1}}{\alpha_{3}},
    \\
    F_{L}''(1)
    &= 6+\frac{2\alpha_{2}}{\alpha_{3}}.
\end{align}
\end{subequations}
Since $\alpha_{3}\neq0$, the causality conditions can equivalently be written as
\begin{subequations}
    \begin{align}
    \alpha_{3}\big{(}
        \alpha_{3}+\alpha_{2}+\alpha_{1}+\alpha_{0}
    \big{)} &\geq0,
    \\
    \alpha_{3}\big{(}
        3\alpha_{3}+2\alpha_{2}+\alpha_{1}
    \big{)} &\geq0,
    \\
    \alpha_{3}\big{(}
        3\alpha_{3}+\alpha_{2}
    \big{)} &\geq0.
\end{align}
\end{subequations}
To ensure real and causal longitudinal eigenspeeds, it is enough to impose Eqs. \eqref{eqs::Positive_real_x} and \eqref{eqs::Causality_of_x}, together with $\Delta_{L}\geq0$. These conditions ensure $0<x_{I}\leq1$, or equivalently, real eigenspeeds satisfying $0<\vert\lambda_{L,I}^{\pm}\vert\leq1$. While the conditions derived above ensure real and causal longitudinal eigenspeeds without explicitly solving the characteristic polynomial, knowledge of the individual eigenspeeds is useful for the subsequent construction of the eigenvectors and characteristic variables. To obtain more compact analytical expressions for the longitudinal eigenspeeds, we rewrite the cubic polynomial in Eq. \eqref{eq::Longitudinal_Char_poly} as a depressed cubic polynomial by defining
\begin{align} \label{eq::x_y_roots}
    x_{I} &= y_{I} - \frac{\alpha_{2}}{3\alpha_{3}} 
\end{align}
The Eq. \eqref{eq::Longitudinal_Char_poly} then becomes 
\begin{align} \label{eq::Depressed_polynomial}
    y^{3} + p_{L} y + b_{L} &= 0,
\end{align}
the coeffiients $p_{L}$ and $b_{L}$ are given by
\begin{subequations}
    \begin{align}
    p_{L}
    &= - \frac{\Delta_{L0}}{3 \alpha_{3}^{2}},
    \\
    b_{L}
    &= \frac{\Delta_{L1}}{27 \alpha_{3}^{3}}
\end{align}
\end{subequations}
where, for the sake of compactness, we have
\begin{subequations}
    \label{eqs::Longitudinal_cubic_invariants}
    \begin{align}
    \Delta_{L0} &= \alpha_{2}^{2} - 3 \alpha_{1}\alpha_{3},
    \\
    \Delta_{L1} &= 2 \alpha_{2}^{3} - 9 \alpha_{1}\alpha_{2}\alpha_{3} + 27 \alpha_{0}\alpha_{3}^{2}.
\end{align}
\end{subequations}
The introduction of the $\Delta_{L0}$ and $\Delta_{L1}$ are useful. Firstly, they are directly related to the descriminant by
\begin{align}
    \Delta_{L1}^{2} - 4 \Delta_{L0}^{3} &= - 27 \alpha_{3}^{2}\Delta_{L}.
\end{align}
Since we require $\Delta_{L}\geq0$, it follows that $0\leq\Delta_{L1}^{2}\leq4\Delta_{L0}^{3}$, which necessarily implies $\Delta_{L0}\geq0$. No sign restriction on $\Delta_{L1}$ is required. We therefore distinguish the following two branches
\begin{subequations}\label{eqs::Longitudinal_Branches}
\begin{align}
    \Delta_{L0} &= \Delta_{L1}=0,\label{eqs::Longitudinal_Branch_one}
    \\
    \Delta_{L0} &>0,
    & \Delta_{L1}^{2} &\leq4\Delta_{L0}^{3}. \label{eqs::Longitudinal_Branches_two}
\end{align}
\end{subequations}
The first branch leads a triple root. This can be observed directly from Eq.\eqref{eq::x_y_roots}and Eq \eqref{eq::Depressed_polynomial}, as it will lead to $y^{3} = 0$, and thus we have the following triple roots
\begin{align}
    x_{I} &= - \frac{\alpha_{2}}{3 \alpha_{3}}.
\end{align}
Note that from the last inequality in eq. \eqref{eqs::Positive_real_x}, we see the above expression must always be positive. \\
The second branch in Eq. \eqref{eqs::Longitudinal_Branches_two} leads to three distinct roots when the inequality is satisfied, and double roots when they are equal. The roots of the second longitudinal branch for all $I=1,2,3$ is given by 
\begin{align}
    x_{I} &= - \frac{1}{3\alpha_{3}}\bigg{[} \alpha_{2} + 2 \sqrt{\Delta_{L0}}\cos\bigg{(} \Theta_{L}-\frac{2 \pi (I - 1)}{3}\bigg{)}\bigg{]},
\end{align}
where
\begin{align}
    \Theta_{L} &= \frac{1}{3}\arccos\bigg{(}
        \frac{\Delta_{L1}}{2\Delta_{L0}^{3/2}}
       \bigg{)}
\end{align}
The inequalities in Eq. \eqref{eqs::Longitudinal_Branches_two} corresponds to 
\begin{align}
    0 \leq \Theta_{L} \leq \frac{\pi}{3}
\end{align}
The boundaries $\Theta_{L}=0$ and $\Theta_{L}=\pi/3$ give rise to double roots. The existence of double or triple roots does not necessarily violate strong hyperbolicity. These cases can be included provided that the corresponding eigenvalues remain semisimple. We investigate the
conditions for this when constructing the right eigenvectors. \\

The above discussion establishes real eigenspeeds in the chosen spatial direction. Under Eqs. \eqref{eqs::Positive_real_x}, \eqref{eqs::Causality_of_x} and together with $\Delta_{L}\geq0$, furthermore, if Eqs. \eqref{eq::Transverse_causality} is satisfied, then these eigenspeeds are also causal. The strict sign conditions in Eq. \eqref{eqs::Positive_real_x} exclude additional longitudinal zero roots, so the preceding analysis of the semisimple zero eigenvalue applies. \\

Before we determine the right eigenvectors, we complete the discussion of weak hyperbolicity. So far, we have considered the particular spatial direction given in Eq. \eqref{eq::Spatial_direction}. However, weak hyperbolicity requires the eigenspeeds to be real for every spatial unit covector $S_{i}$. To establish this, we make use of the rotational covariance of the principal symbol in the fluid frame. For an arbitrary spatial unit covector $S_{i}$, let ${\mathcal{R}^{i}}_{j}\in SO(3)$ be a spatial rotation such that
\begin{align}
    S^{i}={\mathcal{R}^{i}}_{n}e_{1}^{n}.
\end{align}
The induced action on the state vector leaves the scalar variables invariant, while the vectors transform as spatial vectors:
\begin{align}
    u^{i} &\rightarrow {\mathcal{R}^{i}}_{n}u^{n},
\end{align}
and similarly for $E^{i}, N^{i}$ and $a^{i}$. The tensor $\Theta^{ij}$ transforms as
\begin{align}
    \Theta^{ij} \rightarrow {\mathcal{R}^{i}}_{m}{\mathcal{R}^{j}}_{n}\Theta^{mn}.
\end{align}
Denoting the corresponding $25 \times 25$ representation by $\mathbf{R}(\mathcal{R})$, we now consider the principal symbol at a fixed thermodynamic state. The scalar thermodynamic and transport coefficients are unchanged by the rotation. In the fluid frame, the principal equations contain no background spatial vector or tensor selecting a preferred direction. The spatial gradients, divergences and traces transform covariantly under $\mathcal{R}$, since the spatial metric is preserved by the rotation. Applying the transformations above to the principal equations therefore gives
\begin{align}
    \mathbf{P}(S)\mathbf{R}(\mathcal{R})
    &= \mathbf{R}(\mathcal{R})\mathbf{P}(e_{1}),
\end{align}
which implies
\begin{align}\label{eq::Rotation_covariance}
    \mathbf{P}(S) &= \mathbf{R}(\mathcal{R})\mathbf{P}(e_{1})\mathbf{R}(\mathcal{R})^{-1}.
\end{align}
This identity has also been verified explicitly for the principal matrices in the supplementary Mathematica notebook~\cite{BDNK_SH_Notebook}.
Thus, $\mathbf{P}(S)$ has the same eigenvalues, algebraic and geometric multiplicities, and Jordan structure as $\mathbf{P}(e_{1})$. At a fixed thermodynamic state, an eigenvalue degeneracy therefore cannot occur in only one spatial direction. Under the conditions previously imposed on the transverse eigenspeeds, the system is weakly hyperbolic as long as $\Delta_{L}\geq 0$ and Eqs. \eqref{eqs::Positive_real_x} are satisfied.

To establish strong hyperbolicity, it remains to determine under which conditions the right eigenvectors of
$\mathbf{P}(e_{1})$ form a complete basis. Writing these eigenvectors as the columns of $\mathbf{T}(e_{1})$, the corresponding eigenvectors in an arbitrary spatial direction are given by
\begin{align}
    \mathbf{T}(S)
    &= \mathbf{R}(\mathcal{R})\mathbf{T}(e_{1}).
\end{align}
In the local orthonormal spatial basis, the induced
rotation $\mathbf{R}(\mathcal{R})$ is orthogonal.
Therefore, whenever $\mathbf{T}(e_{1})$ is invertible, the Euclidean operator norm gives
\begin{align}
    \Vert\mathbf{T}(S)\Vert
    + \Vert\mathbf{T}(S)^{-1}\Vert
    &=
    \Vert\mathbf{T}(e_{1})\Vert
    + \Vert\mathbf{T}(e_{1})^{-1}\Vert
    = \mathcal{K},
\end{align}
where $\mathcal{K}$ is finite and independent of the spatial direction.

We therefore next construct the right eigenvectors and determine the conditions under which they form a complete basis, completing the strong hyperbolicity proof. \\

\subsection{The fluid frame : strong hyperbolicity}

Making use of the rotational covariance established in the previous subsection, we again consider the spatial direction given in Eq. \eqref{eq::Spatial_direction}. The eigenvectors for any other spatial direction can then be obtained by the rotation described above. The right eigenvectors are determined by
\begin{align} \label{eq::Right-eigenvector-equation}
    \mathbf{P}(S) \mathbf{r} &= \lambda \mathbf{r},
\end{align}
As before, we make use of the block-diagonal structure of the reordered principal symbol and instead consider
\begin{align}
    \hat{\mathbf{P}}(S) \hat{\mathbf{r}} &= \lambda \hat{\mathbf{r}},
\end{align}
where the right eigenvectors follow the structure in Eq. \eqref{eq::Upperframe_temporal_matrix}, that is in zero-block, longitudinal block, and the two transverse blocks as so:
\begin{align}\label{eq::right_eigenvectors_block}
    \hat{\mathbf{r}}= \mathbf{r}^{(0)} \oplus \mathbf{r}^{(L)} \oplus \mathbf{r}^{(T_{1})} \oplus \mathbf{r}^{(T_{2})}.
\end{align}
As for the zeroth blocks and transverse structure, the eigenvectors are easily computed using Eq. \eqref{eq::Right-eigenvector-equation}. Recall that the longitudinal sector contains two zero eigenspeeds, and similar the transverse sectors contain 3 each. For the zeroth sector, we find the following right eigenvectors:
\begin{equation}
    \begin{aligned}
        \mathbf{r}^{(0)}_{1}
        &= \big{(}0,0,0,0,0,0,1\big{)}^{T},\\
        \mathbf{r}^{(0)}_{2}
        &= \big{(}0,0,0,0,0,1,0\big{)}^{T},\\
        \mathbf{r}^{(0)}_{3}
        &= \big{(}0,0,0,0,1,0,0\big{)}^{T},\\
        \mathbf{r}^{(0)}_{4}
        &= \big{(}0,0,0,1,0,0,0\big{)}^{T},\\
        \mathbf{r}^{(0)}_{5}
        &= \big{(}0,0,1,0,0,0,0\big{)}^{T},\\
        \mathbf{r}^{(0)}_{6}
        &= \big{(}0,1,0,0,0,0,0\big{)}^{T},\\
        \mathbf{r}^{(0)}_{7}
        &= \big{(}1,0,0,0,0,0,0\big{)}^{T}.
    \end{aligned}
\end{equation}
These eigenvectors are written in the seven dimensional zero block. In order to retain them in the full system, their 25-component extension are given by 
\begin{align}
    \hat{\mathbf{r}}^{(0)}_{A}
    &= \mathbf{r}^{(0)}_{A}
       \oplus \mathbf{0}_{8}
       \oplus \mathbf{0}_{5}
       \oplus \mathbf{0}_{5},
    & A &= 1,\ldots,7,
\end{align}
where $\mathbf{0}_{m}$ denotes the $m$-component zero column vector. Eigenvectors from the other sectors are extended in the same way, by setting the components outside their respective blocks to zero, according to eq. \eqref{eq::right_eigenvectors_block}. For the transverse sector, we have 
\begin{equation}
    \begin{aligned}
        \mathbf{r}^{(T_{a})}_{1}
        &= \big{(}0,0,0,-1,1\big{)}^{T},
        \\
        \mathbf{r}^{(T_{a})}_{2}
        &= \bigg{(}0,0,-\sqrt{\frac{\eta}{q_{1}}},1,0\bigg{)}^{T},
        \\
        \mathbf{r}^{(T_{a})}_{3}
        &= \bigg{(}0,0,\sqrt{\frac{\eta}{q_{1}}},1,0\bigg{)}^{T},
        \\
        \mathbf{r}^{(T_{a})}_{4}
        &= \big{(}0,1,0,0,0\big{)}^{T},
        \\
        \mathbf{r}^{(T_{a})}_{5}
        &= \big{(}1,0,0,0,0\big{)}^{T},
    \end{aligned}
\end{equation}
where $a=1,2$ labels the two transverse sectors. The vectors $\mathbf{r}^{(T_{a})}_{1}$, $\mathbf{r}^{(T_{a})}_{4}$ and $\mathbf{r}^{(T_{a})}_{5}$ correspond to zero eigenspeeds, while $\mathbf{r}^{(T_{a})}_{2}$ and $\mathbf{r}^{(T_{a})}_{3}$ correspond to $\lambda_{T_a}^{+}$ and $\lambda_{T_a}^{-}$, respectively. While the eigenvectors have identical components within the two transverse blocks, the corresponding eigenvectors of the full system are linearly independent since they have nonzero components in different blocks.

The longitudinal sector is more involved, as was the case for the eigenspeeds. A particular algebraic expression for an eigenvector may vanish for certain choices of transport coefficients. We therefore construct several algebraic expressions satisfying the right eigenvector equation, since a given expression may reduce to the zero vector for particular choices of transport coefficients. For a simple eigenspeed, these representations are proportional whenever they are nonvanishing.

We start by considering only the nonzero longitudinal eigenspeeds and return to the two longitudinal zero speed eigenvectors afterward. Consider a generic right eigenvector:
\begin{align}
    \mathbf{r}^{(L)}
    &= \big{(}u_{1},u_{2},u_{3},u_{4},
              u_{5},u_{6},u_{7},u_{8}\big{)}^{T}.
\end{align}
For a nonzero longitudinal eigenspeed
$\lambda=\lambda_{L,I}^{\pm}$, with $I=1,2,3$,
eq. \eqref{eq::Right-eigenvector-equation} gives
\begin{align} \label{eq::Longitudinal_eigenvector_generic}
    \mathbf{r}^{(L)}
    &= \big{(}
        -\lambda u_{3},-\lambda u_{4},u_{3},u_{4},
        -\lambda u_{6},u_{6},0,0
       \big{)}^{T}.
\end{align}
The remaining equations determine the components $u_{3}$, $u_{4}$ and $u_{6}$. Therefore, in order to determine the eigenvectors for the longitudinal sector, we can simply consider the reduced system $(u_{3},u_{4},u_{6})^{T}$. Substituting the relations in eq. \eqref{eq::Longitudinal_eigenvector_generic} into 
\begin{align}
    \mathbf{P}_{L} \mathbf{r}^{(L)} - \lambda \mathbf{r}^{(L)}  = 0,
\end{align}
we obtain a reduced system for $u_{3},u_{4}$ and $u_{6}$. To express their coefficients
directly in terms of the transport coefficients, we multiply the first two equations by $\mathbb{M}$ and the third by $q_{1}$. Since $\mathbb{M}$ is invertible and $q_{1}\neq 0$, these operations leave the kernel of the reduced system unchanged. The resulting reduced system reads
\begin{align}
    \mathbf{K}_{L}
    \big{(}u_{3},u_{4},u_{6}\big{)}^{T}
    &= 0,
\end{align}
where $\mathbf{K}_{L} = \mathbf{K}_{L}(\lambda)$, and is given by 
\begin{equation} \label{eq::Longitudinal_reduced_matrix}
    \mathbf{K}_{L}
    =
    \left(
    \begin{alignedat}{3}
        &\mathcal{J}_{\varepsilon}
          +\lambda^{2}\mathcal{N}_{\varepsilon}
        &\quad&\mathcal{J}_{n}
          +\lambda^{2}\mathcal{N}_{n}
        &\quad&-\lambda\big{(}\gamma_{1}+\tau_{2}\big{)}
        \\
        &-\lambda\big{(}\mathcal{P}_{\varepsilon}
          +\mathcal{Q}_{\varepsilon}\big{)}
        &\quad&-\lambda\big{(}\mathcal{P}_{n}
          +\mathcal{Q}_{n}\big{)}
        &\quad&q_{1}\lambda^{2}-\Pi_{\mathcal{S}}
        \\
        &\mathcal{Q}_{\varepsilon}
          +\lambda^{2}\mathcal{E}_{\varepsilon}
        &\quad&\mathcal{Q}_{n}
          +\lambda^{2}\mathcal{E}_{n}
        &\quad&-\lambda\big{(}q_{1}+\epsilon_{2}\big{)}
    \end{alignedat}
    \right).
\end{equation}
We order these three reduced equations as baryon, momentum, and energy, matching the ordering used in the following eigenvector construction. This row permutation leaves the kernel unchanged. 

We denote the three rows of $\mathbf{K}_{L}$ by $\mathbf{k}_{1}^{T}, \mathbf{k}_{2}^{T}$ and $\mathbf{k}_{3}^{T}$, which allow us to construct 
\begin{align}
    \begin{aligned}
        \mathbf{u}_{12} &= \mathbf{k}_{1}\times \mathbf{k}_{2} 
    \\
    \mathbf{u}_{23} &= \mathbf{k}_{2}\times \mathbf{k}_{3}
    \\
    \mathbf{u}_{31} &= \mathbf{k}_{3}\times \mathbf{k}_{1}.
    \end{aligned}
\end{align}
At a characteristic root, $\det \mathbf{K}_{L} = 0$, each nonvanishing vector above belongs to the kernel of $\mathbf{K}_{L}$. Again, for the sake of compactness, it is useful to define the following relations for each $\mathbf{u}_{ij}$ defined above. For $\mathbf{u}_{12}$, we define
\begin{subequations}
\begin{align}
    \mathcal{D}_{12}(\lambda^{2}    ) &= [\mathcal{P}, \mathcal{J}] + [\mathcal{Q},\mathcal{J}] + ([\mathcal{P},\mathcal{N}] - [\mathcal{N},\mathcal{Q}])\lambda^{2} 
    \\
    \mathcal{H}_{12}(\lambda^{2}) &= ((\gamma_{1} + \tau_{2})(\mathcal{P}_{n} + \mathcal{Q}_{n}) - \mathcal{N}_{n}(q_{1}\lambda^{2} - \Pi_{\mathcal{S}}))\lambda^{2}  \notag
    \\
    & \ \ \ - \mathcal{J}_{n}(q_{1}\lambda^{2} - \Pi_{\mathcal{S}})
    \\
    \mathcal{G}_{12}(\lambda^{2}) &= ((\gamma_{1} + \tau_{2})(\mathcal{P}_{\varepsilon} + \mathcal{Q}_{\varepsilon}) - \mathcal{N}_{\varepsilon}(q_{1}\lambda^{2} - \Pi_{\mathcal{S}}))\lambda^{2}  \notag
    \\
    & \ \ \ - \mathcal{J}_{\varepsilon}(q_{1}\lambda^{2} - \Pi_{\mathcal{S}})
\end{align}
while for $\mathbf{u}_{23}$:
\begin{align}
    \mathcal{D}_{23}(\lambda^{2}) &= [\mathcal{P},\mathcal{Q}] -  ([\mathcal{E},\mathcal{P}] + [\mathcal{E},\mathcal{Q}])\lambda^{2} 
    \\
    \mathcal{H}_{23}(\lambda^{2}) &= (q_{1} + \epsilon_{2}) \mathcal{P}_{n} \lambda^{2} + \mathcal{Q}_{n}(\epsilon_{2}\lambda^{2} + \Pi_{\mathcal{S}}) \notag
    \\
    & \ \ \ - \mathcal{E}_{n}(q_{1}\lambda^{2} - \Pi_{\mathcal{S}})\lambda^{2}
    \\
    \mathcal{G}_{23}(\lambda^{2}) &= (q_{1} + \varepsilon_{2})\mathcal{P}_{\varepsilon} \lambda^{2} + \mathcal{Q}_{\varepsilon}(\epsilon_{2}\lambda^{2} + \Pi_{\mathcal{S}})  \notag
    \\
    & \ \ \ - \mathcal{E}_{\varepsilon}(q_{1}\lambda^{2} - \Pi_{\mathcal{S}})\lambda^{2}
\end{align}
and lastly, for $\mathbf{u}_{31}$,
\begin{align}
    \mathcal{D}_{31}(\lambda^{2}) &= [\mathcal{Q},\mathcal{J}] + ([\mathcal{E},\mathcal{J}] - [\mathcal{N},\mathcal{Q}])\lambda^{2} + [\mathcal{E},\mathcal{N}]\lambda^{4} 
    \\
    \mathcal{H}_{31}(\lambda^{2}) &= (\gamma_{1} + \tau_{2})(\mathcal{Q}_{n} + \mathcal{E}_{n}\lambda^{2}) \notag
    \\
    & \ \ \ - (q_{1} + \epsilon_{2})(\mathcal{J}_{n} + \mathcal{N}_{n}\lambda^{2})
    \\
    \mathcal{G}_{31}(\lambda^{2}) &= (\gamma_{1} + \tau_{2})(\mathcal{Q}_{\varepsilon} + \mathcal{E}_{\varepsilon}\lambda^{2}) \notag
    \\
    & \ \ \ - (q_{1} + \epsilon_{2})(\mathcal{J}_{\varepsilon} + \mathcal{N}_{\varepsilon}\lambda^{2}). 
\end{align}
\end{subequations}
The right eigenvectors for the longitudinal sector is then given by two longitudinal zero speed eigenvectors, which are
\begin{equation}
    \begin{aligned}
        \mathbf{r}^{(L)}_{1}
        &= \bigg{(}
            0,0,0,0,0,
            \frac{2\eta-\Pi_{\mathcal{S}}}{\Pi_{\mathcal{S}}},
            0,1
           \bigg{)}^{T},
        \\
        \mathbf{r}^{(L)}_{2}
        &= \bigg{(}
            0,0,0,0,0,
            \frac{2\eta-\Pi_{\mathcal{S}}}{\Pi_{\mathcal{S}}},
            1,0
           \bigg{)}^{T}.
    \end{aligned}
\end{equation}
The remaining 6 are the nonzero longitudinal eigenspeeds. The cross products give the following candidate eigenvectors, up to an overall nonzero normalization:
\begin{subequations}\label{eq::Longitudinal_candidates}
\begin{align}
    \mathbf{r}^{(L)}_{pq}(\lambda)
    &=
    \big{(}
        -\lambda\mathcal{H}_{pq},
        \lambda\mathcal{G}_{pq},
        \mathcal{H}_{pq},-\mathcal{G}_{pq},
    \notag\\
    &\qquad
        \lambda^{2}\mathcal{D}_{pq},
        -\lambda\mathcal{D}_{pq},0,0
    \big{)}^{T},
    \qquad pq=12,23,
    \\
    \mathbf{r}^{(L)}_{31}(\lambda)
    &=
    \big{(}
        -\lambda^{2}\mathcal{H}_{31},
        \lambda^{2}\mathcal{G}_{31},
        \lambda\mathcal{H}_{31},-\lambda\mathcal{G}_{31},
    \notag\\
    &\qquad
        \lambda\mathcal{D}_{31},
        -\mathcal{D}_{31},0,0
    \big{)}^{T}.
\end{align}
\end{subequations}
Here, all functions $\mathcal{D}_{pq}$, $\mathcal{H}_{pq}$ and $\mathcal{G}_{pq}$ are evaluated at $\lambda^{2}$.

For each simple eigenspeed $\lambda=\lambda_{L,I}^{\pm}$, we select a nonvanishing candidate. Since
$\mathbf{K}_{L}(\lambda)$ then has rank two, at least one of its row cross products is nonzero. All nonvanishing candidates at the same simple eigenspeed are proportional. Evaluating the chosen candidates at the six distinct nonzero longitudinal eigenspeeds gives six independent eigenvectors. Together with the two zero-speed eigenvectors, these form a basis for the longitudinal block.

At a semisimple double root, $\mathbf{K}_{L}$ has rank one, while at a semisimple triple root, it vanishes. The row cross products therefore vanish at these repeated eigenspeeds, although the corresponding
kernels have dimensions two and three, respectively. We therefore construct a basis of these kernels directly and use Eq. \eqref{eq::Longitudinal_eigenvector_generic} to obtain the corresponding right eigenvectors.

For a double root, semisimplicity is equivalent to
\begin{align}
    \operatorname{rank}\mathbf{K}_{L} &= 1.
\end{align}
This requires all $2\times2$ minors to vanish and at least one matrix entry to remain nonzero. The expanded coefficient conditions are provided in the Mathematica notebook~\cite{BDNK_SH_Notebook}.

For a triple root, semisimplicity is equivalent to
\begin{align}
    \mathbf{K}_{L} &= 0.
\end{align}
Under the causality and nondegeneracy assumptions imposed above, this gives the equalities
\begin{align}
    \begin{aligned}
        \mathcal{J}_{\varepsilon}
    &= \frac{\alpha_{2}}{3\alpha_{3}}\mathcal{N}_{\varepsilon},
    &
    \mathcal{J}_{n}
    &= \frac{\alpha_{2}}{3\alpha_{3}}\mathcal{N}_{n},
    \\
    \mathcal{P}_{\varepsilon}+\mathcal{Q}_{\varepsilon}
    &= 0,
    &
    \mathcal{P}_{n}+\mathcal{Q}_{n}
    &= 0,
    \\
    \mathcal{Q}_{\varepsilon}
    &= \frac{\alpha_{2}}{3\alpha_{3}}\mathcal{E}_{\varepsilon},
    &
    \mathcal{Q}_{n}
    &= \frac{\alpha_{2}}{3\alpha_{3}}\mathcal{E}_{n},
    \\
    \gamma_{1}+\tau_{2}
    &= 0,
    &
    q_{1}+\epsilon_{2}
    &= 0,
    \\
    \Pi_{\mathcal{S}}
    &= -\frac{\alpha_{2}}{3\alpha_{3}}q_{1}.
    \end{aligned}
\end{align}
The first order derivative transport coefficients can depend on the thermodynamic fields, as can the thermodynamic dependent coefficients. These constraints therefore need to be investigated for each EoS individually. If triple roots appear and the above equalities are not satisfied, the system is not strongly hyperbolic at those states. Similarly, the double roots appearing in eq. \eqref{eqs::Longitudinal_Branches_two} must satisfy their corresponding semisimplicity conditions. These requirements depend on the chosen transport coefficients and the EoS,
which emphasizes the importance of investigating which hydrodynamic frames remain strongly hyperbolic throughout
the thermodynamic domain of interest.

Under the conditions established above, $\mathbf{P}(e_{1})$ admits a complete basis of 25 linearly independent eigenvectors. Making use of the rotational covariance established in the previous subsection, the principal symbol $\mathbf{P}(S)$ therefore admits a complete eigenvector basis for every unit spatial direction, with the corresponding diagonalizer and its inverse uniformly bounded over all unit spatial directions.

Under the causality and nondegeneracy assumptions imposed above, we therefore find that the system is strongly hyperbolic for $\Delta_{L}>0$. The cases with $\Delta_{L}=0$ are also strongly hyperbolic provided that the corresponding semisimplicity conditions hold whenever double or triple longitudinal roots appear.

We also wish to investigate strong  hyperbolicity in the lowercase frame, where the future-directed timelike unit normal is not general aligned with the fluid velocity. In particular, we wish to determine the conditions under which the characteristic speeds remain within the light cone and strong hyperbolicity is preserved for every future-directed timelike unit normal. Before moving to the lowercase frame, we first present the left eigenvectors and the corresponding characteristic variables.

\subsection{The fluid frame : characteristic variables}
Having constructed a complete basis of right eigenvectors, we now determine the corresponding left eigenvectors and
characteristic variables. The left eigenvectors satisfy
\begin{align}
    \hat{\boldsymbol{\ell}}_{A}\hat{\mathbf{P}}(S)
    &= \lambda_{A}\hat{\boldsymbol{\ell}}_{A}.
\end{align}
We choose their normalization such that
\begin{align}
    \hat{\boldsymbol{\ell}}_{A}\hat{\mathbf{r}}_{B}
    &= \delta_{AB}.
\end{align}
Thus, if $\hat{\mathbf{T}}$ is the matrix whose columns are the right eigenvectors, the rows of $\hat{\mathbf{T}}^{-1}$ are the corresponding left eigenvectors. Here again, the hat denotes the same block structure as for the right eigenvectors, and the full left eigenvectors are obtained by setting the components outside their respective sectors to zero. We find the left eigenvectors for the zero structure to be 
\begin{align}
    \boldsymbol{\ell}^{(0)}_{A}
    &= \big{(}\mathbf{r}^{(0)}_{A}\big{)}^{T},
    & A&=1,\ldots,7.
\end{align}
For each transverse sector, the left eigenvectors are
\begin{align}
    \begin{aligned}
        \boldsymbol{\ell}^{(T_a)}_{1}
    &= \big{(}0,0,0,0,1\big{)},
    \\
    \boldsymbol{\ell}^{(T_a)}_{2}
    &= \bigg{(}
        0,0,-\frac{1}{2\lambda_{T_a}^{+}},
        \frac{1}{2},\frac{1}{2}
       \bigg{)},
    \\
    \boldsymbol{\ell}^{(T_a)}_{3}
    &= \bigg{(}
        0,0,-\frac{1}{2\lambda_{T_a}^{-}},
        \frac{1}{2},\frac{1}{2}
       \bigg{)},
    \\
    \boldsymbol{\ell}^{(T_a)}_{4}
    &= \big{(}0,1,0,0,0\big{)},
    \\
    \boldsymbol{\ell}^{(T_a)}_{5}
    &= \big{(}1,0,0,0,0\big{)},
    & a&=1,2.
    \end{aligned}
\end{align}
The two longitudinal left eigenvectors associated with zero eigenspeeds are
\begin{align}
    \begin{aligned}
        \boldsymbol{\ell}^{(L)}_{1}
    &= \big{(}0,0,0,0,0,0,0,1\big{)},
    \\
    \boldsymbol{\ell}^{(L)}_{2}
    &= \big{(}0,0,0,0,0,0,1,0\big{)}.
    \end{aligned}
\end{align}
For a nonzero longitudinal eigenspeed $\lambda$, let
$\mathbf{w}=(w_{1},w_{2},w_{3})$ satisfy
\begin{align}
    \mathbf{w}\mathbf{K}_{L}(\lambda)&=0.
\end{align}
For a simple longitudinal eigenspeed, similar to the construction of the right eigenvectors, we can construct cross products of the columns of $\mathbf{K}_{L}$ to obtain the following candidates for the left eigenvectors
\begin{align}
    \begin{aligned}
        \mathbf{w}_{12}
    &= \big{(}
        -\lambda \mathcal{D}_{23},\,\mathcal{D}_{31},\,\lambda \mathcal{D}_{12}
       \big{)},
    \\
    \mathbf{w}_{23}
    &= \big{(}
        \mathcal{H}_{23},\,-\lambda\mathcal{H}_{31},
        \,\mathcal{H}_{12}
       \big{)},
    \\
    \mathbf{w}_{31}
    &= \big{(}
        -\mathcal{G}_{23},\,\lambda\mathcal{G}_{31},
        \,\mathcal{G}_{12}
       \big{)}.
    \end{aligned}
\end{align}
As we wish to represent the characteristics independent of the candidate choice, we choose any nonvanishing candidate and denote its three components by 
\begin{equation*}
    \mathbf{w} = (w_{1},w_{2},w_{3}).
\end{equation*}
Here, the subscripts $12,23$ and $31$ label the candidate vectors, whereas $w_{1},w_{2}$ and $w_{3}$ denote the components of the selected candidate. For example, if we choose $\mathbf{w} = \mathbf{w}_{12}$, the components read
\begin{align}
    \begin{aligned}
        w_{1}&=-\lambda \mathcal{D}_{23},
    &
    w_{2}&=\mathcal{D}_{31},
    &
    w_{3}&=\lambda \mathcal{D}_{12}.
    \end{aligned}
\end{align}
The corresponding unnormalized left eigenvector $\widetilde{\boldsymbol{\ell}}^{(L)} =(\widetilde{\ell}_{1},\ldots,\widetilde{\ell}_{8})$ has components
\begin{align}
    \begin{split}
        \widetilde{\ell}_{1}
    &= w_{1}\mathcal{N}_{\varepsilon}
       +w_{3}\mathcal{E}_{\varepsilon},
    \\
    \widetilde{\ell}_{2}
    &= w_{1}\mathcal{N}_{n}
       +w_{3}\mathcal{E}_{n},
    \\
    \widetilde{\ell}_{3}
    &= -\lambda\widetilde{\ell}_{1}
       +w_{2}\big{(}\mathcal{P}_{\varepsilon}
                   +\mathcal{Q}_{\varepsilon}\big{)},
    \\
    \widetilde{\ell}_{4}
    &= -\lambda\widetilde{\ell}_{2}
       +w_{2}\big{(}\mathcal{P}_{n}+\mathcal{Q}_{n}\big{)},
    \\
    \widetilde{\ell}_{5}
    &= q_{1}w_{2},
    \\
    \widetilde{\ell}_{6}
    &= \big{(}\gamma_{1}+\tau_{2}\big{)}w_{1}
       -\lambda q_{1}w_{2}
       +\big{(}q_{1}+\epsilon_{2}\big{)}w_{3},
    \\
    \widetilde{\ell}_{7}
    &= \widetilde{\ell}_{8}
     = \frac{2\eta-\Pi_{\mathcal{S}}}{\lambda}w_{2}.
    \end{split}
\end{align}
For a simple longitudinal eigenspeed, we define a normalization denominator to normalize the left eigenvector against the chosen nonvanishing right eigenvector according to
\begin{subequations}
    \begin{align}
    \mathcal{Z}
    &= \widetilde{\boldsymbol{\ell}}^{(L)}
       \mathbf{r}^{(L)},
    \\
    \boldsymbol{\ell}^{(L)}
    &= \frac{\widetilde{\boldsymbol{\ell}}^{(L)}}{\mathcal{Z}}.
\end{align}
\end{subequations}
For semisimple repeated longitudinal eigenspeeds, the corresponding bases of left and right eigenvectors are chosen to be dual to one another. The characteristic variables can be determined by projecting the perturbation of the state vector onto the left eigenvectors
\begin{align}
    \chi_{A}
    &= \hat{\boldsymbol{\ell}}_{A}\,\delta\hat{U}.
\end{align}
Equivalently, collecting all characteristic variables into a column vector gives
\begin{align}
    \boldsymbol{\chi}
    &= \hat{\mathbf{T}}^{-1}\delta\hat{U}.
\end{align}
Here, $\delta\hat{U}$ denotes a perturbation of the reordered state vector, and each $\chi_{A}$ corresponds to the eigenspeed $\lambda_{A}$. 

To express the characteristic variables in terms of $\varepsilon$, $n$ and $u^{\mu}$, we introduce
\begin{align}
    \mathscr{D}_{u} &= u^{\mu}\nabla_{\mu},
    &
    \mathscr{D}_{S} &= S^{\mu}\nabla_{\mu}.
\end{align}
Here, $\mathscr{D}_{2}$ and $\mathscr{D}_{3}$ denote derivatives along the two transverse spatial basis vectors. We use the local comoving orthonormal basis with $S^{i}=(1,0,0)$. The following expressions apply to the frozen principal system, with the perturbations satisfying the linearized auxiliary-variable definitions in Eq. \eqref{eqs::First_order_system}. 
The fifteen characteristic variables associated with zero eigenspeeds are
\begin{align}
    \begin{aligned}
        \chi_{0}^{(\varepsilon)} &= \delta\varepsilon,
        &
        \chi_{0}^{(n)} &= \delta n,
        \\
        \chi_{0}^{(u)} &= \delta u^{1},
        &
        \chi_{0}^{(u)a} &= \delta u^{a},
        \\
        \chi_{0,a}^{(\varepsilon)} &= \mathscr{D}_{a}\delta\varepsilon,
        &
        \chi_{0,a}^{(n)} &= \mathscr{D}_{a}\delta n,
        \\
        \chi_{0,a}^{(u)} &= \mathscr{D}_{a}\delta u^{1},
        &
        \chi_{0,a}^{(u)b} &= \mathscr{D}_{a}\delta u^{b}.
    \end{aligned}
\end{align}
Here, $a,b=2,3$ denote the transverse spatial indices. The fifteen characteristic variables associated with zero eigenspeeds thus consist of three scalars, four transverse vectors and one transverse rank two tensor. The four propagating transverse characteristic variables
are
\begin{align}
    \begin{aligned}
        \chi_{T_{1}}^{\pm}
    &= \frac{1}{2}\bigg{(}
        \mathscr{D}_{2}\delta u^{1}
        +\mathscr{D}_{S}\delta u^{2}
        \mp\sqrt{\frac{q_{1}}{\eta}}\,
             \mathscr{D}_{u}\delta u^{2}
       \bigg{)},
    \\
    \chi_{T_{2}}^{\pm}
    &= \frac{1}{2}\bigg{(}
        \mathscr{D}_{3}\delta u^{1}
        +\mathscr{D}_{S}\delta u^{3}
        \mp\sqrt{\frac{q_{1}}{\eta}}\,
             \mathscr{D}_{u}\delta u^{3}
       \bigg{)}.
    \end{aligned}
\end{align}
For a nonzero longitudinal eigenspeed $\lambda$, let
$\boldsymbol{\ell}^{(L)}(\lambda)
=(\ell_{1},\ldots,\ell_{8})$ denote the corresponding
normalized left eigenvector. Its characteristic variable
is
\begin{align}
    \chi_{L}(\lambda)
    &= \frac{1}{\mathcal{Z}}\bigg{[}
       \big{(}
           w_{1}\mathcal{N}_{\varepsilon}
           +w_{3}\mathcal{E}_{\varepsilon}
       \big{)}
       \big{(}\mathscr{D}_{u}
              -\lambda\mathscr{D}_{S}\big{)}
       \delta\varepsilon \notag
    \\
    &\quad
       +\big{(}
           w_{1}\mathcal{N}_{n}
           +w_{3}\mathcal{E}_{n}
       \big{)}
       \big{(}\mathscr{D}_{u}
              -\lambda\mathscr{D}_{S}\big{)}
       \delta n \notag
    \\
    &\quad
       +w_{2}\big{(}
           \mathcal{P}_{\varepsilon}
           +\mathcal{Q}_{\varepsilon}
       \big{)}\mathscr{D}_{S}\delta\varepsilon \notag
    \\
    &\quad
       +w_{2}\big{(}
           \mathcal{P}_{n}+\mathcal{Q}_{n}
       \big{)}\mathscr{D}_{S}\delta n \notag
    \\
    &\quad
       +q_{1}w_{2}
       \big{(}\mathscr{D}_{u}
              -\lambda\mathscr{D}_{S}\big{)}
       \delta u^{1} \notag
    \\
    &\quad
       +\big{(}
           (\gamma_{1}+\tau_{2})w_{1}
           +(q_{1}+\epsilon_{2})w_{3}
       \big{)}\mathscr{D}_{S}\delta u^{1} \notag
    \\
    &\quad
       +\frac{2\eta-\Pi_{\mathcal{S}}}{\lambda}w_{2}
       \big{(}
           \mathscr{D}_{2}\delta u^{2}
           +\mathscr{D}_{3}\delta u^{3}
       \big{)}
       \bigg{]}.
\end{align}
For a simple eigenspeed, the coefficients are obtained from the normalized candidates given above. At a semisimple repeated eigenspeed, each independent left eigenvector in the chosen dual basis defines a separate
characteristic variable through the same expression.

Due to our first order reduction, the characteristic variables of ideal hydrodynamics in the fluid frame found in~\cite{PhysRevD.97.123009} cannot be obtained directly by setting all first order transport coefficients to zero. This is also evident from the fact that the temporal principal matrix $\mathbf{A}^{(u)}$ becomes singular for $q_{1}=0$. To obtain the characteristic variables of ideal hydrodynamics, one must instead take this limit in the original equations of motion before performing the first order reduction.

However, the characteristic structure shares some similarities with ideal hydrodynamics, particularly in the separation into longitudinal and transverse sectors. The characteristic variables associated with zero eigenspeeds consist of perturbations of the original hydrodynamic fields and their transverse spatial derivatives. In ideal hydrodynamics, the transverse velocity perturbations are associated with zero eigenspeeds in the fluid frame, while in our system the propagating transverse fields combine fluid acceleration with shear-type velocity gradients. The longitudinal fields couple the energy density and baryon density derivatives to the longitudinal acceleration and velocity gradients, resembling the coupling between the corresponding hydrodynamic fields in ideal hydrodynamics. An important difference is that the propagating characteristic structure generally depends on the choice of hydrodynamic frame. While the definitions of the hydrodynamic fields are fixed in ideal hydrodynamics, the introduction of dissipative corrections gives rise to a freedom in how these fields are defined outside of equilibrium. This freedom is also reflected in the characteristic structure through its dependence on the first order transport coefficients.

\subsection{The Eulerian frame}
We now follow the dual-frame argument of~\cite{PhysRevD.97.123009} to relate the characteristic problem in the fluid frame to that in the Eulerian frame. The purpose is to determine whether the causality and strong hyperbolicity conditions obtained in the fluid frame remain sufficient for the Eulerian frame. The distinction is that the Eulerian timelike unit normal $n^{\mu}$ is typically not aligned with the fluid velocity $N^{\mu}=u^{\mu}$. Therefore, we must determine whether the derivative along $n^{\mu}$ can be isolated and whether the resulting principal symbol has real eigenvalues and a complete eigenvector basis, with the uniform bound required for strong hyperbolicity. Given our first order reduced system in Eqs. \eqref{eqs::First_order_system}, we start from the fluid frame decomposition in Eq. \eqref{eq::PDE_two},
\begin{align}
    \mathbf{A}^{(u)}u^{\sigma}\nabla_{\sigma}U
    +(\mathbf{A}^{\perp})^{\sigma}\nabla_{\sigma}U
    &= \mathbf{S},
\end{align}
where, $U$ is the state vector defined in Eq. \eqref{eq::state_vector}. In order to perform the analysis in the Eulerian frame we follow the convention used in~\cite{PhysRevD.97.123009}, which requires to place the spatial derivatives on the right hand side. This can be done since the temporal matrix in Eq. \eqref{eq::Upperframe_temporal_matrix} is invertible under the conditions in Eqs.~\eqref{eqs::Temporal_invertability}. We therefore can write
\begin{align}
    u^{\sigma}\nabla_{\sigma}U
    &=\mathbf{B}^{\sigma}\nabla_{\sigma}U+\mathbf{S}',
    \label{eq::Uppercase_step_one_system}
\end{align}
where
\begin{subequations}
    \begin{align}
        \mathbf{B}^{\mu}
        &=-\big{(}\mathbf{A}^{(u)}\big{)}^{-1}
           (\mathbf{A}^{\perp})^{\mu},
        \\
        \mathbf{S}'
        &=\big{(}\mathbf{A}^{(u)}\big{)}^{-1}\mathbf{S}.
    \end{align}
\end{subequations}
Consequently, for a spatial covector $S_{\mu}$ in the fluid frame, we have
\begin{align}
    \mathbf{B}^{S} &= S_{\sigma}\mathbf{B}^{\sigma} = - \mathbf{P}(S).
\end{align}
The minus sign follows from moving the spatial principal part to the right hand side and must therefore be retained when relating the eigenvalues to those obtained in the fluid frame analysis. The source term $\mathbf{S}'$ does not contribute to the principal symbol. Following the notation summarized in Table \ref{tab::Frame_relations}, the left hand side of Eq. \eqref{eq::Uppercase_step_one_system} can be written as
\begin{align}
    u^{\sigma}\nabla_{\sigma}U &= W \nabla_{n}U + \hat{v}^{\sigma}D_{\sigma}U,
\end{align}
where we have introduced the shorthand notation
\begin{align}
    \nabla_{n} &= n^{\sigma}\nabla_{\sigma} & D_{\mu} &= {\gamma^{\sigma}}_{\mu}\nabla_{\sigma}.
\end{align}
Here, ${\gamma^{\mu}}_{\nu}$ is the Eulerian frame projector given in Table \ref{tab::Frame_relations}. Using the decomposition $\nabla_{\sigma}=D_{\sigma}-n_{\sigma}\nabla_{n}$ and the relation $n_{\sigma}=W(N_{\sigma}+V_{\sigma})$, we can write the right hand side of Eq. \eqref{eq::Uppercase_step_one_system} as
\begin{align}
    \mathbf{B}^{\sigma}\nabla_{\sigma}U &= {\gamma^{\rho}}_{\sigma}\mathbf{B}^{\sigma}D_{\rho}U - W \mathbf{B}^{V}\nabla_{n}U,
\end{align}
where
\begin{align}
    \mathbf{B}^{V} &= V_{\sigma}\mathbf{B}^{\sigma} & N_{\sigma}\mathbf{B}^{\sigma} &= 0.
\end{align}
The second term follows from the fact that $N_{\sigma}\mathbf{B}^{\sigma}=0$, which gives $n_{\sigma}\mathbf{B}^{\sigma}=W\mathbf{B}^{V}$. Collecting the derivatives along $n^{\mu}$ on the left hand side, we obtain
\begin{align}
    W\big{(}\mathbb{I}+\mathbf{B}^{V}\big{)}
    \nabla_{n}U
    &=
    \big{(}
        {\gamma^{\rho}}_{\sigma}\mathbf{B}^{\sigma}
        -\hat{v}^{\rho}\mathbb{I}
    \big{)}D_{\rho}U+\mathbf{S}',
    \label{eq::Lowerframe_before_inversion}
\end{align}
which gives the first order PDE system relative to the Eulerian timelike unit normal, analogous to the fluid frame decomposition in Eq. \eqref{eq::PDE_two}. Although $\mathbf{B}^{\mu}$ is spatial with respect to the fluid velocity, it need not be spatial with respect to $n^{\mu}$. Its contribution to the derivative along $n^{\mu}$ therefore changes the temporal matrix.

The temporal principal matrix in Eq. \eqref{eq::Lowerframe_before_inversion} is $W\big{(}\mathbb{I}+\mathbf{B}^{V}\big{)}$. Since $W\geq 1$, we can isolate the Eulerian time derivative provided that $\mathbb{I}+\mathbf{B}^{V}$ is invertible. We retain the compact form here and provide the full matrix in the accompanying Mathematica notebook~\cite{BDNK_SH_Notebook}. The determinant is given by
\begin{align}
    \begin{split}
        \det \big{(}\mathbb{I} + \mathbf{B}^{V}\big{)} &= \bigg{(} 1 - \frac{\eta}{q_{1}} \vert V \vert^{2}\bigg{)}^{2} 
        \\
        & 
        \ \ \ \bigg{(} 1 + \frac{\alpha_{2}}{\alpha_{3}}\vert V \vert^{2} + \frac{\alpha_{1}}{\alpha_{3}}\vert V \vert^{4} + \frac{\alpha_{0}}{\alpha_{3}}\vert V \vert^{6} \bigg{)}.
    \end{split}
\end{align}
Using the Viète relations, the longitudinal factor can be written as 
\begin{align}
    \prod_{I=1}^{3}(1 - \vert V \vert^{2} x_{I} ) .
\end{align}
Thus, provided that $\Delta_{L}\geq0$ and eqs. \eqref{eq::Transverse_causality},
\eqref{eqs::Positive_real_x} and \eqref{eqs::Causality_of_x} are satisfied, the
determinant is strictly positive since $\vert V\vert<1$. We can also show this directly from the fluid frame eigenspeeds, without evaluating the determinant
explicitly.

For $V^{\mu}\neq0$, we first introduce a unit
fluid frame spatial vector parallel to the boost vector,
\begin{align}
    V^{\mu} &= \vert V\vert S_{V}^{\mu},
    &
    N_{\sigma}S_{V}^{\sigma} &= 0,
    &
    (S_{V})_{\sigma}S_{V}^{\sigma} &= 1.
\end{align}
Since $\mathbf{B}^{\mu}$ is contracted linearly
with the spatial direction, we have
\begin{align}
    \mathbf{B}^{V}
    &= \vert V\vert\mathbf{B}^{S_{V}}
     = -\vert V\vert\mathbf{P}(S_{V}).
\end{align}
Therefore, the temporal matrix is directly related to the fluid frame principal symbol in the direction of the boost. More explicitly, if
\begin{align}
    \mathbf{P}(S_{V})\mathbf{r}_{A}
    &= \lambda_{A}[S_{V}]\mathbf{r}_{A},
\end{align}
then
\begin{align}
    \big{(}\mathbb{I}+\mathbf{B}^{V}\big{)}
    \mathbf{r}_{A}
    &=
    \big{(}1-\vert V\vert\lambda_{A}[S_{V}]\big{)}
    \mathbf{r}_{A}.
\end{align}
Thus, we can determine whether the temporal matrix is invertible directly from the fluid frame eigenspeeds. Under the causality conditions stated here, $\vert\lambda_{A}[S_{V}]\vert\leq1$. Consequently,
\begin{align}
    1-\vert V\vert\lambda_{A}[S_{V}]
    &\geq
    1-\vert V\vert\vert\lambda_{A}[S_{V}]\vert \notag
    \\
    &\geq1-\vert V\vert>0.
\end{align}
Thus, none of the eigenvalues of
$\mathbb{I}+\mathbf{B}^{V}$ vanish, and the
Eulerian temporal matrix is invertible. While for the special case of $V^{\mu}=0$, $\mathbb{I}+\mathbf{B}^{V}$ is simply the identity. Therefore, we can write the Eulerian frame PDE system as 
\begin{align} \label{eq::Eulerian_pde}
    \nabla_{n}U &= \Tilde{\mathbf{B}}^{\rho}D_{\rho}U + \Tilde{\mathbf{S}},
\end{align}
where 
\begin{align}
    \widetilde{\mathbf{B}}^{\rho}
    &=\frac{1}{W}
      \big{(}\mathbb{I}+\mathbf{B}^{V}\big{)}^{-1}
      \bigg{[}
          \mathbf{B}^{\sigma}
          \big{(}{\gamma^{\rho}}_{\sigma}
                 +\hat{v}^{\rho}V_{\sigma}\big{)} \notag
    \\
    &\qquad
          -\big{(}\mathbb{I}+\mathbf{B}^{V}\big{)}
           \hat{v}^{\rho}
      \bigg{]},
    \\
    \widetilde{\mathbf{S}}
    &=\frac{1}{W}
      \big{(}\mathbb{I}+\mathbf{B}^{V}\big{)}^{-1}
      \mathbf{S}'.
\end{align}
We next investigate the characteristics structure of Eq. \eqref{eq::Eulerian_pde}. Following~\cite{PhysRevD.97.123009}, we choose a lowercse spatial covector $s_{\mu}$ normalized with respect to the inverse boost metric given in Table \ref{tab::Frame_relations}
\begin{align}
    n_{\sigma}s^{\sigma} &= 0, & (\mathbf{g}^{-1})^{\sigma\rho}s_{\sigma}s_{\rho} &= 1.
\end{align}
Where $\mathbf{g}$ is the boost metric, and not the spacetime metric. To retain the right hand side evolution convention of~\cite{PhysRevD.97.123009}, we use 
\begin{align}
    \tilde{\mathbf{P}}(s) &= \Tilde{\mathbf{B}}^{\rho}s_{\rho}.
\end{align}
Thus, the eigenvalues used in this subsection are those of the spatial matrix on the right hand side of Eq. \eqref{eq::Eulerian_pde}. In particular, the corresponding fluid frame matrix is $\mathbf{B}^{S} = - \mathbf{P}(S)$. The covector $s_{\mu}$ is related to the unit fluid frame spatial covetor $S_{\mu}$ by 
\begin{align}
    s_{\mu}
    &=S_{\mu}+W^{2}V^{S}\big{(}N_{\mu}+V_{\mu}\big{)},
    \\
    S_{\mu}
    &=s_{\mu}+\hat{v}^{s}\big{(}N_{\mu}+V_{\mu}\big{)},
\end{align}
where $V^{S} = S_{\sigma}V^{\sigma}$, and we have $W V^{S} = - v^{s}$. The Eulerian frame principal symbol becomes 
\begin{align} \label{eq::Eulerian_Principal_Symbols}
        \tilde{\mathbf{P}}(s) &= \frac{1}{W}\bigg{[}(\mathbb{I} + \mathbf{B}^{V})^{-1}\mathbf{B}^{S} - \hat{v}^{s} \mathbb{I}\bigg{]}.
\end{align}
The explicit principal symbol of the Eulerian frame is much more involved than that of the fluid frame principal symbol. For that reason, we retain this compact form and provide the explicit matrix construction in the Mathematica notebook~\cite{BDNK_SH_Notebook}. Similar for the right and left eigenvectors are explicit given in the Mathematica notebook~\cite{BDNK_SH_Notebook}. The left eigenvectors are determined by those of the fluid frame. Let $\boldsymbol{\varphi}_{\lambda}$ be a left
eigenvector of the principal symbol in
eq. \eqref{eq::Eulerian_Principal_Symbols},
with eigenvalue $\lambda$, such that
\begin{align}
    \boldsymbol{\varphi}_{\lambda}\tilde{\mathbf{P}}(s)
    &= \lambda\boldsymbol{\varphi}_{\lambda}.
\end{align}
Note that here $\lambda$ is not to be confused with a spacetime index, it labels the eigenvalue. We define
\begin{align}
    \mathbf{L}_{\lambda}
    &= \boldsymbol{\varphi}_{\lambda}
       \big{(}\mathbb{I}+\mathbf{B}^{V}\big{)}^{-1}.
\end{align}
The eigenvalue equation then gives
\begin{align}
    \mathbf{L}_{\lambda}
    \bigg{[}
        \mathbf{B}^{S}
        -\big{(}\mathbb{I}+\mathbf{B}^{V}\big{)}
         \big{(}\hat{v}^{s}+W\lambda\big{)}
    \bigg{]} &= 0.
\end{align}
Recall that here we have $\mathbf{B}^{V} = V_{\sigma}\mathbf{B}^{\sigma}$, and $\mathbf{B}^{S} = S_{\sigma}\mathbf{B}^{\sigma}$, while for the sake of compactness, it is useful to define 
\begin{align}
    C_{\mu} &\equiv S_{\mu} - (\hat{v}^{s} + W \lambda) V_{\mu}
    \\
    \mathbf{B}^{C} &\equiv \mathbf{B}^{S} - (\hat{v}^{s} + W \lambda ) \mathbf{B}^{V},
\end{align}
where $\lambda$ denotes the Eulerian eigenvalue of $\tilde{\mathbf{P}}(s)$. Note that $C_{\mu}$ is also spatial in the comoving frame, since both $S_{\mu}$ and $V_{\mu}$ are transverse to the fluid velocity. The eigenvalue equation can be written in a more compact version by 
\begin{align}
    \mathbf{L}_{\lambda}[\mathbf{B}^{C} - (\hat{v}^{s} + W \lambda)\mathbb{I}
    ] = 0.
\end{align}
We can then determine the corresponding unit spatial vector $\mathcal{S}_{\lambda}^{\mu}$ by 
\begin{align}
    \mathcal{S}_{\lambda}^{\mu} = \frac{S^{\mu} - V^{\mu}(\hat{v}^{s} + W \lambda)}{\mathcal{V}},
\end{align}
Here, $\mathcal{V}=\sqrt{C^{\sigma}C_{\sigma}}$. At a characteristic root, $C_{\mu}$ cannot vanish, since otherwise the eigenvalue equation would require
\begin{align}
    \hat{v}^{s} + W\lambda = 0,
\end{align}
which would give $C_{\mu} = S_{\mu} \neq 0$. Therefore, the normalization is well defined, and 
\begin{align}
    N_{\sigma}\mathcal{S}^{\sigma}_{\lambda} &= 0, & \mathcal{S}^{\sigma}_{\lambda}(\mathcal{S}_{\lambda})_{\sigma} &= 1,
\end{align}
and the eigenvalue equation reduces to 
\begin{align} \label{eq::Lowerframe_Eigenvector_equation}
    \mathbf{L}_{\lambda}\bigg{[} \mathbf{B}^{\mathcal{S}_{\lambda}} - \frac{\hat{v}^{s} + W \lambda}{\mathcal{V}}\mathbb{I}\bigg{]} &= 0.
\end{align}
This is the characteristic problem in the comoving frame, but now in the direction $\mathcal{S}_{\lambda}$. Specifically, this direction depends on the Eulerian eigenvalue $\lambda$, where 
\begin{align} \label{eq::Upper_To_Lower_Eigenvalues}
    \beta_{A}[\mathcal{S}_{\lambda}] &= - \lambda_{A}[\mathcal{S}_{\lambda}] = \frac{\hat{v}^{s} + W \lambda}{\mathcal{V}} .
\end{align}
Here, $\lambda_{A}[\mathcal{S}_{\lambda}]$ denotes the fluid frame eigenspeed in the direction $\mathcal{S}_{\lambda}$, with $A$ labeling the characteristic modes  we obtained in the fluid frame. Because of the convention $\mathbf{B}^{\mathcal{S}_{\lambda}} = - \mathbf{P}(\mathcal{S}_{\lambda})$, then $\beta_{A}$ is the eigenvalue with the right hand side evolution convention, while $\lambda_{A}$ retains the convention used in the fluid frame. Using the relations $W V^{S} = - v^{s}$ and $\vert V \vert^{2} = 1 - W^{-2}$, eq. \eqref{eq::Upper_To_Lower_Eigenvalues} reads 
\begin{align}\label{eq::Upper_To_Lower_Eigenvalues_2} 
    \beta_{A}[\mathcal{S}_{\lambda}] &= \frac{W(\lambda + v^{s})}{\sqrt{W^{2}(v^{s} + \lambda)^{2} + 1 + (v^{s})^{2} - \lambda^{2}}}.
\end{align}
As established in Eq. \eqref{eq::Rotation_covariance}, the principal symbols in different unit spatial directions in the fluid frame are related by similarity transformations. Consequently, at a fixed thermodynamic state, the fluid frame eigenspeeds are independent of the spatial direction, even though the direction $\mathcal{S}_{\lambda}$ depends on the Eulerian eigenvalue $\lambda$. We can therefore suppress the direction argument of $\beta_{A}$. Squaring Eq. \eqref{eq::Upper_To_Lower_Eigenvalues_2} gives
\begin{align}\label{eq::Lowerframe_quadratic_relation}
    W^{2}(1- \beta_{A}^{2})(v^{s} + \lambda)^{2} &= \beta_{A}^{2}[1 + (v^{s})^{2} - \lambda^{2}],
\end{align}
which is a quadratic equation in $\lambda$ with discriminant given by
\begin{align}
    \Delta_{\lambda} &= 4 \beta_{A}^{2} W^{2} \bigg{[}1 + \beta_{A}^{2} \bigg{(} \frac{1}{W^{2}} - 1 + (V^{S})^{2} \bigg{)} \bigg{]}.
\end{align}
Since the factor outside the square bracket is nonnegative, we only need to investigate the expression inside the square bracket, which can be written as
\begin{align}
    1 + \beta_{A}^{2} \bigg{(} \frac{1}{W}^{2} - 1 + (V^{S})^{2} \bigg{)} = 1 - \beta_{A}^{2}(\vert V \vert^{2} - (V^{S})^{2}),
\end{align}
since we have $\vert \beta_{A} \vert \leq 1$ and $ \vert V \vert < 1$, then 
\begin{align}
    1 - \beta_{A}^{2}(\vert V \vert^{2} - (V^{S})^{2}) \geq 1 - \beta_{A}^{2}\vert V \vert^{2} > 0.
\end{align}
Therefore, $\Delta_{\lambda} \geq 0$, and $W^{2}(1-\beta_{A}^{2}) + \beta_{A}^{2} > 0$, so the resulting eigenspeeds are real.

Having squared the the eigenvalue relation, we have the solution up to a sign. Therefore, we select the solution consistent with Eq. \eqref{eq::Upper_To_Lower_Eigenvalues}, which gives 
\begin{align}
    \lambda(\beta_{A}) &= - \frac{(1-\beta_{A}^{2}) v^{s}}{1- \beta_{A}^{2} \vert V \vert^{2}}\notag
    \\
    & \ \ \ + \frac{\beta_{A}\sqrt{1 - \beta_{A}^{2}(\vert V \vert^{2} - (V^{S})^{2})}}{W(1- \beta_{A}^{2} \vert V \vert^{2})}.
\end{align}
Observe that in the special case $\beta_{A}=0$, we obtain $\lambda=-v^{s}$. Therefore, the fields with zero eigenspeeds in the fluid frame are advected relative to the Eulerian observer. Since $s_{\mu}$ is normalized with respect to the inverse boost metric, its Eulerian spatial norm satisfies
\begin{align}
    \gamma^{\sigma\rho}s_{\sigma}s_{\rho} &= 1 + (v^{s})^{2}.
\end{align}
Therefore, for the special case $\beta_{A} \neq 0$, eq. \eqref{eq::Lowerframe_quadratic_relation} implies 
\begin{align}
    \lambda^{2} \leq 1 + (v^{s})^{2}.
\end{align}
This also holds for $\beta_{A} = 0$, since $\lambda = - v^{s}$. Thus, the characteristics speed measured using an Eulerian unit spatial covector has magnitude 
\begin{align}
    \frac{\vert \lambda \vert}{\sqrt{ 1 + (v^{s})^{2}}} \leq 1.
\end{align}
The sign here is reversed when the spatial principal part is moved to the left hand side of the evolution equation, but this does not change the causality criteria.

We next obtain the corresponding eigenvectors. Consider $\mathbf{B}^{\mathcal{S}_{\lambda}})$, from eq. \eqref{eq::Lowerframe_Eigenvector_equation} its left eigenvecotrs are given by $\mathcal{L}_{\lambda}$. Therefore, we  can choose it frm the upperframe left eigenvectors already constructed, $\boldsymbol{\ell}_{A}[\mathcal{S}_{\lambda}]$. The corresponding unormalized upperframe left eigenvector is 
\begin{align}
    \tilde{\boldsymbol{\varphi}}_{\lambda}
    &=
    \boldsymbol{\ell}_{A}[\mathcal{S}_{\lambda}]
    \big{(}\mathbb{I}+\mathbf{B}^{V}\big{)}.
    \label{eq::Lowerframe_left_eigenvector}
\end{align}
Similarly, if
\begin{align}
    \mathbf{B}^{\mathcal{S}_{\lambda}}
    \mathbf{r}_{A}[\mathcal{S}_{\lambda}]
    &=
    \beta_{A}\mathbf{r}_{A}[\mathcal{S}_{\lambda}],
\end{align}
then the corresponding fluid frame's right eigenvector is
\begin{align}
    \boldsymbol{\psi}_{\lambda}
    &= \mathbf{r}_{A}[\mathcal{S}_{\lambda}].
    \label{eq::Lowerframe_right_eigenvector}
\end{align}
The left and right eigenvectors used here are written in the same state-vector ordering. We keep the compact notation here, but both the right and left eigenvectors are presented in the Mathematica notebook~\cite{BDNK_SH_Notebook}. We now briefly consider the multiplicities of these eigenvalues. To compare the number of independent eigenvectors and their algebraic multiplicity, we first show that the eigenvalue relation in Eq. \eqref{eq::Upper_To_Lower_Eigenvalues} preserves the root multiplicities. For some fixed $s_{\mu}$, differentiating the right hand side of eq. \eqref{eq::Upper_To_Lower_Eigenvalues_2} with respect to $\lambda$ gives 
\begin{align}
    \frac{\rmd }{\rmd \lambda}\bigg{(} \frac{W(\lambda + v^{s})}{\mathcal{V}}\bigg{)} &= \frac{W[1+ (v^{s})^{2} + v^{s}\lambda]}{\mathcal{V}^{3}} >0,
\end{align}
For causal characteristic roots, we have $\vert \lambda \vert \leq \sqrt{1+(v^{s})^{2}}$, and since $W\geq 1$ and $\mathcal{V}>0$, the derivative is strictly positive. Therefore, the relation in Eq. \eqref{eq::Upper_To_Lower_Eigenvalues} has a nonvanishing derivative at each characteristic root. Since the fluid frame eigenspeeds are independent of the unit spatial direction, as established in Eq. \eqref{eq::Rotation_covariance}, a root of multiplicity $k$ in the characteristic problem in the fluid frame remains a root of multiplicity $k$ in the characteristic problem in the Eulerian frame. Therefore, this also applies to the repeated roots considered in the fluid frame.

Suppose now that an Eulerian frame eigenvalue $\lambda$ has algebraic multiplicity $k$. Its associated fluid frame eigenvalue also has algebraic multiplicity $k$, as established above. Under the strong hyperbolicity conditions established in the fluid frame, there are $k$ linearly independent left eigenvectors $\boldsymbol{\ell}_{1},\ldots,\boldsymbol{\ell}_{k}$ in the associated direction $\mathcal{S}_{\lambda}$. Their Eulerian frame counterparts are then
\begin{align}
    \tilde{\boldsymbol{\varphi}}_{\lambda,i} &= \boldsymbol{\ell}_{i}\big{(}\mathbb{I} + \mathbf{B}^{V}\big{)}, & i &= 1,\ldots,k.
\end{align}
Following the argument in~\cite{PhysRevD.97.123009}, we now show that the transformed eigenvectors remain linearly independent. If these vectors were linearly dependent, there would exist coefficients $c_{i}$, not all zero, such that
\begin{align}
    \sum_{i=1}^{k} c_{i}\tilde{\boldsymbol{\varphi}}_{\lambda,i} &= \bigg{(} \sum_{i=1}^{k} c_{i}\boldsymbol{\ell}_{i}\bigg{)}\big{(}\mathbb{I} + \mathbf{B}^{V}\big{)} = 0.
\end{align}
However, since $\mathbb{I} + \mathbf{B}^{V}$ is invertible, we require the following relation to be satisfied
\begin{align}
    \sum_{i=1}^{k} c_{i}\boldsymbol{\ell}_{i} &= 0.
\end{align}
Since the vectors $\boldsymbol{\ell}_{i}$ are linearly independent, we must have $c_{i}=0$ for every $i$, contradicting the assumption of linear dependence. Thus, the transformed eigenvectors are also linearly independent, and
\begin{align}
    m_{\text{geom}}(\lambda) &= m_{\text{alg}}(\lambda).
\end{align}
This argument includes the semisimple double and triple longitudinal roots, and $\tilde{\mathbf{P}}(s)$ is diagonalizable for every direction satisfying Eq. \eqref{eq::Upper_To_Lower_Eigenvalues}.

To complete the proof of strong hyperbolicity of the Eulerian frame, we need to establish the uniform bound on the diagonaliser and its inverse. We follow the method done in~\cite{PhysRevD.97.123009}, keeping the normalization of the left eigenvectors explicit. We start by labeling the $25$ eigenvectors by $i$, including repeated eigenvalues according to their multiplicity. For each direction $\mathcal{S}_{\lambda_{i}}$, choose a complete upperframe eigenvector matrix $\mathbf{T}_{\mathcal{S}_{\lambda_{i}}}$, with the selected right eigenvector in its $i$th column and its dual left eigenvector in the $i$th row of the inverse. For a repeated eigenvalue, we use a common dual basis in its eigenspace. The analysis based on eq. \eqref{eq::Rotation_covariance} gives
\begin{align}
    \Vert \mathbf{T}_{\mathcal{S}_{\lambda_{i}}} \Vert + \Vert \mathbf{T}^{-1}_{\mathcal{S}_{\lambda_{i}}} \Vert \leq \mathcal{K}_{\mathrm{fluid}}.
\end{align}
For our direction independent fluid frame eigenvalues, the pairing of the transformed left and right eigenvectors within an eigenspace is 
\begin{align}
    \boldsymbol{\ell}_{A}(\mathbb{I}+\mathbf{B}^{V})\mathbf{r}_{B} = (1 + \beta_{A} V^{\mathcal{S}_{\lambda}})\delta_{AB},
\end{align}
where
\begin{align}
    V^{\mathcal{S}_{\lambda}} = V^{\sigma}(\mathcal{S}_{\lambda})_{\sigma}.
\end{align}
This follows by differentiating the fluid frame eigenvalue equation with respect to its spatial covector: the homogeneous eigenvalue is
$\beta_{A}\vert S\vert$.
We therefore define
\begin{align}
    \nu_{i}
    &= 1+\beta_{A(i)}
       V^{\mathcal{S}_{\lambda_{(i)}}}.
\end{align}
The causality conditions give the uniform estimate
\begin{align}
    \nu_{i} &\geq 1-\vert V\vert>0.
\end{align}
The normalized Eulerian left eigenvector is then
\begin{align}
    \boldsymbol{\varphi}_{\lambda_{(i)}}
    &=
    \frac{1}{\nu_{i}}
    \boldsymbol{\ell}_{A(i)}
    [\mathcal{S}_{\lambda_{(i)}}]
    \big{(}\mathbb{I}+\mathbf{B}^{V}\big{)}.
\end{align}
Together with the right eigenvectors in Eq.\eqref{eq::Lowerframe_right_eigenvector}, these form dual bases. Eigenvectors associated with distinct eigenvalues are automatically orthogonal under the left right pairing.

Let $\mathbf{D}_{(i)}$ be the diagonal $25\times25$ matrix with a single unit entry in position $i$ and zeros elsewhere. Then
\begin{align}
    \sum_{i=1}^{25}\mathbf{D}_{(i)} &= \mathbb{I},
    &
    \Vert\mathbf{D}_{(i)}\Vert &= 1.
\end{align}
The complete Eulerian frame right-eigenvector matrix and its inverse can be assembled as
\begin{align}
    \tilde{\mathbf{T}}(s)
    &=
    \sum_{i=1}^{25}
    \mathbf{T}_{\mathcal{S}_{\lambda_{(i)}}}
    \mathbf{D}_{(i)},
    \\
    \tilde{\mathbf{T}}(s)^{-1}
    &=
    \sum_{i=1}^{25}
    \frac{1}{\nu_{i}}
    \mathbf{D}_{(i)}
    \mathbf{T}_{\mathcal{S}_{\lambda_{(i)}}}^{-1}
    \big{(}\mathbb{I}+\mathbf{B}^{V}\big{)}.
\end{align}
Here, multiplication by $\mathbf{D}_{(i)}$ on the right selects a column, whereas multiplication on the left selects a row. Thus, the columns of $\tilde{\mathbf{T}}(s)$ are $\boldsymbol{\psi}_{\lambda_{(i)}}$, and the rows of its inverse are $\boldsymbol{\varphi}_{\lambda_{(i)}}$.

Using submultiplicativity of the matrix norm, we obtain
\begin{align}
    \Vert\tilde{\mathbf{T}}(s)\Vert
    +\Vert\tilde{\mathbf{T}}(s)^{-1}\Vert
    &\leq
    25\mathcal{K}_{\mathrm{fluid}}
    \max\bigg{\{}
        1,
        \frac{
            \Vert\mathbb{I}+\mathbf{B}^{V}\Vert
        }{
            1-\vert V\vert
        }
    \bigg{\}} \notag
    \\
    &\equiv \mathcal{K}_{\mathrm{Eulerian}}.
\end{align}
For any fixed timelike boost, this bound is finite and independent of the spatial direction $s_{\mu}$.

We therefore conclude that the strong-hyperbolicity conditions obtained in the fluid frame, together with the causality conditions in eqs. \eqref{eq::Transverse_causality}, \eqref{eqs::Positive_real_x}, and \eqref{eqs::Causality_of_x}, ensure strong hyperbolicity in the Eulerian frame. The admissible semisimple double and triple
longitudinal roots remain included.

Finally, to conclude this section, we present the characteristic variables in the Eulerian frame and comment on their structure. Their explicit construction is also provided in the accompanying Mathematica notebook~\cite{BDNK_SH_Notebook}. As in the fluid frame, the characteristic variables are obtained by projecting the perturbation of the state vector onto the normalized left eigenvectors:
\begin{align}
    \chi_{i}^{\mathrm E}
    &= \boldsymbol{\varphi}_{\lambda_i}\delta U.
\end{align}
Using the relation between the left eigenvectors in the two frames, we obtain
\begin{align}
    \chi_{i}^{\mathrm E}
    &=
    \frac{1}{\nu_i}
    \boldsymbol{\ell}_{A_i}[\mathcal{S}_{\lambda_i}]
    \bigl(\mathbb{I}+\mathbf{B}^{V}\bigr)\delta U.
\end{align}
Here, all vectors and matrices are written in the same state-vector ordering. Equivalently,
\begin{align}
    \boldsymbol{\chi}^{\mathrm E}
    &= \tilde{\mathbf{T}}(s)^{-1}\delta U.
\end{align}
Thus, the characteristic variables follow from the fluid frame left eigenvectors evaluated in their associated directions, together with the factor $\mathbb{I}+\mathbf{B}^{V}$ and the normalization $\nu_i$. We now write these expressions explicitly for each sector.

To present the characteristic variables compactly, we use the component basis employed in the notebook and denote the associated signed fluid frame eigenspeed by
\begin{align}
    \mathscr{w}
    &\equiv \lambda_{A}[\mathcal{S}_{\lambda}].
\end{align}
Here, $\lambda$ remains the Eulerian frame eigenspeed. For the zero, transverse and longitudinal sectors, respectively, we write
\begin{subequations}
    \begin{align}
    \mathscr{w}_{0} &= 0,
    \\
    \mathscr{w}_{T} &= \pm\sqrt{\frac{\eta}{q_{1}}},
    \\
    \mathscr{w}_{L} &= \lambda_{L,I}^{\pm},
    \qquad I=1,2,3.
\end{align}
\end{subequations}
We define
\begin{subequations}
    \begin{align}
    V_{\perp}^{2}
    &= (V^{2})^{2}+(V^{3})^{2},
    \\
    d_{X}
    &= \sqrt{1-\mathscr{w}_{X}^{2}V_{\perp}^{2}},
    \\
    F_{X}
    &= d_{X}-\mathscr{w}_{X}V^{1},
    \qquad X\in\{0,T,L\}.
\end{align}
\end{subequations}
The associated fluid frame direction and the Eulerian frame normalization factor are
\begin{align}
    \mathcal{S}_{\lambda}^{i}
    &= \big{(}
        d_{X},\mathscr{w}_{X}V^{2},
        \mathscr{w}_{X}V^{3}
       \big{)},
    \\
    \nu_{X}
    &= 1-\mathscr{w}_{X}
          V_{\mu}\mathcal{S}_{\lambda}^{\mu}
     = d_{X}F_{X}.
\end{align}
These quantities are evaluated separately for each characteristic mode, including its choice of sign.

For the modes with zero fluid frame   eigenspeed, $\mathscr{w}_{0}=0$, we have $d_{0}=F_{0}=\nu_{0}=1$.
We introduce
\begin{align}
    \mathscr{D}^{\,V}_{a}
    &= \mathscr{D}_{a}+V_{a}\mathscr{D}_{u},
    \qquad a=2,3.
\end{align}
The fifteen corresponding characteristic variables are
\begin{align}
    \begin{aligned}
        \chi_{0}^{\mathrm{E},(\varepsilon)}
        &= \delta\varepsilon,
        &
        \chi_{0}^{\mathrm{E},(n)}
        &= \delta n,
        \\
        \chi_{0}^{\mathrm{E},(u)}
        &= \delta u^{1},
        &
        \chi_{0}^{\mathrm{E},(u)a}
        &= \delta u^{a},
        \\
        \chi_{0,a}^{\mathrm{E},(\varepsilon)}
        &= \mathscr{D}^{\,V}_{a}\delta\varepsilon,
        &
        \chi_{0,a}^{\mathrm{E},(n)}
        &= \mathscr{D}^{\,V}_{a}\delta n,
        \\
        \chi_{0,a}^{\mathrm{E},(u)}
        &= \mathscr{D}^{\,V}_{a}\delta u^{1},
        &
        \chi_{0,a}^{\mathrm{E},(u)b}
        &= \mathscr{D}^{\,V}_{a}\delta u^{b},
    \end{aligned}
\end{align}
with $a,b=2,3$. These characteristic variables retain the same structure as in the fluid frame, with $\mathscr{D}_{a}$ replaced by $\mathscr{D}^{\,V}_{a}$, and have Eulerian eigenspeed $\lambda=-v^{s}$.

For the propagating fields, it is useful to introduce the following combinations:
\begin{align}
    \mathcal{H}_{a}
    &= \mathscr{D}_{a}\delta u^{1}+\mathscr{D}_{S}\delta u^{a},
    \\
    \mathcal{A}_{V}
    &= V^{a}\mathscr{D}_{u}\delta u_{a},
    \\
    \mathcal{T}_{\perp}
    &= \mathscr{D}_{a}\delta u^{a},
    \\
    \mathcal{T}_{V}
    &= V^{a}V^{b}\mathscr{D}_{a}\delta u_{b},
\end{align}
Here, $a,b=2,3$, and summation over repeated transverse indices is understood. We also define
\begin{align}
    \begin{aligned}
        \mathscr{R}
    &=
    \big{(}
        \mathcal{P}_{\varepsilon}
        +\mathcal{Q}_{\varepsilon}
    \big{)}\mathscr{D}_{u}\delta\varepsilon
    \\
    &\quad
    +\big{(}\mathcal{P}_{n}+\mathcal{Q}_{n}\big{)}
       \mathscr{D}_{u}\delta n 
    \\
    &\quad
    +\big{(}2\eta-\Pi_{\mathcal S}\big{)}
       \mathcal{T}_{\perp}
    -\Pi_{\mathcal S}\mathscr{D}_{S}\delta u^{1}.
    \end{aligned}
\end{align}

For the transverse fields, we further introduce
\begin{align}
    G_{T}
    &= \frac{\mathscr{w}_{T}^{2}(1+2d_{T})}{1+d_{T}}.
\end{align}
The four transverse characteristic variables are then
\begin{align}
    \chi^{\mathrm E}_{T,a}(\mathscr{w}_{T})
    &=
    \frac{F_{T}}{2\nu_{T}}
    \bigg{[}
        \mathcal{H}_{a}
        -\frac{d_{T}}{\mathscr{w}_{T}}\mathscr{D}_{u}\delta u^{a}
        \notag
    \\
    &\quad
        +V^{a}\bigg{(}
            2d_{T}\mathscr{D}_{u}\delta u^{1}
            -\frac{\mathscr{w}_{T}^{2}}{1+d_{T}}V^{b}\mathcal{H}_{b}
            \notag
    \\
    &\qquad\qquad
            +\frac{1}{\mathscr{w}_{T}}
            \bigg{(}G_{T}\mathcal{A}_{V}
            +\frac{\mathscr{R}}{q_{1}}\bigg{)}
        \bigg{)}
    \bigg{]},
\end{align}
where $a=2,3$ labels the two transverse sectors. Each sector has two fields, obtained by taking the two signs of $\mathscr{w}_{T}$.

For a nonzero longitudinal eigenspeed
$\mathscr{w}_{L}=\lambda_{L,I}^{\pm}$, we define
\begin{subequations}
    \begin{align}
    \mathscr{D}_{Sv}
    &=
    d_{L}\mathscr{D}_{S}
    +\mathscr{w}_{L}\bigl(
        V^{2}\mathscr{D}_{2}
        +V^{3}\mathscr{D}_{3}
    \bigr),
    \\
    \mathscr{D}_{V}
    &=
    V^{1}\mathscr{D}_{S}
    +V^{2}\mathscr{D}_{2}
    +V^{3}\mathscr{D}_{3},
    \\
    \mathscr{D}_{Ev}
    &=
    d_{L}F_{L}\mathscr{D}_{u}
    -\mathscr{w}_{L}\mathscr{D}_{Sv}.
\end{align}
\end{subequations}
We further introduce
\begin{align}
    \mathcal{K}_{E}
    &=
    F_{L}\mathscr{D}_{u}\delta u^{1}
    -d_{L}\mathscr{D}_{Ev}\delta u^{1}
    \\
    &\quad
    -\mathscr{w}_{L}\big{(}
        V^{2}\mathscr{D}_{Ev}\delta u^{2}
        +V^{3}\mathscr{D}_{Ev}\delta u^{3}
    \big{)}.
\end{align}
The longitudinal characteristic variable can then be
written as
\begin{align}
    \chi^{\mathrm E}_{L}(\mathscr{w}_{L})
    &=
    \frac{
        w_{1}\mathcal{B}_{\mathcal N}
        +w_{2}\mathcal{B}_{M}
        +w_{3}\mathcal{B}_{\mathcal E}
    }{\mathcal{Z}\nu_{L}},
\end{align}
where $w_{1},w_{2},w_{3}$ are the components of the selected left kernel vector of $\mathbf{K}_{L}(\mathscr{w}_{L})$, and $\mathcal{Z}$ is its fluid frame normalization. These kernel components are distinct from the eigenspeed $\mathscr{w}_{L}$. The three combinations are
\begin{subequations}
    \begin{align}
    \mathcal{B}_{\mathcal E}
    &=
    \mathcal{E}_{\varepsilon}
       \mathscr{D}_{Ev}\delta\varepsilon
    +\mathcal{E}_{n}\mathscr{D}_{Ev}\delta n \notag
    \\
    &\quad
    -\mathcal{Q}_{\varepsilon}
       \mathscr{D}_{V}\delta\varepsilon
    -\mathcal{Q}_{n}\mathscr{D}_{V}\delta n \notag
    \\
    &\quad
    +\mathscr{w}_{L}^{-1}\big{(}q_{1}+\epsilon_{2}\big{)}
       \mathcal{K}_{E},
    \\
    \mathcal{B}_{\mathcal N}
    &=
    \mathcal{N}_{\varepsilon}
       \mathscr{D}_{Ev}\delta\varepsilon
    +\mathcal{N}_{n}\mathscr{D}_{Ev}\delta n \notag
    \\
    &\quad
    -\mathcal{J}_{\varepsilon}
       \mathscr{D}_{V}\delta\varepsilon
    -\mathcal{J}_{n}\mathscr{D}_{V}\delta n \notag
    \\
    &\quad
    +\mathscr{w}_{L}^{-1}\big{(}\gamma_{1}+\tau_{2}\big{)}
       \mathcal{K}_{E},
\end{align}
and
\begin{align}
    \begin{aligned}
        \mathcal{B}_{M}
    &=
    \bigl(
        \mathcal{P}_{\varepsilon}
        +\mathcal{Q}_{\varepsilon}
    \bigr)\mathscr{D}_{Sv}\delta\varepsilon
    \\
    &\quad
    +\bigl(\mathcal{P}_{n}+\mathcal{Q}_{n}\bigr)
       \mathscr{D}_{Sv}\delta n
    -q_{1}\mathcal{K}_{E}
    \\
    &\quad
    +F_{L}q_{1}\mathscr{D}_{u}\delta u^{1}
    \\
    &\quad
    +F_{L}\bigl(2\eta-\Pi_{\mathcal S}\bigr)
       \biggl(
           d_{L}\mathscr{w}_{L}^{-1}\mathcal{A}_{V}
           -V_{\perp}^{2}\mathscr{D}_{u}\delta u^{1}
       \biggr)
    \\
    &\quad
    +d_{L}F_{L}\mathscr{w}_{L}^{-1}
       \bigl(2\eta-\Pi_{\mathcal S}\bigr)
       \mathcal{T}_{\perp}
    \\
    &\quad
    +\mathscr{w}_{L}\Pi_{\mathcal S}\mathcal{T}_{V}
    +V^{1}d_{L}\Pi_{\mathcal S}
       \mathscr{D}_{S}\delta u^{1}
    \\
    &\quad
    +\bigl[
        V^{1}\eta\mathscr{w}_{L}
        +d_{L}\bigl(\Pi_{\mathcal S}-\eta\bigr)
     \bigr]
     \sum_{a=2}^{3}V^{a}\mathcal{H}_{a}.
    \end{aligned}
\end{align}
\end{subequations}
At a semisimple repeated longitudinal eigenspeed, these combinations are evaluated for each independent left kernel vector. The resulting fields are normalized together against the chosen right eigenvectors to obtain a dual basis.

As expected, compared with the characteristic variables in the fluid frame, the expressions in the Eulerian frame contain additional terms depending on the relative velocity between the two frames. For $V^{i}=0$, we have $d_{X}=F_{X}=\nu_{X}=1$, and the expressions reduce to their fluid frame counterparts, with the eigenspeed sign convention $\beta_{A}=-\lambda_{A}$ retained. The fields with zero eigenspeeds in the fluid frame are advected with Eulerian eigenspeed $\lambda=-v^{s}$. Their derivative contributions combine spatial gradients with derivatives along the fluid velocity. Similarly, the propagating transverse fields generally contain energy and baryon density derivatives when the boost has components transverse to the reference direction. These contributions vanish when $V^{2}=V^{3}=0$. The longitudinal fields retain their coupling between thermodynamic derivatives, acceleration and velocity gradients, but the boost changes the combinations entering each characteristic variable.

\section{Linear mode stability}\label{sect::Linear_stability}

In the previous section, we determined constraints ensuring causality and strong hyperbolicity of our system. We now investigate linear mode stability around a homogeneous equilibrium background, commonly referred to as linear stability in the relativistic hydrodynamics literature~\cite{Kovtun_2019,Hoult_Kovtun_2020,PhysRevX.12.021044}. These are distinct requirements. Strong hyperbolicity does not by itself ensure that perturbations of equilibrium do not grow. Such work has already been carried out for charged fluids in~\cite{Hoult_Kovtun_2020}, for uncharged fluids in~\cite{Kovtun_2019}, and for particular choices of hydrodynamic frame without baryon diffusion in~\cite{PhysRevX.12.021044}. The latter formulation was extended to include baryon diffusion in~\cite{schianchi2026stronglyhyperbolicviscousrelativistic}, where the authors also derive sufficient conditions for strong hyperbolicity and causality through an analysis in the fluid frame and demonstrate that strong hyperbolicity is preserved without imposing the normalization constraint on the evolved fluid four-velocity.

We reproduce the linear stability analysis of
\cite{Hoult_Kovtun_2020} in our notation to determine the corresponding constraints on our system. Together with the causality and strong hyperbolicity conditions obtained in the previous section, these constraints allow us to identify admissible families of hydrodynamic frames that are linearly stable,
causal and strongly hyperbolic.

We perform a local stability analysis in local inertial coordinates, assuming a fixed Minkowski metric background. Then we consider the general equations of motion in eq. \eqref{eqs::Hydrodynamics_Equations} together with the constitutive relations in Eq. \eqref{eqs::constitutive_relations_two}. We then consider a homogeneous equilibrium background, such that the hydrodynamic fields $(\varepsilon, n, u^{\mu})$ are constant and, therefore, trivially satisfy the equations of motion within the chosen hydrodynamic frame satisfying our equilibrium conditions. We then consider small perturbations around this equilibrium background, and for the system to be linearly stable at the level of individual modes, none of the perturbation modes may grow exponentially, including modes that do not propagate. Information should not propagate faster than the speed of light either, to ensure causality. Note that the latter has already been proven in our causality analysis alongside strong hyperbolicity, and we show that the same characteristic polynomials are obtained here in the large wave number limit of the dispersion relations. Essentially, we are interested in investigating how the equations of motion behave under the following perturbations:
\begin{align} \label{eqs::perturbations}
    \varepsilon &\rightarrow \varepsilon + \delta \mathscr{e},
    &
    n &\rightarrow n + \delta \mathscr{n},
    &
    u^{\mu} &\rightarrow u^{\mu} + \delta \mathscr{u}^{\mu}.
\end{align}
Here $\delta \mathscr{e}$ and $\delta \mathscr{n}$ should not be confused with the first order constitutive corrections $\delta \varepsilon$ and $\delta n$. We then insert Eqs. \eqref{eqs::perturbations} into Eqs. \eqref{eqs::Hydrodynamics_Equations} and linearize in the perturbations, such that any terms of second or higher order in the perturbations are neglected in the analysis. Therefore, the transport coefficients can be treated as constants evaluated at their equilibrium values, since their perturbations contribute only at second or higher order. In the full nonlinear evolution, however, they are not constant in general, since they may depend on the local thermodynamic fields~\cite{Kovtun_2019}. Since the linearized equations have constant coefficients, we can decompose the perturbations into Fourier modes and investigate each mode separately. We first work in the rest frame of the homogeneous equilibrium fluid and consider the four-wavevector given by 
\begin{align}
    k^{\mu} &= (\omega, \kappa \sin\theta, \kappa \cos \theta, 0),
\end{align}
for each perturbation $\delta \mathscr{x}$ we have 
\begin{align}
    \delta x = \exp( i k_{\sigma} x^{\sigma}) \delta \mathscr{X},
\end{align}
where $x^{\mu}$ are our local coordinates. The equations of motion, evaluated to linear order in the perturbations, give a linear system that naturally separates into a longitudinal sector and two identical transverse sectors, as in the hyperbolicity analysis in the fluid frame. Here, however, the matrix entries are polynomials in the eigenfrequency $\omega$ and the wave number $\kappa$. We present here only the compact version, and refer to the Mathematica notebook~\cite{BDNK_Stability_Notebook} for explicit expression of the system. We can write the linear system as 
\begin{align}
    \left(
    \begin{alignedat}{3}
        &\mathbf{M}_{L}(\omega,\kappa)
        &\quad&0
        &\quad&0
        \\
        &0
        &\quad&\mathbf{M}_{T}(\omega,\kappa)
        &\quad&0
        \\
        &0
        &\quad&0
        &\quad&\mathbf{M}_{T}(\omega,\kappa)
    \end{alignedat}
    \right)
    \delta\mathbf{X}
    &= 0.
\end{align}
where $\delta \mathbf{X} = (\delta \mathscr{e}, \delta \mathscr{n}, \delta \mathscr{u}^{\mu})^{T}$. Since both transverse blocks are identical, and we are interested in studying the stability of the modes determined by the roots of their dispersion polynomial, we consider only one of them. Each root of this transverse polynomial therefore occurs twice in the full system. To obtain polynomials with real coefficients, we define $\Omega = - i \omega$, then each sector has the determinant $\mathbf{H}_{T} = \det \mathbf{M}_{T}(\omega,\kappa)$ and $\mathbf{H}_{L} = \det \mathbf{M}_{L}(\omega,\kappa)$ given by 
\begin{align}
    \begin{split} \label{eqs::stability_poly}
        \mathbf{H}_{T}(\Omega,\kappa) &= \Omega(q_{1}\Omega + w) + \eta \kappa^{2}
    \\
    \mathbf{H}_{L}(\Omega,\kappa)&= \Omega^{3}(\mathscr{a}_{0} + \Omega \mathscr{a}_{1} +\Omega^{2} \mathscr{a}_{2} + \Omega^{3}\mathscr{a}_{3}) 
    \\
    & \ \ \ 
    + \Omega( \mathscr{a}_{4} + \Omega \mathscr{a}_{5} + \Omega^{2}\mathscr{a}_{6} + \Omega^{3}\mathscr{a}_{7})\kappa^{2} 
    \\
    & \ \ \ 
    + (\mathscr{a}_{8} + \Omega \mathscr{a}_{9} + \Omega^{2}\mathscr{a}_{10})\kappa^{4} + \mathscr{a}_{11}\kappa^{6}.
    \end{split}
\end{align}
The coefficients are combinations of the transport coefficients and equilibrium thermodynamic quantities. They are therefore dependent on the first order derivative coefficients and the EoS. They are too involved to present explicitly here, but are available in the Mathematica notebook~\cite{BDNK_Stability_Notebook}. There are a few of them that deserve a comment. Note that the following coefficients are related to those in the longitudinal polynomial in Eq. \eqref{eq::Longitudinal_Char_poly}, specifically
\begin{align}\label{eqs::stab_and_causality_coefficients}
    \mathscr{a}_{11} &= -\alpha_{0},
    &
    \mathscr{a}_{10} &= \alpha_{1},
    &
    \mathscr{a}_{7} &= -\alpha_{2},
    &
    \mathscr{a}_{3} &= \alpha_{3}.
\end{align}
Furthermore, we also have
\begin{align}\label{eqs::coefficient_and_speed_of_sound}
    \mathscr{a}_{0} &= w,
    &
    \mathscr{a}_{4} &= \mathscr{a}_{0}c_{s}^{2}
    \implies \frac{\mathscr{a}_{4}}{\mathscr{a}_{0}} = c_{s}^{2},
\end{align}
where $c_{s}$ is the sound speed given by
\begin{align}
    c_{s}^{2} &= p_{,\varepsilon} + \frac{n}{w}p_{,n}.
\end{align}
Lastly, the coefficient $\mathscr{a}_{8}$ is directly related to the conductivity by
\begin{align}\label{eqs::coefficient_conductivity}
    \mathscr{a}_{8} &= \frac{w^{2}\sigma}{T^{2}\Delta_{\mathrm{th}}}.
\end{align}
The remaining five coefficients $\mathscr{a}_{1}$, $\mathscr{a}_{2}$, $\mathscr{a}_{5}$, $\mathscr{a}_{6}$ and $\mathscr{a}_{9}$ will just be thought of as functions of the EoS and the transport coefficients in a nonlinear way, and for their explicit expressions we refer the reader to the Mathematica notebook~\cite{BDNK_Stability_Notebook}. We first investigate the polynomials for large wavelength. Therefore, we consider an expansion of each polynomial in powers of the wave number. This gives us expressions for the eigenfrequencies $\omega(\kappa)$. For each dispersion relation, we require linear stability for every real wave number $\kappa$ and causality in the large wave number limit, respectively, according to
\begin{align}\label{eqs::stability_and_causality}
    \operatorname{Im}\omega(\kappa) &\leq 0,
    &
    \lim_{\kappa\to\infty}
    \left|\frac{\operatorname{Re}\omega(\kappa)}{\kappa}\right|
    &\leq 1.
\end{align}
As expected, the causality criteria remain the same as those obtained in the previous section. We demonstrate this below by showing that the large wave number limit of the dispersion relations recovers the characteristic polynomials obtained in the hyperbolicity analysis. 

The additional constraints on our first order derivative transport coefficients come from stability. From Eq. \eqref{eqs::stability_poly}, we see that at large wavelengths, two different types of modes are present, namely the gapless modes, for which $\omega(\kappa \to 0)=0$, and the gapped modes, for which $\omega(\kappa \to 0)\neq0$. The terminology refers to whether the mode frequency remains separated from zero by a finite gap in the limit of vanishing wave number. We here emphasize the importance of the different modes. The gapless modes arise as a consequence of the conservation equations and can be thought of as hydrodynamic modes whose frequencies, due to the conservation of the energy-momentum tensor and four current, must vanish in the limit of small wave numbers. The gapped modes are instead present due to the first order corrections, that is, the extra derivative terms appearing in the constitutive relations in Eqs. \eqref{eqs::constitutive_relations_two}.This distinction is important because the hydrodynamic dispersion relations remain unchanged under hydrodynamic frame redefinitions to the order retained in the derivative expansion, while the nonhydrodynamic modes can depend on the chosen frame~\cite{Hoult_Kovtun_2020}. We return to the implications of this dependence in the discussion. We find the gapless modes to be 
\begin{align}
    \begin{split}\label{eqs::gappless_modes}
        \omega_{\text{shear}} &= - \frac{i \eta}{w}\kappa^{2} + \mathcal{O}(\kappa^{3})\\
    \omega_{\text{sound}} &= \pm c_{s}\kappa - \frac{i}{2}\Gamma_{s}\kappa^{2} + \mathcal{O}(\kappa^{3}) \\
    \omega_{\text{heat}} &= - i D_{\text{heat}} \kappa^{2} + \mathcal{O}(\kappa^{3}) .
    \end{split}
\end{align}
where 
\begin{subequations}
    \begin{align}
    D_{\text{heat}} &= \frac{\sigma w p_{,\varepsilon}^{2}}{c_{s}^{4}w n_{,\mu}- n^{2}c_{s}^{2}} \\
    \Gamma_{s} &= \frac{\frac{4}{3} \eta + \zeta}{w} + \frac{\sigma}{w c_{s}^{2}}p_{,n}^{2},
\end{align}
\end{subequations}
which agree with the results found in~\cite{Hoult_Kovtun_2020}. The shear modes arise from the transverse sectors, while the sound and heat modes arise from the longitudinal sector. This follows from the fact that perturbations of the thermodynamic fields decouple from the transverse velocity perturbations but remain coupled to the longitudinal velocity perturbation. The gapped modes arise from both the transverse and longitudinal sectors and are given by
\begin{align}\label{eqs::gapped_modes}
        \omega_{\text{gapped},1}(0) &= - i\frac{w}{q_{1}}
        \\
        \omega_{\text{gapped},\pm}(0) &= -\frac{i(\mathcal{E}_{\varepsilon}+\mathcal{N}_{n}) \pm i \sqrt{(\mathcal{E}_{\varepsilon} - \mathcal{N}_{n})^{2} + 4\mathcal{E}_{n} \mathcal{N}_{\varepsilon}}}{2[\mathcal{E},\mathcal{N}]}. \nonumber
\end{align}
We see that the gapless modes in Eq. \eqref{eqs::gappless_modes}, to the order considered here, depend only on the genuine transport coefficients, namely the bulk viscosity, shear viscosity and conductivity, together with the EoS. The gapped modes in Eq. \eqref{eqs::gapped_modes}, on the other hand, also depend on the choice of first order transport coefficients and therefore on the chosen hydrodynamic frame. According to the first inequality in Eqs. \eqref{eqs::stability_and_causality} for stability we must have 
\begin{align}
    w &>0 & \eta \geq &0 & \Gamma_{s} &\geq 0 & D_{\text{heat}} \geq& 0  & q_{1} > 0,
\end{align}
Assuming $w>0$ and thermodynamic stability, the conditions $\Gamma_{s}\geq0$ and $D_{\text{heat}}\geq0$ are satisfied when the dissipation inequalities in Eqs. \eqref{eqs::dissipation_inequalities} hold. It has been shown in~\cite{gouteraux2024lineardynamicalstabilitylaws} that thermodynamic stability, together with nonnegative entropy production, ensures linear stability of the hydrodynamic modes within the hydrodynamic regime. This is consistent with the stability conditions obtained here for the gapless modes.

The stability criteria obtained from the modes in Eqs. \eqref{eqs::gappless_modes} and \eqref{eqs::gapped_modes}, together with the stability and causality criteria in Eqs. \eqref{eqs::stability_and_causality}, must of course hold for the whole system. However, the conditions obtained in the limit of vanishing wave number are necessary but not sufficient to ensure linear stability. We must also investigate the stability of the modes for arbitrary wave numbers. Rather than explicitly solving for the roots of the sixth order longitudinal dispersion polynomial, we make use of the Routh-Hurwitz criterion, which allows us to determine stability conditions directly from the polynomial coefficients. As pointed out in previous work~\cite{Kovtun_2019,Hoult_2022}, many of the resulting inequalities are nonlinear.

According to Eqs. \eqref{eqs::stability_poly}, we only need to apply the Routh-Hurwitz criterion to the longitudinal sector. We write the longitudinal dispersion polynomial in terms of $\Omega$ as 
\begin{align*}
    \mathbf{H}_{L}(\Omega,\kappa) &= \sum\limits_{n=0}^{6} p_{n}(\kappa)\Omega^{n},
\end{align*}
where $p_{n}(\kappa)$ denotes the coefficient of $\Omega^{n}$. The corresponding Routh-Hurwitz matrix is given by
\begin{align}
    \mathbf{M}_{\mathrm{RH}}(\kappa) &=
    \left(
    \begin{alignedat}{6}
        &p_{5} &&\quad p_{3} &&\quad p_{1} &&\quad 0     &&\quad 0     &&\quad 0 \\
        &p_{6} &&\quad p_{4} &&\quad p_{2} &&\quad p_{0} &&\quad 0     &&\quad 0 \\
        &0     &&\quad p_{5} &&\quad p_{3} &&\quad p_{1} &&\quad 0     &&\quad 0 \\
        &0     &&\quad p_{6} &&\quad p_{4} &&\quad p_{2} &&\quad p_{0} &&\quad 0 \\
        &0     &&\quad 0     &&\quad p_{5} &&\quad p_{3} &&\quad p_{1} &&\quad 0 \\
        &0     &&\quad 0     &&\quad p_{6} &&\quad p_{4} &&\quad p_{2} &&\quad p_{0}
    \end{alignedat}
    \right).
\end{align}
Provided that $p_{6}>0$, sufficient conditions for linear mode stability are obtained by requiring positivity of each leading principal minor
\begin{align*}
    \Delta_{j}^{\mathrm{RH}} &= \det\big{(} \mathbf{M}_{\mathrm{RH}}^{(j)} \big{)}, & j&=1,\ldots,6,
\end{align*}
where $\mathbf{M}_{\mathrm{RH}}^{(j)}$ denotes the leading $j\times j$ principal submatrix of $\mathbf{M}_{\mathrm{RH}}$. The explicit expressions for the leading principal minors in terms of the coefficients $\mathscr{a}_{i}$ are provided in the accompanying Mathematica notebook~\cite{BDNK_Stability_Notebook}. We then require that for $\kappa^{2}>0$, we have
\begin{align*}
    \Delta_{j}^{\mathrm{RH}} &>0 & &\forall  \ \ \ j.
\end{align*}
This ensures that each eigenfrequency $\omega=i\Omega$ satisfies the stability requirement in Eqs. \eqref{eqs::stability_and_causality}, since $\Re \Omega <0$. For $\kappa=0$, the degree of the polynomial to which we apply the Routh-Hurwitz criterion is reduced, since the frequencies of the gapless modes vanish identically.

We first consider the special case $\kappa=0$, for which the stability conditions are determined by the gapped modes. Since these conditions must also hold for the system to be stable for arbitrary wave numbers, imposing them first simplifies the subsequent analysis for $\kappa\neq 0$. For $\kappa=0$, we obtain
\begin{align} \label{eqs::homogenous_condition_one}
    \mathscr{a}_{3} &>0 & \mathscr{a}_{2}  &> 0 & \mathscr{a}_{0} &>0 & \mathscr{a}_{0}\mathscr{a}_{3} < \mathscr{a}_{1} \mathscr{a}_{2},
\end{align}
The condition $\mathscr{a}_{0}>0$ is already satisfied since $\mathscr{a}_{0}=w$. For $\kappa \neq 0$, we find several nonlinear relations, but some of the interesting ones are 
\begin{align}\label{eqs::homogenous_condition_two}
    \mathscr{a}_{0} &>0 & \mathscr{a}_{1} >& 0 & \mathscr{a}_{2} & >0 & \mathscr{a}_{3} &>0   & \mathscr{a}_{11} &\geq 0 
\end{align}
and 
\begin{align}\label{eq:homogenous_condition_three}
    \mathscr{a}_{3} \mathscr{a}_{6} &\leq \mathscr{a}_{2}\mathscr{a}_{7}.
\end{align}
Our causality requirement for the modes, we see that from Eqs. \eqref{eqs::gappless_modes} $\vert v_{s}\vert \leq 1$, then we already have
\begin{align}
    \mathscr{a}_{0} \geq \mathscr{a}_{4} \geq 0, 
\end{align}
and similar imposing $\sigma \geq 0 $ together with $T>0$, $\Delta_{\text{th}}$ and $w>0$ we have 
\begin{align}
    \mathscr{a}_{8} \geq 0 .
\end{align}
The above inequalities provide necessary but not sufficient conditions for stability. Sufficient conditions (inequalities) for stability can be found in the accompanying Mathematica notebook~\cite{BDNK_Stability_Notebook}.

Finally, we investigate the short wavelength limit of the dispersion relations, which should recover the characteristic polynomials obtained in the previous section. This provides a consistency check between the two analyses. In the limit of large wave numbers, we consider the leading order behavior $\omega=\lambda\kappa$, where $\lambda$ denotes the corresponding eigenspeed. Retaining the highest order terms in $\kappa$ in Eqs. \eqref{eqs::stability_poly}, we obtain
\begin{subequations} \label{eqs::Large_dispersion_poly}
    \begin{align} 
        \mathbf{H}_{T}(\kappa\to \infty) &= q_{1} \lambda_{T}^{2} - \eta
        \\
        \mathbf{H}_{L}(\kappa \to \infty) &= \mathscr{a}_{3} \lambda_{L}^{6} - \mathscr{a}_{7}\lambda_{L}^{4} + \mathscr{a}_{10} \lambda_{L}^{2} - \mathscr{a}_{11}.
    \end{align}
\end{subequations}
Therefore, the causality criteria obtained in the previous section also follow from the short wavelength limit of the dispersion relations in the fluid frame. The relation between causality and the preservation of the number of modes under Lorentz boosts has recently been investigated in~\cite{Bhattacharyya_2026}. For our system, the causality constraints ensure that the degrees of the dispersion polynomials are preserved under arbitrary Lorentz boosts from the fluid frame to the Eulerian frame. Furthermore, as shown in~\cite{PhysRevX.12.041001}, provided that the system is causal, linear stability in one fluid frame implies linear stability in any Eulerian frame. It is therefore sufficient to establish linear stability in the fluid frame. Nevertheless, to demonstrate consistency with the characteristic structure obtained in the Eulerian frame in the previous section, we consider a Lorentz boost in a general spatial direction, under which the eigenfrequency and spatial wave vector transform as
\begin{align}
    \omega &= W (\tilde{\omega} - \alpha \tilde{\kappa})
    &
    \mathbf{k}
    &=
    \tilde{\mathbf{k}}
    +
    W\bigg{(}
        \frac{W}{1 + W}\alpha \tilde{\kappa}
        -
        \tilde{\omega}
    \bigg{)}\mathbf{V},
\end{align}
such that
\begin{align}
    \mathbf{k}^{2}
    &=
    \tilde{\mathbf{k}}^{2}
    +
    2 W
    \bigg{(}
        \frac{W}{1 + W}\alpha \tilde{\kappa}
        -
        \tilde{\omega}
    \bigg{)}
    \alpha\tilde{\kappa} \nonumber
    \\
    & \ \ \ +
    W^{2}
    \bigg{(}
        \frac{W}{1 + W}\alpha \tilde{\kappa}
        -
        \tilde{\omega}
    \bigg{)}^{2}
    V^{2}.
\end{align}
Where
\begin{align}
    W &= \frac{1}{\sqrt{1-V^{2}}}
    &
    V &= \Vert \mathbf{V} \Vert
    &
    \alpha &= \frac{\mathbf{V} \cdot \tilde{\mathbf{k}}}{\tilde{\kappa}},
\end{align}
and $\tilde{\kappa}=\Vert\tilde{\mathbf{k}}\Vert$ is the wave number in the boosted frame. Then, under these transformations, the short wavelength polynomials in Eqs. \eqref{eqs::Large_dispersion_poly} read
\begin{align}
    q_{1}\lambda_{T}^{2}-\eta &= 0,
    \\
    \mathscr{a}_{3}\lambda_{L}^{6}
    -\mathscr{a}_{7}\lambda_{L}^{4}
    +\mathscr{a}_{10}\lambda_{L}^{2}
    -\mathscr{a}_{11} &= 0,
\end{align}
where the nonboosted eigenspeeds satisfy
\begin{align}
    \lambda_{X}^{2}
    &=
    \frac{(\Lambda_{X}-\alpha)^{2}}
    {(\Lambda_{X}-\alpha)^{2}
     +W^{-2}(1-\Lambda_{X}^{2})},
    \qquad X=T,L.
\end{align}
Here the eigenspeeds in the boosted frame are defined by
\begin{align*}
    \Lambda_{X}
    &= \lim_{\tilde{\kappa}\to\infty}
       \frac{\tilde{\omega}_{X}}{\tilde{\kappa}}.
\end{align*}
Therefore, this expression is simply the squared eigenspeed in the fluid frame expressed through the frequency and wave vector in the Eulerian frame. It agrees with the squared relation in Eq. \eqref{eq::Upper_To_Lower_Eigenvalues}, after accounting for the sign convention of the principal symbol and the normalization of the spatial covector. As expected, the short wavelength dispersion relations recover the same characteristic structure as that obtained in the hyperbolicity analysis.

\section{admissible hydrodynamic frames}\label{sect::Admissible_hydrodynamic_frames}

In this section, we combine the conditions obtained in the strong hyperbolicity and linear mode stability analyses in order to identify admissible hydrodynamic frames. By an admissible hydrodynamic frame, we refer to a hydrodynamic frame for which our first order reduction is strongly hyperbolic, causal and linearly stable. Recall that so far, the only restrictions we have imposed on the choice of hydrodynamic frame are the thermodynamic consistency conditions in Eqs. \eqref{eqs::equilibrium_extensitivity}. Our aim is now to determine the constraints on the remaining first order transport coefficients such that these three requirements are satisfied simultaneously, without further restricting our choice of hydrodynamic frame from the outset.

We are of course only interested in the hydrodynamic frame that ensures our first order PDE system has nondegenerate temporal matrix, and thus we require it to be invertible. Therefore, we strictly assume already that 
\begin{align}
        q_{1} &>0  & \mathscr{a}_{3} &>0,
\end{align}
as this ensures that the the Matrix is invertible, and the strictly positive is a consequence of the linear stability analysis, ins previous sector.

The conditions for linear stability are determined using the Routh-Hurwitz criterion. For this reason, we will express most of our conditions in terms of the coefficients of the longitudinal stability polynomial, namely $\mathscr{a}_{I}$ for $I=0,1,\ldots,11$. In the previous section, we commented on the conditions for the longitudinal stability polynomial for $\kappa=0$, and while these conditions must still be satisfied, we now consider arbitrary nonvanishing wave numbers. We can express our sufficient conditions for longitudinal linear stability in terms of Hurwitz polynomials, which are obtained by demanding that the leading principal minors of the Routh-Hurwitz matrix are positive. Introducing $K=\kappa^{2}$, we define the Hurwitz polynomials
\begin{align}
        H_{0}(K) &= \mathscr{a}_{8} + K\mathscr{a}_{11} , \nonumber
        \\
        H_{1}(K) &= \mathscr{a}_{2} ,\nonumber
        \\
        H_{2}(K) &= h_{20} + K h_{21} ,\nonumber
        \\
        H_{3}(K) &= h_{30} + K h_{31} + K^{2}h_{32} , \label{eqs::Hurwitz-Polynomial}
        \\
        H_{4}(K) &= h_{40} + K h_{41} + K^{2}h_{42} + K^{3}h_{43} ,\nonumber
        \\
        H_{5}(K) &= h_{50} + K h_{51} + K^{2}h_{52} + K^{3}h_{53} + K^{4}h_{54} ,\nonumber
\end{align}
where the coefficients $h_{ji}$ are obtained by collecting powers of $K$ and are polynomial functions of the coefficients $\mathscr{a}_{I}$. We retain the compact form, and the explicit expressions for $h_{ji}$ can be directly read off from the accompanying Mathematica notebook~\cite{BDNK_Admissible_Notebook}. Note that the positivity of the sixth leading principal minor follows directly from the positivity of $H_{0}(K)$ and $H_{5}(K)$. When investigating the positivity of the Hurwitz polynomials, we also make use of the conditions already obtained for causality, strong hyperbolicity and linear stability.

We here require that $H_{I}(K)>0$ for all $K>0$ and $I=0,1,\ldots,5$. More specifically, from the previous sections, we already see that $H_{0}(K)>0$, since we have
\begin{align}
    \mathscr{a}_{8} &\geq 0, & \mathscr{a}_{11}&>0,
\end{align}
and similarly for $H_{1}(K)$, we see directly that
\begin{align}
    \mathscr{a}_{2} >0.
\end{align}
The polynomial functions $h_{20}$ and $h_{21}$ are given by
\begin{align}
    h_{20} &= \mathscr{a}_{1}\mathscr{a}_{2} - \mathscr{a}_{0}\mathscr{a}_{3}, & h_{21} &= \mathscr{a}_{2}\mathscr{a}_{7}-\mathscr{a}_{3}\mathscr{a}_{6}.
\end{align}
From Eqs. \eqref{eqs::homogenous_condition_one} and \eqref{eq:homogenous_condition_three}, we directly have $h_{20}>0$ and $h_{21}\geq 0$, which ensures that for all $K>0$ we have $H_{2}(K)>0$. For the next Hurwitz polynomial, we can also find conditions to ensure its positivity. Its polynomial functions are given by
\begin{align}
    \begin{aligned}
        h_{30} &= \mathscr{a}_{0} h_{20} ,
        \\
        h_{31} &= \mathscr{a}_{0}h_{21} + \mathscr{a}_{6}h_{20} + \mathscr{a}_{2}\bigg{(}\mathscr{a}_{3}\mathscr{a}_{4} - \mathscr{a}_{2}\mathscr{a}_{5}\bigg{)},
        \\
        h_{32} &= \mathscr{a}_{6}h_{21} + \mathscr{a}_{2}\bigg{(}\mathscr{a}_{3}\mathscr{a}_{9} - \mathscr{a}_{2}\mathscr{a}_{10}\bigg{)} .
    \end{aligned}
\end{align}
We found that $\mathscr{a}_{0}>0$ and similarly that $h_{20}>0$. Therefore, we find immediately that $h_{30}>0$. To ensure that $H_{3}(K)>0$ for all $K>0$, the following inequalities must be satisfied
\begin{subequations}
    \begin{align}
        h_{31} &\geq 0, & h_{32} &\geq 0,
    \end{align}
    or
    \begin{align}
        h_{31} &< 0, & h_{31}^{2} &< 4 h_{30}h_{32}.
    \end{align}
\end{subequations}
To ensure that the fourth Hurwitz polynomial is strictly positive for $K>0$, it is sufficient to demand that each function $h_{4j}>0$. However, there also exist less restrictive nonlinear inequalities, which can be read off explicitly from the accompanying Mathematica notebook~\cite{BDNK_Admissible_Notebook}. Note, in particular, that for its constant coefficient, we find the relation
\begin{align*}
    h_{40} &= \mathscr{a}_{0}^{2}h_{20}\bigg{(}\Gamma_{\mathrm{s}} + D_{\mathrm{heat}}\bigg{)},
\end{align*}
where $\Gamma_{\mathrm{s}}$ and $D_{\mathrm{heat}}$ are the dissipative coefficients appearing in the dispersion relations in Eqs. \eqref{eqs::gappless_modes}. Since we require $\eta>0$, we already have $\Gamma_{\mathrm{s}}>0$ and $D_{\mathrm{heat}}\geq 0$ under our thermodynamic assumptions and the conditions for nonnegative entropy production. Together with $\mathscr{a}_{0}>0$ and $h_{20}>0$, we therefore already have $h_{40}>0$. Furthermore, we find that the dissipative coefficients can be expressed directly in terms of the coefficients of the longitudinal stability polynomial as
\begin{align}
    \begin{aligned}
        \Gamma_{\mathrm{s}} &= \frac{\mathscr{a}_{0}\mathscr{a}_{5}-\mathscr{a}_{1}\mathscr{a}_{4}}{\mathscr{a}_{0}^{2}}-\frac{\mathscr{a}_{8}}{\mathscr{a}_{4}},
        \\
        D_{\mathrm{heat}} &= \frac{\mathscr{a}_{8}}{\mathscr{a}_{4}}.
    \end{aligned}
\end{align}
Similarly, to ensure that the fifth Hurwitz polynomial $H_{5}(K)$ is strictly positive for $K>0$, it is again sufficient to demand that each function $h_{5j}>0$. The less restrictive nonlinear inequalities can also be read off explicitly from the accompanying Mathematica notebook~\cite{BDNK_Admissible_Notebook}. For its constant coefficient, we find the relation
\begin{align*}
    h_{50} &= \mathscr{a}_{0}^{2}\mathscr{a}_{4}h_{20}\Gamma_{\mathrm{s}}.
\end{align*}
Since we already have $\mathscr{a}_{0}>0$, $\mathscr{a}_{4}>0$, $h_{20}>0$ and $\Gamma_{\mathrm{s}}>0$, we therefore also have $h_{50}>0$. Consequently, we already have $h_{40}>0$ and $h_{50}>0$, which simplifies the remaining nonlinear inequalities required to ensure the positivity of $H_{4}(K)$ and $H_{5}(K)$ for all $K>0$.

For strong hyperbolicity, we also have to demand $\Delta_{L}\geq 0$. For $\Delta_{L}>0$, no additional semisimplicity conditions are required. However, to include the cases where $\Delta_{L}=0$, we must also impose the corresponding semisimplicity conditions obtained for double and triple roots in the longitudinal sector. The Hurwitz polynomials must still be strictly positive for all $K>0$, but imposing the semisimplicity conditions for triple roots simplifies these polynomials considerably. For double roots, the resulting conditions remain more involved nonlinear inequalities. For both cases, the explicit constraints can be found in the accompanying Mathematica notebook~\cite{BDNK_Admissible_Notebook}, but we here also present some of the simplifications obtained for triple roots.

For triple roots, the same conditions must be satisfied. However, the system simplifies substantially. For example, we find the following relations
\begin{align*}
    \mathscr{a}_{11} &= \frac{\mathscr{a}_{7}^{3}}{27\mathscr{a}_{3}^{2}}, & h_{21} &= \frac{\mathscr{a}_{2}\mathscr{a}_{7}}{3},
\end{align*}
and since we already have $\mathscr{a}_{2}>0$, $\mathscr{a}_{3}>0$ and $\mathscr{a}_{7}>0$, we directly have $\mathscr{a}_{11}>0$ and $h_{21}>0$. Furthermore, by imposing the semisimplicity conditions for triple roots, we find that several of the polynomial functions vanish,
\begin{align*}
    h_{32} &= h_{43} = h_{52} = h_{53} = h_{54} = 0.
\end{align*}
We also find the following relations between the remaining polynomial functions
\begin{align}
    \begin{aligned}
        h_{42} &= \frac{\mathscr{a}_{7}^{2}}{9\mathscr{a}_{3}}h_{31},
        \\
        h_{51} &= \frac{\mathscr{a}_{0}\mathscr{a}_{7}-3\mathscr{a}_{3}\mathscr{a}_{4}}{3\mathscr{a}_{3}\mathscr{a}_{2}^{2}}h_{31}^{2}.
    \end{aligned}
\end{align}
Since we already have $h_{30}>0$, $h_{40}>0$ and $h_{50}>0$, the positivity of $H_{3}(K)$ and $H_{5}(K)$ for all $K>0$ only requires
\begin{align}
    h_{31} &\geq 0, & h_{51} &\geq 0.
\end{align}
Note that $h_{31}\geq 0$ also ensures that $h_{42}\geq 0$. Therefore, to ensure that $H_{4}(K)>0$ for all $K>0$, we therefore only require
\begin{subequations}
    \begin{align}
        h_{41} &\geq 0,
    \end{align}
    or
    \begin{align}
        h_{41} &< 0, & h_{41}^{2} &< 4h_{40}h_{42}.
    \end{align}
\end{subequations}

\begin{table}[!t]
\centering

\small
\hrule
\medskip

\begin{minipage}[t]{0.18\linewidth}
    \textbf{Symbol}
\end{minipage}\hfill
\begin{minipage}[t]{0.49\linewidth}
    \textbf{Description}
\end{minipage}\hfill
\begin{minipage}[t]{0.27\linewidth}
    \textbf{Reference}
\end{minipage}

\medskip
\hrule
\medskip

\begin{minipage}[t]{0.18\linewidth}
    $T$
\end{minipage}\hfill
\begin{minipage}[t]{0.49\linewidth}
    Temperature
\end{minipage}\hfill
\begin{minipage}[t]{0.27\linewidth}
    Sec.~\ref{sect::BDNK_formulation}
\end{minipage}

\medskip

\begin{minipage}[t]{0.18\linewidth}
    $w$
\end{minipage}\hfill
\begin{minipage}[t]{0.49\linewidth}
    Enthalpy density
\end{minipage}\hfill
\begin{minipage}[t]{0.27\linewidth}
    Eq.~\eqref{eq:: Gibbs_Duhem_equation}
\end{minipage}

\medskip

\begin{minipage}[t]{0.18\linewidth}
    $q_{1}$
\end{minipage}\hfill
\begin{minipage}[t]{0.49\linewidth}
    First order transport coefficient
\end{minipage}\hfill
\begin{minipage}[t]{0.27\linewidth}
    Eq.~\eqref{eqs::constitutive_relations}
\end{minipage}

\medskip

\begin{minipage}[t]{0.18\linewidth}
    $\eta$
\end{minipage}\hfill
\begin{minipage}[t]{0.49\linewidth}
    Shear viscosity
\end{minipage}\hfill
\begin{minipage}[t]{0.27\linewidth}
    Eq.~\eqref{eqs::constitutive_relations}
\end{minipage}

\medskip

\begin{minipage}[t]{0.18\linewidth}
    $\mathscr{a}_{I}$
\end{minipage}\hfill
\begin{minipage}[t]{0.49\linewidth}
    Longitudinal stability polynomial coefficients
\end{minipage}\hfill
\begin{minipage}[t]{0.27\linewidth}
    Eq.~\eqref{eqs::stability_poly}
\end{minipage}

\medskip

\begin{minipage}[t]{0.18\linewidth}
    $K$
\end{minipage}\hfill
\begin{minipage}[t]{0.49\linewidth}
    Squared wave number, $K=\kappa^{2}$
\end{minipage}\hfill
\begin{minipage}[t]{0.27\linewidth}
    Sec.~\ref{sect::Admissible_hydrodynamic_frames}
\end{minipage}

\medskip

\begin{minipage}[t]{0.18\linewidth}
    $H_{I}(K)$
\end{minipage}\hfill
\begin{minipage}[t]{0.49\linewidth}
    Hurwitz polynomials
\end{minipage}\hfill
\begin{minipage}[t]{0.27\linewidth}
    Eq.~\eqref{eqs::Hurwitz-Polynomial}
\end{minipage}

\medskip

\begin{minipage}[t]{0.18\linewidth}
    $x_{I}$
\end{minipage}\hfill
\begin{minipage}[t]{0.49\linewidth}
    Roots of the longitudinal cubic polynomial
\end{minipage}\hfill
\begin{minipage}[t]{0.27\linewidth}
    Eq.~\eqref{eq::Longitudinal_roots}
\end{minipage}

\medskip

\begin{minipage}[t]{0.18\linewidth}
    $\Delta_{L}$
\end{minipage}\hfill
\begin{minipage}[t]{0.49\linewidth}
    Discriminant of the unnormalized longitudinal polynomial
\end{minipage}\hfill
\begin{minipage}[t]{0.27\linewidth}
    Eq.~\eqref{eq::Longitudinal_discriminant}
\end{minipage}

\medskip

\begin{minipage}[t]{0.18\linewidth}
    $\Delta_{L0}$
\end{minipage}\hfill
\begin{minipage}[t]{0.49\linewidth}
    Coefficient combination distinguishing double and triple
    longitudinal roots when $\Delta_{L}=0$
\end{minipage}\hfill
\begin{minipage}[t]{0.27\linewidth}
    Eqs.~\eqref{eqs::Longitudinal_cubic_invariants}
\end{minipage}

\medskip
\hrule
\caption{Overview of the quantities appearing in the theorem
for admissible hydrodynamic frames.}
\label{tab::Admissible_frame_quantities}
\end{table}

\begin{thm*}[Admissible hydrodynamic frames]
Assuming thermodynamic stability, $T>0$, the equilibrium consistency conditions in Eqs. \eqref{eqs::equilibrium_extensitivity} and nonnegative entropy production, our first order reduction of BDNK hydrodynamics Eqs. \eqref{eqs::First_order_system} admits an invertible temporal principal matrix and is linearly mode stable and causal if all the following conditions are satisfied:

\begin{enumerate}
    \item The stability and causality conditions for the transverse sectors are satisfied,
    \begin{align}
        w &>0, & q_{1} &\geq \eta >0.
    \end{align}

    \item The homogeneous stability conditions for the longitudinal sector are satisfied,
    \begin{align}
        \begin{aligned}
            \mathscr{a}_{0} &>0, & \mathscr{a}_{2} &>0, & \mathscr{a}_{3} &>0,
            \\
            \mathscr{a}_{1}\mathscr{a}_{2} &> \mathscr{a}_{0}\mathscr{a}_{3}.
        \end{aligned}
    \end{align}

    \item For nonvanishing wave numbers, the Hurwitz polynomials satisfy
    \begin{align}
        H_{I}(K)&>0, & &\forall \ K>0, \quad I=0,1,\ldots,5.
    \end{align}

    \item The roots of the longitudinal polynomial are real and strictly positive, which requires
    \begin{align}
        \begin{aligned}
            \Delta_{L} &\geq 0,
            \\
            \mathscr{a}_{7} &>0, & \mathscr{a}_{10} &>0, & \mathscr{a}_{11} &>0.
        \end{aligned}
    \end{align}

    \item The longitudinal roots satisfy $x_{I}\leq 1$ for $I=1,2,3$, which requires
    \begin{align}
        \begin{aligned}
            3\mathscr{a}_{3}-\mathscr{a}_{7} &\geq 0,
            \\
            3\mathscr{a}_{3}-2\mathscr{a}_{7}+\mathscr{a}_{10} &\geq 0,
            \\
            \mathscr{a}_{3}-\mathscr{a}_{7}+\mathscr{a}_{10}-\mathscr{a}_{11} &\geq 0.
        \end{aligned}
    \end{align}
    Furthermore, we require
    \begin{align}
        0\leq \mathscr{a}_{4}\leq \mathscr{a}_{0}.
    \end{align}
\end{enumerate}

Under these conditions, our first order reduction is also strongly hyperbolic provided that the corresponding semisimplicity conditions are satisfied. Depending on the multiplicity of the longitudinal roots, we distinguish between the following cases.

\begin{enumerate}
    \item For $\Delta_{L}>0$, no additional semisimplicity conditions are required.

    \item For $\Delta_{L}=0$ and $\Delta_{L0}>0$, the semisimplicity conditions for double roots must be satisfied.

    \item For $\Delta_{L}=0$ and $\Delta_{L0}=0$, the semisimplicity conditions for triple roots must be satisfied.
\end{enumerate}
\end{thm*}

\begin{proof}
The homogeneous stability conditions together with the stability conditions for the transverse sectors ensure that $q_{1}>0$ and $\mathscr{a}_{3}>0$. Since $\mathscr{a}_{3}=\alpha_{3}$, the temporal principal matrix is invertible according to Eqs. (5.19) and (5.20). Linear mode stability for vanishing wave numbers follows from the homogeneous stability conditions, while for nonvanishing wave numbers it follows from the stability conditions for the transverse sectors and the positivity of the Hurwitz polynomials. The causality conditions ensure that all eigenspeeds are real and satisfy $|\lambda|\leq 1$. Furthermore, the nondegeneracy conditions ensure that no additional zero eigenspeeds appear. As established in Section 5, the zero eigenspeeds and the nonzero transverse eigenspeeds are semisimple under these conditions. Strong hyperbolicity then follows provided that the nonzero longitudinal eigenspeeds are also semisimple, which is ensured by the corresponding conditions for distinct, double and triple longitudinal roots. Finally, as established in Sections 5 and 6, causality and strong hyperbolicity are preserved in the Eulerian frame, and linear mode stability extends to the Eulerian frame under the causality conditions.
\end{proof}

\begin{col*}[Distinct longitudinal roots]
Under the assumptions of the preceding theorem, if the stability and causality conditions are satisfied with the stronger requirement
\begin{align}
    \Delta_{L}>0,
\end{align}
then our first order reduction of BDNK hydrodynamics is strongly hyperbolic, causal and linearly stable in both the fluid frame and any Eulerian frame, without imposing any additional semisimplicity conditions.
\end{col*}

\begin{proof}
For $\Delta_{L}>0$, the three roots of the longitudinal polynomial are distinct. Under the causality and nondegeneracy conditions of the preceding theorem, the six nonvanishing longitudinal eigenspeeds are therefore distinct and their corresponding eigenvectors are linearly independent. Hence, no additional semisimplicity conditions are required, and the result follows directly from the theorem.
\end{proof}

We end this section by pointing out the possibility of choosing a hydrodynamic frame such that, for a given EoS, the corresponding semisimplicity conditions are satisfied whenever double or triple longitudinal roots occur. Since both the characteristic polynomial and the semisimplicity conditions depend on the thermodynamic quantities and the transport coefficients, the multiplicity of the longitudinal roots may change throughout the thermodynamic state space without changing the choice of hydrodynamic frame. The cases of double and triple roots are mutually exclusive at a given thermodynamic state, and the corresponding semisimplicity conditions are evaluated at their respective repeated longitudinal eigenspeeds. We are therefore interested in whether both cases can be accommodated within the same hydrodynamic frame at different thermodynamic states. To demonstrate that the semisimplicity conditions for triple roots are compatible with the conditions for causality and linear stability, we consider a toy model EoS and construct an explicit example at a fixed thermodynamic state with fixed transport coefficients.

For this purpose, we consider the toy model EoS given by
\begin{align}
    p(T,\mu) = \frac{T^{4}+\mu^{4}-1}{4}.
\end{align}
The motivation for this choice of EoS is purely mathematical, since at the thermodynamic state $T=\mu=1$, the thermodynamic quantities entering our analysis take particularly simple values,
\begin{align}
    \begin{aligned}
        w &= 2, & n &= 1, & c_{\mathrm{s}}^{2} &= \frac{1}{3},
        \\
        p_{,\varepsilon} &= \frac{1}{3}, & p_{,n} &= 0, & \Delta_{\mathrm{th}} &= 9.
    \end{aligned}
\end{align}
For this thermodynamic state, we find a choice of first order transport coefficients for which the genuine transport coefficients are given by
\begin{align}
    \zeta &= \frac{2}{125}, & \sigma &= \frac{33}{200}, & \eta &= \frac{13}{1000},
\end{align}
and the nonvanishing longitudinal eigenspeeds are given by
\begin{align}
    \lambda_{L,I}^{\pm} &= \pm\sqrt{\frac{2}{3}}, & I&=1,2,3.
\end{align}
The explicit choice of first order transport coefficients and the verification of all the conditions in the preceding theorem, including the semisimplicity conditions for triple roots and the positivity of the Hurwitz polynomials for all $K>0$, are provided in the accompanying Mathematica notebook~\cite{BDNK_Admissible_Notebook}. This example demonstrates that the occurrence of triple longitudinal roots does not necessarily restrict us from choosing an admissible hydrodynamic frame. The construction of hydrodynamic frames which remain admissible throughout a given thermodynamic domain on the $(\varepsilon,n)$ plane is left for future investigations.

\section{Discussion}

There has been a growing interest in relativistic dissipative hydrodynamics in recent years, both within the context of nuclear physics and astrophysics. In addition to the physical relevance of dissipative effects, an interesting aspect of dissipative hydrodynamics from a numerical perspective is the possibility of regularizing shocks that would otherwise develop in ideal hydrodynamics. Dissipative effects may therefore allow us to describe certain physical systems in terms of smooth solutions rather than having to resort to weak solutions of the hydrodynamic equations. While this does not exclude the formation of discontinuities in relativistic dissipative hydrodynamics, recent numerical investigations within the BDNK framework have demonstrated the possibility of preventing shock formation for certain initial data within the hydrodynamic regime~\cite{clarisse2025fluxconservativebdnkhydrodynamicsshock}.

The MIS formulation of relativistic dissipative hydrodynamics is well established and has several attractive properties, particularly in the context of describing the dynamics of dissipative quantities and incorporating hydrodynamic fluctuations. In the BDNK formulation, rather than introducing additional independent dissipative fields, the dissipative effects are incorporated through a first order gradient expansion of the constitutive relations. While this introduces additional freedom in the mathematical formulation of the equations of motion through the choice of hydrodynamic frame, it also introduces additional difficulties. The BDNK formulation nevertheless remains an interesting alternative to the MIS formulation, particularly in view of its potential numerical applications in astrophysics. Recent investigations have already demonstrated the possibility of evolving neutron stars within the BDNK framework~\cite{Shum_2026}.

One of the important remaining questions within the BDNK formulation concerns the choice of hydrodynamic frame. While the nonhydrodynamic modes depend on the choice of hydrodynamic frame, the physical quantities should remain invariant under field redefinitions to the order considered in the gradient expansion. In practice, however, we evolve the truncated hydrodynamic equations, and it is therefore important to investigate to what extent the choice of hydrodynamic frame affects the numerical solutions. In the case of conformal fluids, numerical investigations have provided evidence that the first order physics remains invariant under field redefinitions, provided that the system remains within the hydrodynamic regime~\cite{bea2023fieldredefinitionsevolutionsrelativistic}. Extending these investigations to more general hydrodynamic frames and more general EoS's, particularly those relevant for numerical simulations in general relativity, remains an interesting prospect.

In this work, we have presented a first-order reduction of BDNK hydrodynamics, where we have retained the freedom in choosing the hydrodynamic frame subject to the equilibrium consistency conditions. We have determined sufficient conditions under which our first-order reduction is simultaneously strongly hyperbolic, causal and linearly stable. Furthermore, we have explicitly constructed the characteristic structure of the system in both the fluid frame and an arbitrary Eulerian frame, including the cases where double or triple longitudinal roots occur.

Our analysis is, however, not intended to exhaust all mathematically possible formulations of BDNK hydrodynamics. For example, strong hyperbolicity can also be established for an extended system of equations where the normalization of the four-velocity is not imposed algebraically, but is instead propagated as a constraint~\cite{schianchi2026stronglyhyperbolicviscousrelativistic}. In our analysis, we restricted ourselves to a normalized four-velocity and to the parameter regime in which the temporal principal matrix is invertible and the nondegeneracy conditions are satisfied. These restrictions were motivated by our interest in numerical applications in general relativity. For hydrodynamic frames in which the temporal principal matrix becomes singular, the first order reduction presented in this work is no longer applicable. This is also the case when considering uncharged fluids, for which the baryon sector is absent. Nevertheless, a similar methodology can be followed to construct and investigate a first order reduction appropriate for these cases.

An interesting observation in our investigation concerns the role of the first order corrections to the baryon current. For the first order reduction presented in this work, we find that strong hyperbolicity cannot be achieved when imposing an ideal baryon current, $J^{\mu}=nu^{\mu}$, under the corresponding nondegeneracy assumptions. Similar observations concerning the importance of including out-of-equilibrium corrections to the baryon current have recently been made in~\cite{schianchi2026stronglyhyperbolicviscousrelativistic}. However, as shown by Bemfica et al.~\cite{PhysRevX.12.021044}, it is possible to obtain a strongly hyperbolic, causal and linearly stable formulation of BDNK hydrodynamics with an ideal baryon current by restricting the choice of hydrodynamic frame and imposing additional constraints on the remaining transport coefficients.

The first order reduction presented in this work may also be advantageous for formulating BDNK hydrodynamics in a form similar to the Valencia formulation commonly used in numerical relativity. A formulation of BDNK hydrodynamics in flux-conservative Valencia form has recently been presented for fluids at vanishing chemical potential~\cite{clarisse2025fluxconservativebdnkhydrodynamicsshock}.Extending the baryon current beyond its ideal form introduces additional contributions to the conserved quantities and their corresponding fluxes, which, to the best of our knowledge, have not yet been considered in such a formulation of BDNK hydrodynamics. Since the constitutive relations depend linearly on the auxiliary fields introduced in Section 4, we expect that it may be possible to recover the appropriate auxiliary fields algebraically from the conserved quantities and the hydrodynamic fields $(\varepsilon,n,u^{\mu})$. This would allow us to make use of the numerical methods already developed for evolving relativistic hydrodynamics in flux-conservative form. While we find this an interesting prospect for numerical applications of BDNK hydrodynamics, the invertibility of the corresponding transformations and the equivalence to our first order reduced system have yet to be established.

Due to the nonlinear dependence of the admissibility conditions on both the first order transport coefficients and the EoS, we expect that determining admissible hydrodynamic frames for realistic EoSs may be considerably more involved than for the simplified EoSs commonly considered in analytical investigations. In particular, even when choosing constant first order transport coefficients, the multiplicity of the longitudinal roots may change throughout the thermodynamic state space. A hydrodynamic frame which is admissible at the initial thermodynamic state is therefore not necessarily admissible throughout a nonlinear evolution. This is one of the motivations for including the cases of double and triple longitudinal roots in our analysis. Furthermore, while the hydrodynamic frames should be physically equivalent to the order considered in the gradient expansion, it is not evident that they are equally advantageous from a numerical perspective. Similar to the freedom in choosing formulations and gauge conditions in numerical relativity, where particular choices may be advantageous for particular numerical applications, we expect that certain hydrodynamic frames may be better suited for numerical simulations with particular EoSs. For this reason, we find it interesting to retain as much freedom in choosing the hydrodynamic frame as possible, and subsequently investigate which choices are numerically advantageous.

Given the complexity of the nonlinear inequalities obtained in our analysis, determining the entire admissible domain of first order transport coefficients analytically may not be feasible for realistic EoSs. Numerical methods, such as Monte Carlo sampling and numerical optimization, may therefore provide useful approaches for determining admissible hydrodynamic frames for a given EoS. Recently, an approach for determining families of stable and causal hydrodynamic frames, together with a protocol for AI-assisted investigations of such frames, has been presented in~\cite{armas2026stablecausalframesbdnk}. It would be interesting to extend these approaches to include the strong hyperbolicity conditions obtained in this work and to investigate the admissibility of hydrodynamic frames throughout the thermodynamic domains relevant for numerical simulations. An important subsequent step would be to perform numerical investigations of different admissible hydrodynamic frames, both to determine their numerical robustness and to investigate to what extent the physical observables remain invariant under the corresponding field redefinitions within the regime of validity of the truncated hydrodynamic theory.

\section*{Acknowledgment}
We thank L. Gavassino for insightful discussions that helped motivate this work. This work was partially supported by FCT
(Portugal) through grant Numbers UID/00099/2025 and 2023.12549.PEX. DC\@ acknowledges support from the Isaac Newton Trust and the Leverhulme Trust Early Career Fellowship ECF-2025-424.

\section*{AI Use Disclosure}

During this research, AI tools were used to improve the grammatical clarity of the manuscript, assist in the presentation of mathematical expressions, and discuss mathematical arguments. The accompanying stability and strong hyperbolicity Mathematica notebooks were initially developed independently by the authors and subsequently reviewed with limited AI assistance. The combined constraints notebook was developed with substantial AI assistance, including code development, symbolic manipulations, and the construction of examples. The authors take full responsibility for the scientific content and the validity of the results.

\renewcommand{\bibsection}{\section*{References}}

\bibliographystyle{apsrev4-2}
\bibliography{reference/ref}

\end{document}